\documentclass[12pt]{article}
\usepackage{fix-cm}
\usepackage{amsmath,amssymb,amsthm,bm,mathrsfs}
\usepackage{graphicx,booktabs,caption,float,multirow}
\usepackage{natbib,xcolor,url}
\usepackage[colorlinks,bookmarksopen,bookmarksnumbered,allcolors=black]{hyperref}

\allowdisplaybreaks[2]
\newtheorem{assumption}{Assumption}
\newtheorem{theorem}{Theorem}
\newtheorem{proposition}{Proposition}
\theoremstyle{remark}
\newtheorem{remark}{Remark}
\DeclareMathOperator*{\argmin}{argmin}

\newcommand{\bopnorm}[3]{\left|\left|\left|#1\right|\right|\right|_{#2,#3}}
\newcommand{\vg}{\boldsymbol{g}}
\newcommand{\vY}{\boldsymbol{Y}}
\newcommand{\vX}{\boldsymbol{X}}
\newcommand{\vc}{\boldsymbol{c}}
\newcommand{\vd}{\boldsymbol{d}}
\newcommand{\vh}{\boldsymbol{h}}
\newcommand{\vf}{\boldsymbol{f}}
\newcommand{\vZ}{\boldsymbol{Z}}
\newcommand{\vz}{\boldsymbol{z}}
\newcommand{\vu}{\boldsymbol{u}}
\newcommand{\vH}{\boldsymbol{H}}
\newcommand{\vtheta}{\boldsymbol{\theta}}
\newcommand{\vOmega}{\boldsymbol{\Omega}}
\newcommand{\vbeta}{\boldsymbol{\beta}}
\newcommand{\vmu}{\boldsymbol{\mu}}
\newcommand{\vone}{\boldsymbol{1}}
\newcommand{\vGamma}{\boldsymbol{\Gamma}}
\newcommand{\vzero}{\boldsymbol{0}}
\newcommand{\msd}[2]{\shortstack{#1\\{\fontsize{8}{9}\selectfont (#2)}}}

\newcommand{\blind}{0}
\hypersetup{pdftitle={High-dimensional Generalized Functional Linear Models in Reproducing Kernel Hilbert Spaces: Consistent Model Selection and Minimax Prediction},
  pdfkeywords={Functional elastic-net, Generalized functional linear model, Minimax, Model selection consistency, Reproducing kernel Hilbert space}}
\if0\blind
  \hypersetup{pdfauthor={Jiaya Wu, Shan Luo, Jin-Ting Zhang}}
\fi

\begin{document}

\def\spacingset#1{\renewcommand{\baselinestretch}%
{#1}\small\normalsize} \spacingset{1}

\if0\blind
{
  \title{\bf High-dimensional Generalized Functional Linear Models in Reproducing Kernel Hilbert Spaces: Consistent Model Selection and Minimax Prediction}
  \author{
  Jiaya Wu\\
    Shanghai Jiao Tong University \\
  Shan Luo \thanks{
    Shan Luo is supported by the National Natural Science Foundation of China (Grant No. 12571310) and the Fundamental Research Funds for the Central Universities (Grant No. YG2024QNA31).} \\
  Shanghai Jiao Tong University\\
  Jin-Ting Zhang \thanks{Correspondence: Shan Luo (sluomath@sjtu.edu.cn) and Jin-Ting Zhang (stazjt@nus.edu.sg).} \\
 National University of Singapore
  }
  \date{}
  \maketitle
} \fi

\if1\blind
{
  \bigskip
  \bigskip
  \bigskip
  \begin{center}
    {\Large\bf
   High-dimensional Generalized Functional Linear Models in Reproducing Kernel Hilbert Spaces: Consistent Model Selection and Minimax Prediction
    }
\end{center}

} \fi

\begin{abstract}
High-dimensional generalized functional linear models relate scalar responses to a large number of functional predictors, posing substantial challenges for model selection and prediction. We develop a unified framework to address these challenges using reproducing kernel Hilbert spaces. When the active set is known, we establish a common oracle minimax lower bound for the linear-predictor error, conditional-mean prediction error, and excess likelihood risk, and show that a reproducing kernel Hilbert space ridge estimator attains the corresponding minimax rate after consistent support recovery. For model selection, we propose a Functional Extended Bayesian Information Criterion, which combines a log-determinant penalty accounting for functional estimation complexity with an extended Bayesian information criterion correction for high-dimensional model spaces. We establish its selection consistency under suitable conditions on the candidate model sequence, predictor covariance structure, and signal strength. The proposed criterion can be applied to candidate model sequences generated by methods based on splines, principal components, or reproducing kernel Hilbert spaces. We further extend the functional elastic-net to generalized functional linear models and establish support recovery guarantees, providing an approach based on reproducing kernel Hilbert spaces to candidate model sequence generation. Numerical studies and an electroencephalography data application demonstrate the superior model-selection and predictive performance of the resulting procedure relative to competing approaches.
\end{abstract}


\vfill
\newpage
\spacingset{1.8}

\section{Introduction}
\label{introduc}

The generalized functional linear model (GFLM) extends the classical generalized linear model (GLM) to accommodate functional predictors and scalar responses whose conditional distributions belong to the exponential family. The infinite-dimensional nature of
functional predictors necessitates regularization or dimension
reduction for reliable estimation. In high-dimensional GFLMs (H-GFLMs), where the number of functional
predictors may far exceed the sample size, model selection becomes essential for controlling model complexity, improving
interpretability, and achieving reliable prediction.

For GFLMs with a single functional predictor, existing estimation methods include spline and basis expansion approaches \citep{james2002generalized,Muller2005Generalized}
and penalized likelihood methods
\citep{Cardot2005estimation,du2014penalized}.
\citet{Dou2012estimation} established minimax convergence rates for coefficient function estimation and constructed rate-optimal estimators based on principal component regression. \cite{cai2012minimax} established the minimax rate for excess prediction risk in functional linear regression and developed an adaptively rate-optimal predictor within a reproducing kernel Hilbert space (RKHS) framework. For multiple functional predictors, \cite{james2002generalized} extended the spline-based approach to accommodate several functional covariates. \cite{gertheiss2013variable} subsequently developed a penalized likelihood method that combines sparsity and smoothness to perform variable selection and coefficient function estimation simultaneously. More recently, \cite{guo2025variable} considered high-dimensional functional linear regression within an RKHS framework and proposed a functional elastic-net estimator. Related developments address functional variable selection and nonlinear functional regression \citep{xue2021hypothesis, fan2015functional}, as well as regression with mixed predictor types subject to measurement error \citep{luan2026generalized}. Despite these advances, to the best of our knowledge, no model selection criterion with provable selection consistency has been developed for H-GFLMs. The development of such a criterion requires accounting for two distinct sources of complexity: the combinatorial complexity of a potentially enormous model space and the estimation complexity arising from infinite-dimensional coefficient functions. Classical information criteria, such as BIC and its extended version EBIC \citep{chen2008extended, chen2012extended}, are designed for finite-dimensional models but do not directly account for the additional complexity of functional estimation. This motivates the development of an information criterion that simultaneously accounts for both sources of complexity.

In this paper, we propose a Functional Extended Bayesian Information Criterion (FEBIC) for model selection in H-GFLMs. The criterion combines a log-determinant penalty based on the ridge information operator, which accounts for the complexity of functional estimation, with an EBIC-type correction for the multiplicity of candidate models. We establish selection consistency of the resulting criterion under suitable conditions on the predictor covariance structure, signal strength, and candidate model sequence. Importantly, FEBIC can be applied to candidate sequences constructed using different approaches, including spline-, principal-component-, and RKHS-based methods, provided that the required conditions on the candidate sequence are satisfied. In finite-dimensional models, FEBIC is asymptotically equivalent to the corresponding group EBIC under suitable conditions.

Our theoretical analysis also characterizes the fundamental estimation limits and achievable prediction performance in H-GFLMs. Specifically, we establish an oracle minimax lower bound for the linear-predictor error, conditional-mean prediction error, and excess likelihood risk when the active set is known. The resulting rate agrees with the corresponding rate established for high-dimensional functional linear regression in \cite{guo2025variable} and is consistent with the minimax results for a single functional predictor in \cite{cai2012minimax}. We further show that an RKHS ridge estimator achieves the same oracle prediction rate after consistent recovery of the active set. These results establish that consistent model selection, followed by RKHS ridge estimation, leads to minimax-optimal prediction. To facilitate model generation for FEBIC, we also extend the functional elastic-net (fEnet) estimator of \cite{guo2025variable} from functional linear regression to H-GFLMs. Unlike in functional linear regression, the Hessian of the negative log-likelihood generally depends on the model parameters, necessitating additional control of the local likelihood curvature. We establish support recovery guarantees for the resulting estimator, thereby providing a theoretically justified approach to candidate model generation for FEBIC.

Our work is closely related to \cite{guo2025variable}, who introduced fEnet for high-dimensional functional linear models in RKHSs and established variable selection consistency together with a post-selection minimax prediction rate. Our contributions differ from theirs in three main respects. First, \cite{guo2025variable} work in the functional linear model with Gaussian errors, whereas we consider the broader class of high-dimensional generalized functional linear models, in which the conditional distribution of the response belongs to an exponential family and the Hessian of the negative log-likelihood depends on the unknown parameters; this necessitates the additional control of local likelihood curvature developed in our support recovery analysis. Second, whereas the main methodological contribution of \cite{guo2025variable} is the functional elastic-net estimator itself and their theory is developed for that estimator, we propose FEBIC for model selection and establish its selection consistency; the criterion combines a log-determinant penalty, which accounts for the estimation complexity of infinite-dimensional coefficient functions through the ridge information operator, with an EBIC-type correction for the multiplicity of the high-dimensional model space. This addresses a gap that \cite{guo2025variable} do not treat: they provide support recovery for a particular penalized estimator but do not develop a model selection criterion with provable selection consistency that can be applied to candidate model sequences generated by different methods. Third, we establish an oracle minimax lower bound for the linear-predictor error, the conditional-mean prediction error, and the excess likelihood risk simultaneously, and show that an RKHS ridge estimator attains the corresponding rate after consistent support recovery; this complements the minimax prediction result of \cite{guo2025variable} by covering generalized responses and by providing a common lower bound for the three risks.

\section{High-Dimensional Generalized Functional Linear Models}
\label{HGFLMbasic}

Let $L_2=L_2[0,1]$ denote the Hilbert space of real-valued square-integrable functions on $[0,1]$,
equipped with the inner product
$\langle u,v\rangle_2=\int_0^1u(t)v(t)\,dt$ and the induced norm
$\|u\|_2=\langle u,u\rangle_2^{1/2}$. Let $L_2^m$ denote its $m$-fold Cartesian product space. For $\vf=(f_1,\ldots,f_m)^\top,\;\vg=(g_{1},\ldots,g_m)^\top\in L_2^m$, define
$\langle \vf,\vg\rangle_2=\sum_{j=1}^m\langle f_j,g_j\rangle_2$,
$\|\vf\|_2^2=\sum_{j=1}^m\|f_j\|_2^2$, and the block maximum norm
$\|\vf\|_\infty=\max_j\|f_j\|_2$. For a fixed $C>0$, let $B_2^m=\{\vf\in L_2^m:\|\vf\|_2^2<C\}$ and $B_\oplus^m=[-C,C]\times B_2^m$. For any vector indexed by a subset of   $[p]=\{1,2,\ldots,p\}$, we use a subscript $B\subseteq[p]$ to denote its subvector indexed by $B$. For a bounded linear operator
$\mathcal{A}$ between Hilbert spaces, let $\bopnorm{\mathcal{A}}{2}{2}$, $\|\mathcal{A}\|_{\mathrm{HS}}$,
and $\operatorname{tr}(\mathcal{A})$ denote its operator norm,
Hilbert--Schmidt norm, and trace, respectively, whenever these quantities are defined. For a block operator $\mathcal{A}:L_2^{|B|}\to L_2^{|A|} $, with $A,B\subseteq[p]$, we define
$\bopnorm{\mathcal{A}}{a}{b}=\sup_{\|\vf_B\|_{a}\leq 1}\|\mathcal{A}\vf_B\|_b$, where
$a,b\in\{2,\infty\}$. We denote block suboperators by
$\mathcal{A}^{(A,B)}$ (row groups $ A$ and column groups $ B$ for $A,B\subseteq[p]$). For self-adjoint operators $\mathcal{A}$ and $\mathcal{B}$ on the same Hilbert space, we write $\mathcal{A}\preceq\mathcal{B}$ if
$\mathcal{B}-\mathcal{A}$ is positive semidefinite.
For $\vf_A\in L_2^{|A|}$ and $\vf_{B1}\in L_2^{|B|}$, the outer product $\vf_A\otimes\vf_{B1}$ maps $L_2^{|B|}$ to $L_2^{|A|}$ by
$
(\vf_A\otimes\vf_{B1})\vf_{B2}
   =\vf_A\langle\vf_{B1},\vf_{B2}\rangle_2,\;\; \vf_{B2}\in L_2^{|B|}.
$

Let $\{(Y_i,\vX_i):i=1,\ldots,n\}$ be independent copies of $(Y,\vX)$, where $Y_i\in\mathbb{R}$ and
$\vX_i=(X_{i1},\ldots,X_{ip})^\top\in L_2^p$. Throughout, we assume that the functional predictors are centred. Conditional on $\vX_i$, the response follows a nondegenerate canonical exponential-family model
\begin{eqnarray}
&& f_{Y_i\mid\vX_i}(y\mid\vX_i)=c(y)\exp\{y\theta_i-\psi(\theta_i)\},
 \;\; \theta_i=\alpha+\langle\vX_i,\vbeta\rangle_2 .
 \label{eq:intercept-model}
\end{eqnarray}
Here $\alpha$ denotes the intercept, $\vbeta=(\beta_1,\ldots,\beta_p)^\top\in L_2^p$ is the vector of coefficient functions, $\psi$ is the known cumulant function, and $c$ is the base density or mass function. Let $(\alpha_0,\vbeta_0)$ denote the true parameter. For each $j=1,\ldots,p$, suppose that $\beta_j$ belongs to the
RKHS $\mathcal{H}_j=H(K_j)$, where
$K_j:[0,1]^2\to\mathbb{R}$ is a continuous, symmetric, positive semidefinite kernel on $[0,1]$.
Thus $K_j(\cdot,t)\in\mathcal{H}_j$ and
$\langle\beta_j,K_j(\cdot,t)\rangle_{\mathcal{H}_j}=\beta_j(t)$.
Write $\mathcal{H}_K=\mathcal{H}_1\times\cdots\times\mathcal{H}_p$. The choice of kernel characterizes the regularity of the coefficient functions. For example, Sobolev kernels characterize smoothness through weak derivatives, whereas Gaussian kernels generate RKHSs of infinitely differentiable functions
\citep{yuan2010rkhs,guo2025variable}.

Let $L_{K_j}:L_2\to L_2$ be the integral operator induced by $K_j$, so that $(L_{K_j}f_j)(t)=\int_0^1 K_j(s,t)f_j(s)\,\mathrm ds$. For the expansion in $L_2([0,1]^2)$,\; $K_j(s,t)=\sum_{\ell\ge 1}\mu^{K}_{j\ell}
\phi^{K}_{j\ell}(s)\phi^{K}_{j\ell}(t)$, the spectral theorem gives, for $u\in L_2$,
$
L_{K_j}u=
\sum_{\ell\ge 1}\mu^{K}_{j\ell}
\langle u,\phi^{K}_{j\ell}\rangle_2\phi^{K}_{j\ell},\;\;
L_{K_j}^{1/2}u
=
\sum_{\ell\ge 1}{\mu^{K}_{j\ell}}^{1/2}
\langle u,\phi^{K}_{j\ell}\rangle_2\phi^{K}_{j\ell}.
$
By the RKHS representation in \cite{yuan2010rkhs}, for any $\beta_j\in \mathcal{H}_j$ in its $L_2$ realization, there exists a unique $f_j\in(\ker L_{K_j})^{\perp}$
such that
$
\beta_j=L_{K_j}^{1/2}f_j $ and $
\|\beta_j\|_{\mathcal{H}_j}=\|f_j\|_2.
$
We refer to $f_j$ as the minimum-norm representative of $\beta_j$ \citep{guo2025variable}. Define
$
L_K^{1/2}=\operatorname{diag}(L_{K_1}^{1/2},\ldots,L_{K_p}^{1/2}),
\;\;
\vbeta=L_K^{1/2}\vf,
\;\;
\widetilde{X}_{ij}=L_{K_j}^{1/2}X_{ij},
$
and let $\widetilde{\vX}_i=(\widetilde{X}_{i1},\ldots,\widetilde{X}_{ip})^\top$ denote the transformed functional predictors. By the self-adjointness of $L_{K_j}^{1/2}$,
$
 \langle X_{ij},\beta_{j}\rangle_{2}=\langle\widetilde{X}_{ij},f_{j}\rangle_2.
$
Consequently, the original model can be reparameterized in terms of $(\alpha,\vbeta)=(\alpha, L_K^{1/2}\vf) $ on the direct-sum space $\mathbb{R}\oplus\mathcal{H}_{K}$.
In $ \mathbb{R}\oplus L_2^p$, the parameter is $ (\alpha,\vf)$, with true value $ (\alpha_0,\vf_0)$. Equip this space with the inner product and the induced norm
$\langle(\alpha,\vf),(\tilde\alpha,\tilde{\vf})\rangle_{\oplus}=\alpha\tilde\alpha+\langle\vf,\tilde{\vf}\rangle_2,
 \;\; \|(\alpha,\vf)\|_{\oplus}^{2}=\alpha^{2}+\|\vf\|_2^2 .
$
The linear predictor and the empirical negative log-likelihood are given by
$
 \theta_{i}(\alpha,\vf)=\alpha+\langle\widetilde{\vX}_i,\vf\rangle_2
 =\langle(1,\widetilde{\vX}_{i}),(\alpha,\vf)\rangle_\oplus,
\;\;
 L_n(\alpha,\vf)=n^{-1}\sum_{i=1}^n\{\psi(\theta_i)-Y_i\theta_i\}.
$
At the true parameter value, write $\theta_{i,0}=\alpha_0+\langle\widetilde{\vX}_i,\vf_{0}\rangle_{2}$. Let $T^{(j,j)}$ denote the covariance operator of $\widetilde{X}_j$.
With $\vbeta_0=L_K^{1/2}\vf_0$ in the minimum-norm representation, define the active set by
$
S=\{j:\|(T^{(j,j)})^{1/2}f_{0j}\|_2^2>0\},
\;\;
q=|S|,
\;\;
S^c=\{1,\ldots,p\}\setminus S.
$
For $\vf\in L_2^p$, write $\operatorname{supp}(\vf)=\{j\in[p]:f_j\ne0\}$. For $s\subseteq[p]$, extend $\vf_s$ by zero off $s$. For $j\notin S$, $\langle\widetilde{X}_j,f_{0j}\rangle_2=0$ almost surely. Since setting such components to zero leaves the linear predictor unchanged almost surely, we adopt the convention that $\vf_{0S^c}=0$. We assume $(\alpha_0,\vf_{0S})\in B_\oplus^q$. The population and empirical
covariance operators of the transformed predictors are
$
T=\mathbb{E}\left[\widetilde{\vX}\otimes \widetilde{\vX}\right]=(T^{(i,j)})_{i,j\in [p]},
\;\;
T_n=n^{-1}\sum_{i=1}^n\widetilde{\vX}_i\otimes\widetilde{\vX}_i.
$
Let
$
T^{(j,j)}\phi_{j,k}
=
\mu_{j,k}\phi_{j,k},
\;\;
\mu_{j,1}\ge\mu_{j,2}\ge\cdots\ge0$
be the eigenvalue decomposition of $T^{(j,j)}$.

Model selection concerns only the $ p$ functional predictor groups; the intercept is included in every candidate model. For $s\subseteq[p]$ the parameter pair is $ (\alpha,\vf_{s})\in\mathbb{R}\oplus L_2^{|s|}$.
Define the augmented predictor as $ \bar{\vX}_{i,s}=(1,\widetilde{\vX}_{i,s})$.
On $\mathbb{R}\oplus L_2^{|s|}$ the same outer product uses the direct-sum inner product, leading to
$
(\bar{\vX}_{i,s}\otimes\bar{\vX}_{i,s})(\alpha,\vf_s)
 =\bar{\vX}_{i,s}\langle\bar{\vX}_{i,s},(\alpha,\vf_s)\rangle_\oplus
 =\bar{\vX}_{i,s}\{\alpha+\langle\widetilde{\vX}_{i,s},\vf_s\rangle_2\}.
$
Denote $\bar{\mathbf{I}}_{s}=\operatorname{diag}(1,\mathbf{I}_{s})$ and $Q^{(s,s)}=\operatorname{diag}\{T^{(j,j)}:j\in s\}$, where $\mathbf{I}_j$ is the identity on $L_2$ and $\mathbf{I}_s=\operatorname{diag}(\mathbf{I}_j:j\in s)$.
The empirical Hessian for the intercept and slopes in $ s$ is
$
\bar{H}_{n}^{(s,s)}(\alpha,\vf)=n^{-1}\sum_{i=1}^n\psi''\left\{\theta_i(\alpha,\vf)\right\}
 \bar{\vX}_{i,s}\otimes \bar{\vX}_{i,s}.
$
For $ A,B\subseteq[p]$, the functional block with rows in $A$ and columns in $ B$ is
$
 H_{n}^{(A,B)}(\alpha,\vf)=n^{-1}\sum_{i=1}^n\psi''\{\theta_i(\alpha,\vf)\}
 \widetilde{\vX}_{i,A}\otimes\widetilde{\vX}_{i,B}.
$
When $ B=A=s$, $H_{n}^{(s,s)}$ is the lower-right block of $ \bar{H}_{n}^{(s,s)}$.
At the true parameter, define $H_0^{(A,B)}=\mathbb{E}\left[H_n^{(A,B)}(\alpha_0,\vf_0)\right]$.

\subsection{Oracle Minimax Lower Bound}

We first characterize the fundamental limits of prediction when the true active set $S$ is known. This oracle setting provides a benchmark for assessing the performance of post-selection estimators.

\begin{assumption}
\label{def:active-covariance-class}
Let $r>1/2$ be fixed. Denote by $\mathcal{P}(r)$ the class of positive, self-adjoint, trace-class covariance operators $T^{(S,S)}$ on $L_2^q$ that satisfy the following conditions. (1) There exist constants $\tau$ and $c_T\geq 1$ such that, for all $j\in S$,
$
\bopnorm{T^{(j,j)}}{2}{2}=1,
\;\text{and}\;
\operatorname{tr}\{T^{(j,j)}\}\le\tau;\;\mu_{j,k}\le c_Tk^{-2r},\;k\geq 1.
$ (2)
There exists a
universal constant $\overline{\kappa}_T\ge 1$ such that
\begin{eqnarray*}
&& \sup_{\xi>0}
\bopnorm{
\left\{Q^{(S,S)}+\xi \mathbf{I}_S\right\}^{-1/2}
\left\{T^{(S,S)}+\xi \mathbf{I}_S\right\}
\left\{Q^{(S,S)}+\xi \mathbf{I}_S\right\}^{-1/2}
}{2}{2}
\le
\overline{\kappa}_T.
\end{eqnarray*}
\end{assumption}

\begin{remark}
Condition~(1) combines the spectral decay requirement in Condition~5 of \citet{guo2025variable} with the normalization in their Condition~2, while condition~(2) corresponds to their operator norm bound. The former controls the spectral complexity of individual functional predictors, while the latter controls dependence among the active predictors.
\end{remark}

\begin{assumption}
\label{ass:t1-3}
The log-partition function $ \psi$ is finite on $ \mathbb{R}$.
There exists a constant $c_\psi>0$ such that, for every sufficiently small $\epsilon\in(0,1)$ and all $u,v$ satisfying $|u-v|\le c_\psi\epsilon$,
$
(1-\epsilon)\psi''(v)\le\psi''(u)\le(1+\epsilon)\psi''(v).$
\end{assumption}

\begin{remark}
Assumption~\ref{ass:t1-3} ensures that the conditional variance is relatively stable under small perturbations of the linear predictor. In particular, for any two parameter pairs $(\alpha,\vf)$ and $(\tilde\alpha,\tilde{\vf})$ and any $s\subseteq[p]$,
$
 \max_{i\le n}|\theta_i(\alpha,\vf)-\theta_i(\tilde\alpha,\tilde{\vf})|\le c_\psi\epsilon$ implies $
 (1-\epsilon)\bar{H}_{n}^{(s,s)}(\tilde\alpha,\tilde{\vf})\preceq \bar {H}_{n}^{(s,s)}(\alpha,\vf)
 \preceq(1+\epsilon)\bar {H}_{n}^{(s,s)}(\tilde\alpha,\tilde{\vf}).
$
This assumption is satisfied by Gaussian linear, logistic, and Poisson regression models. A related condition on the information matrix in a neighbourhood of the true parameter is imposed in \citet[Condition~A5]{chen2012extended}.
\end{remark}

Let $\mathbb{P}$ and $\mathbb{P}_n$ denote the population and empirical measures, respectively. For the candidate and true linear predictors, write
$
 \theta=\alpha+\langle\widetilde{\vX},\vf\rangle_2,\;\;
\theta_{0}=\alpha_{0}+\langle\widetilde{\vX},\vf_{0}\rangle_{2}. $ The conditional law $\mathbb{P}_{\alpha,\vf}(\cdot\mid\widetilde{\vX})$ has mean
$m_{\alpha,\vf}=\psi'(\theta)$. Write
$\ell_{\alpha,\vf}=\psi(\theta)-Y\theta$, so that
$L_n(\alpha,\vf)=\mathbb{P}_n\ell_{\alpha,\vf}$. For two probability measures $\mathbb{P}\ll\mathbb{Q}$, $
D_{\rm KL}(\mathbb{P}\|\mathbb{Q})$ denotes the Kullback--Leibler divergence. Under the true model, the excess likelihood risk is given by
$
L(\alpha,\vf)
=
\mathbb{P}\left(
\ell_{\alpha,\vf}
-
\ell_{\alpha_0,\vf_0}
\right)=
\mathbb{E}_{\widetilde{\vX}}\left[
D_{\rm KL}
\left\{
\mathbb{P}_{\alpha_0,\vf_0}
(\cdot\mid\widetilde{\vX})
\|
\mathbb{P}_{\alpha,\vf}
(\cdot\mid\widetilde{\vX})
\right\}
\right].
$
We also consider the conditional-mean prediction error
\citep[Section~5]{lin2024hypothesis} and the linear-predictor error, defined by
\begin{eqnarray*}
\mathcal{R}\bigl((\alpha,\vf),(\alpha_0,\vf_0)\bigr)
&=&
\mathbb{P}\left[
\left\{
\psi'(\theta)-\psi'(\theta_0)
\right\}^2
\right],\\
d^2\bigl((\alpha,\vf),(\alpha_0,\vf_0)\bigr)
&=&
\mathbb{P}\left[(\theta-\theta_0)^2\right]=
(\alpha-\alpha_0)^2
+
\left\langle
\vf-\vf_0,
T(\vf-\vf_0)
\right\rangle_2.
\end{eqnarray*}
For any two parameter pairs, $ d^2$ and $\mathcal{R}$ are defined analogously using their respective linear predictors. For an estimated parameter, these risks are evaluated on an independent observation, conditional on the training sample.
The following theorem establishes a common minimax lower bound for the two prediction errors and the excess likelihood risk in the oracle setting.

\begin{theorem}[Oracle minimax lower bound]
\label{thm:t3-oracle-lower-fglm}
Suppose Assumptions~\ref{def:active-covariance-class} and
\ref{ass:t1-3} hold, with $q\ge 1$, $q/n\to0$ and $\tau>1$.
Then
\[
\lim_{a\downarrow0}
\liminf_{n\to\infty}
\inf_{\widehat{\alpha}_S,\widehat{\vf}_S}
\sup_{\substack{
T^{(S,S)}\in\mathcal{P}(r)\\
(\alpha_0,\vf_{0S})\in B_\oplus^q}
}
\mathbb{P}\bigg[
\Delta \ge a\,(q/n)^{2r/(2r+1)}\bigg]=1,
\]
where $\Delta=\min\left\{
d^2\bigl(
(\widehat{\alpha}_S,\widehat{\vf}_S),
(\alpha_0,\vf_{0S})
\bigr),
L(\widehat{\alpha}_S,\widehat{\vf}_S),
\mathcal{R}\bigl(
(\widehat{\alpha}_S,\widehat{\vf}_S),
(\alpha_0,\vf_{0S})
\bigr)
\right\}$.

\end{theorem}

\begin{remark}
The lower bound in
Theorem~\ref{thm:t3-oracle-lower-fglm} matches that of \citet[Theorem~3]{guo2025variable} for high-dimensional functional linear regression
and, when $q=1$, recovers the minimax prediction rate of \citet[Theorems~1--2]{cai2012minimax}.
\end{remark}

\subsection{Post-selection RKHS Ridge Estimation}

The oracle lower bound provides a benchmark for prediction, but the active set $S$ is unknown in practice. We therefore consider ridge estimation after model selection, with $\widehat{S}$ denoting the selected support. For any candidate support $s$, define the ridge objective with regularization parameter $\lambda>0$ and the corresponding ridge estimator by
\begin{eqnarray}
&& J_{n,s}(\alpha,\vf_{s};\lambda)
=L_n(\alpha,\vf_{s})+\frac{\lambda}{2}\|\vf_s\|_2^2,\;\;
(\breve{\alpha}_s,\breve{\vf}_s)
=\arg\min_{\alpha\in\mathbb{R},\,\vf_s\in L_2^{|s|}}
J_{n,s}(\alpha,\vf_{s};\widetilde{\lambda}_s).
\label{eq:intercept-ridge-refit}
\end{eqnarray}
The corresponding fitted linear predictor is
$\breve{\theta}_{i,s}
=\breve{\alpha}_s
+\langle\widetilde{\vX}_{i,s},\breve{\vf}_s\rangle_2.
$
On $\widehat{S}$, the coefficient function estimators are
$\breve{\beta}_j=L_{K_j}^{1/2}\breve{f}_j$ for $j\in \widehat{S}$ and $\breve{\beta}_j=0
$ otherwise.
To attain the oracle prediction rate, we choose the ridge regularization parameter $\widetilde{\lambda}_s$ such that, uniformly over $1\le|s|\le Kq$,
\begin{eqnarray}
&& \widetilde{\lambda}_s\asymp(|s|/n)^{2r/(2r+1)},
\label{eq:febic_lambda_scale}
\end{eqnarray}
where $K>1$ is fixed.

\begin{assumption}
\label{ass:subGauss}

There exists a constant $K_X<\infty$ such that, for every
$\vh\in L_2^p$ and $t\in\mathbb{R}$,
$
\mathbb{E}
\left[\exp\left\{
t\langle\widetilde{\vX},\vh\rangle_2
\right\}\right]
\le
\exp\left\{
\frac{K_X^2t^2}{2}
\langle \vh,T\vh\rangle_2
\right\}.
$
\end{assumption}

\begin{assumption}
\label{ass:febic_growth}
As $n\to\infty$, $p$ and $q$ satisfy
$
q\log p=o(n),
\;\;
\log q=o(\log p).
$
\end{assumption}
\begin{remark}
Assumption \ref{ass:febic_growth} holds, for example, if $q=O(n^b)$ and $\log p\asymp n^{\kappa}$, where $b>0,\kappa>0$ and $b+\kappa<1.$
\end{remark}

\begin{theorem}[Post-selection minimax upper bound]
\label{thm:t4-post-selection-refit}
Let $q\ge1$. Suppose Assumptions
\ref{def:active-covariance-class}--\ref{ass:febic_growth} hold and
the ridge regularization parameter $\widetilde{\lambda}_s$ satisfies
\eqref{eq:febic_lambda_scale}.
Let $\widehat{S}$ be a data-dependent selector such that
\begin{eqnarray}
&& \label{consistencyhatS}
\lim_{n\to\infty}
\sup_{\substack{
T^{(S,S)}\in\mathcal{P}(r),\;
(\alpha_0,\vf_{0S})\in B_\oplus^q}
}
\mathbb{P}(\widehat{S}\ne S)
=
0.
\end{eqnarray}
All constants in the assumptions and in
\eqref{eq:febic_lambda_scale} are uniform over the parameter class in \eqref{consistencyhatS}. Then the refit estimator defined in
\eqref{eq:intercept-ridge-refit} satisfies
\[\lim_{M\to\infty}
\limsup_{n\to\infty}
\sup_{\substack{
T^{(S,S)}\in\mathcal{P}(r),\;
(\alpha_0,\vf_{0S})\in B_\oplus^q}
}
\mathbb{P}\bigg[\Delta \ge M (q/n)^{2r/(2r+1)}\bigg]=0,
\]
where $\Delta=\max\left\{
d^2\bigl(
(\breve{\alpha}_{\widehat{S}},
\breve{\vf}_{\widehat{S}}),
(\alpha_0,\vf_0)
\bigr),
L(\breve{\alpha}_{\widehat{S}},
\breve{\vf}_{\widehat{S}}),
\mathcal{R}\bigl(
(\breve{\alpha}_{\widehat{S}},
\breve{\vf}_{\widehat{S}}),
(\alpha_0,\vf_0)
\bigr)
\right\}$.
\end{theorem}

\begin{remark}Together with Theorem \ref{thm:t3-oracle-lower-fglm},
Theorem~\ref{thm:t4-post-selection-refit} establishes the minimax optimality of post-selection RKHS ridge estimation under uniformly consistent support recovery, paralleling \citet[Theorem~4]{guo2025variable} for functional linear regression.
This result motivates the development of a selection-consistent criterion in the next section.
\end{remark}

\section{Functional Extended Bayesian Information Criterion (FEBIC)}
\label{sec:thmfebic}

Let $\mathcal{S}_n$ denote a possibly data-dependent collection of candidate supports. We propose the Functional Extended Bayesian Information Criterion (FEBIC) for selecting a support from $\mathcal{S}_n$. Motivated by the Bayesian formulations underlying BIC and EBIC
\citep{schwarz1978estimating,chen2008extended},
we compare candidate models through their posterior probabilities. The resulting criterion accounts for both the estimation complexity of coefficient functions and the multiplicity of candidate supports.

Write $\vY_n=(Y_1,\ldots,Y_n)^\top$ and let $\pi(s)$ denote the
prior probability assigned to the support $s$.
Conditional on the predictors, let
$
V_s=\operatorname{span}\{
\widetilde{\vX}_{i,s}:1\leq i\le n
\}
$
and $p_s=\dim V_s$. For FEBIC set $\lambda_s=\lambda_0/n$ on every support, with fixed $\lambda_0>0$.
Projection of $\vf_s$ onto $V_s$ leaves all sample linear predictors unchanged and
cannot increase the ridge penalty. We use the same improper flat measure
$\mathrm{d}\alpha$ for the intercept across all models,
so its arbitrary normalizing constant cancels in posterior model comparisons. We define the marginal
likelihood as
$
m(\vY_n\mid s)
=
\int_{\mathbb{R}\times V_s}
e^{-nL_n(\alpha,\vf_s)}
p(\vf_s\mid\lambda_s)
\,\mathrm{d}\alpha\,\mathrm{d}\vf_s,
$
where $p(\vf_s\mid\lambda_s)$ denotes the Gaussian density of $\vf_s$ on $V_s$, defined with respect to the Lebesgue measure induced by an orthonormal coordinate system on $V_s$. Likelihood factors common to all supports are omitted.
By Bayes' theorem, the posterior probability of $s$ is proportional
to $m(\vY_n\mid s)\pi(s)$. Hence, maximizing the posterior model probability is equivalent to minimizing
$
-2\log\{m(\vY_n\mid s)\pi(s)\}
=
-2\log m(\vY_n\mid s)-2\log\pi(s).
$

In orthonormal coordinates on $V_s$, the Gaussian prior has precision matrix $\lambda_0\mathbf{I}_{p_s}$, since $n\lambda_s=\lambda_0$.
Write the scaled log integrand as
\begin{eqnarray*}
&& q_s(\alpha,\vf_s\mid\vY_n,\lambda_s)
=
-L_n(\alpha,\vf_s)
+\frac{1}{n}\log p(\vf_s\mid\lambda_s)=
-J_{n,s}(\alpha,\vf_s;\lambda_s)
+\frac{p_s}{2n}\log\frac{\lambda_0}{2\pi},
\end{eqnarray*}
so that
$
m(\vY_n\mid s)
=
\int_{\mathbb{R}\times V_s}
\exp\left\{
nq_s(\alpha,\vf_s\mid\vY_n,\lambda_s)
\right\}
\,\mathrm{d}\alpha\,\mathrm{d}\vf_s.
$
For $\lambda_s=\lambda_0/n$, the ridge mode is
$(\breve\alpha_s^{\,0},\breve{\vf}_s^{\,0})
=\argmin_{\alpha\in\mathbb{R},\,\vf_s\in V_s}
J_{n,s}(\alpha,\vf_s;\lambda_s)$.
Let
$\bar{\mathbf{I}}_s^{\,0}
=\operatorname{diag}(0,\mathbf{I}_s)$
on $\mathbb{R}\oplus L_2^{|s|}$.
Evaluated at this mode, the negative Hessian of $q_s$ on
$\mathbb{R}\oplus V_s$ is
$
Q_{\lambda_s}
=
-\nabla^2 q_s(
\breve\alpha_s^{0},\breve{\vf}_s^{0}
\mid\vY_n,\lambda_s
)
=
\bar{H}_n^{(s,s)}(
\breve\alpha_s^{0},\breve{\vf}_s^{0}
)
+
\lambda_s\bar{\mathbf{I}}_s^{\,0}.
$
The Laplace approximation gives
\begin{eqnarray*}
-2\log m(\vY_n\mid s)
&\simeq&
-2nq_s(
\breve\alpha_s^{0},\breve{\vf}_s^{0}
\mid\vY_n,\lambda_s
)
+(p_s+1)\log\frac{n}{2\pi}
+\log\det Q_{\lambda_s}\\
&=&
2nJ_{n,s}(
\breve\alpha_s^{0},\breve{\vf}_s^{0}
;\lambda_s)
+(p_s+1)\log\frac{n}{2\pi}
-p_s\log\frac{\lambda_0}{2\pi}
+\log\det Q_{\lambda_s}\\
&=&
2nJ_{n,s}(
\breve\alpha_s^{0},\breve{\vf}_s^{0}
;\lambda_s)
+\log\det\left\{
\bar{\mathbf{I}}_s^{\,0}
+\frac{n}{\lambda_0}
\bar{H}_n^{(s,s)}(
\breve\alpha_s^{0},\breve{\vf}_s^{0}
)
\right\}
+\log\frac{\lambda_0}{2\pi}.
\end{eqnarray*}
Here
$
\det\left\{
n\lambda_0^{-1}Q_{\lambda_s}
\right\}
=
\left(n\lambda_0^{-1}\right)^{p_s+1}
\det Q_{\lambda_s},
$
and $\log\{\lambda_0/(2\pi)\}$ is common to all supports. The determinant is therefore well defined as a finite-dimensional determinant, since the operator acts as the identity on
$\{0\}\oplus V_s^\perp$.
To account for the multiplicity of candidate supports, we specify a model prior. Following \citet[Section~2]{chen2008extended}, we assign the prior probability
$\pi(s)\propto\binom{p}{|s|}^{-\gamma}$, $\gamma\ge0$, to each functional support. The intercept is included in every model.
At $\gamma=0$, the support prior is uniform.
Combining the marginal-likelihood approximation with the model prior, and dividing by $2n$, yields the proposed criterion
\begin{eqnarray*}
&& \operatorname{FEBIC}_\gamma(s)
=
J_{n,s}(\breve{\alpha}_s^{0},\breve{\vf}_s^{0};\lambda_s)
+\frac{1}{2n}
\log\det\left\{
\bar{\mathbf{I}}_s^{\,0}
+\frac{n}{\lambda_0}
\bar{H}_n^{(s,s)}(
\breve{\alpha}_s^{0},\breve{\vf}_s^{0}
)
\right\}
+\frac{\gamma}{n}\log\binom{p}{|s|}.
\end{eqnarray*}

The criterion also accommodates the intercept-only model. For $s=\varnothing$, $p_s=0$ and $\binom{p}{0}=1$.
The intercept-only objective is
$
J_{n,\varnothing}(\alpha,\vzero;\lambda_0/n)
=
\psi(\alpha)-\alpha\overline Y,
$
where
$\overline Y=n^{-1}\sum_{i=1}^nY_i$.
Whenever the intercept-only model admits a finite minimizer $\breve\alpha_\varnothing$, it satisfies
$\psi'(\breve\alpha_\varnothing)=\overline Y$, and
$
\operatorname{FEBIC}_\gamma(\varnothing)
=
L_n(\breve\alpha_\varnothing,\vzero)
+(2n)^{-1}
\log\left\{
n\lambda_0^{-1}
\psi''(\breve\alpha_\varnothing)
\right\}.
$

\begin{remark}
Since $\psi'$ is strictly increasing, each value in
$\psi'(\mathbb{R})=\{\psi'(t):t\in\mathbb{R}\}$
corresponds to a unique finite intercept.
Under Assumptions~\ref{def:active-covariance-class}--\ref{ass:subGauss},
we have
\mbox{$\mathbb{P}\{\overline Y\in\psi'(\mathbb{R})\}\ge 1-C/n$}.
\end{remark}

\subsection{Connection of FEBIC to BIC and EBIC}
\label{sec:logdet_finite}
We next consider the finite-rank setting to clarify the relationship between FEBIC and the classical BIC and EBIC. Suppose that each marginal covariance operator has finite rank
$d_j=\operatorname{rank}(T^{(j,j)})<\infty$.
Represent $f_j$ by its projection onto
$\operatorname{span}\{\phi_{j,1},\ldots,\phi_{j,d_j}\}$.
Since $\widetilde{X}_{ij}$ lies in this span almost surely, this projection leaves the linear predictor unchanged, yielding
$
\theta_i(\alpha,\vf_s)
=
\alpha+\sum_{j\in s}
\langle\widetilde{X}_{ij},f_j\rangle_2=
\alpha+\sum_{j\in s}\sum_{\ell=1}^{d_j}
\langle\widetilde{X}_{ij},\phi_{j,\ell}\rangle_2
\langle f_j,\phi_{j,\ell}\rangle_2.
$
Consequently, on support $s$, the H-GFLM reduces to a GLM with
$|s|$ predictor groups and
$d_s=\sum_{j\in s}d_j$ slope coordinates.
Let $
 (\widehat{\alpha}_s^{\rm fin},\widehat{\vf}_s^{\rm fin})
$
denote the unpenalized estimator in these finite-dimensional eigenspaces, defined by
$
 (\widehat{\alpha}_s^{\rm fin},\widehat{\vf}_s^{\rm fin})
 \in \argmin_{\alpha\in\mathbb{R},\,\vf_s\in
       \bigoplus\nolimits_{j\in s}\operatorname{ran}T^{(j,j)}}
 L_n(\alpha,\vf_{s}).$
The BIC penalty accounts for the $d_s$ slope coordinates and one intercept \citep{schwarz1978estimating}, yielding
$
\operatorname{BIC}(s)
=
L_n(\widehat{\alpha}_s^{\rm fin},
\widehat{\vf}_s^{\rm fin})
+
\frac{(d_s+1)\log n}{2n}.
$
Under the group-support prior specified above, the
finite-dimensional EBIC is
$
\operatorname{EBIC}_\gamma(s)
=
\operatorname{BIC}(s)
+
n^{-1}\gamma \log\binom{p}{|s|}.
$

\citet{konishi2004bayesian} applied a penalized BIC to finite-dimensional radial basis function networks, minimizing the criterion over the smoothing parameter within each
candidate model and comparing the resulting minima to select the number of basis functions.
For finite-rank predictors, FEBIC likewise uses the Hessian of the ridge-penalized
objective to compute its log-determinant term. Each selected predictor contributes a
block of slope coefficients. Proposition~\ref{prop:logdet-group-EBIC}
establishes that FEBIC is then asymptotically equivalent to group EBIC under the specified prior on predictor sets.

\begin{proposition}
\label{prop:logdet-group-EBIC}
Take $\lambda_s=\lambda_0/n$ with fixed $\lambda_0>0$.
Suppose that the unpenalized fits
$(\widehat{\alpha}_s^{\rm fin},
\widehat{\vf}_s^{\rm fin})$
exist and satisfy, uniformly over nonempty $s\in\mathcal{S}_n$,
$
\left\|
(\widehat{\alpha}_s^{\rm fin},
\widehat{\vf}_s^{\rm fin})
\right\|_\oplus^2
=
O_{\mathbb{P}}(d_s+1),
\;\;
c\mathbf{I}_{d_s+1}
\preceq
\bar{H}_n^{(s,s)}(
\breve{\alpha}_s^{0},\breve{\vf}_s^{0}
)
\preceq
C\mathbf{I}_{d_s+1},
$
for some fixed constants $0<c\le C<\infty$, with the stated information bounds holding uniformly over these coordinates
with probability tending to one.
Under Assumption~\ref{ass:febic_growth}, uniformly over
these supports,
$
\operatorname{FEBIC}_\gamma(s)
=
\operatorname{EBIC}_\gamma(s)
+
O_{\mathbb{P}}\left((d_s+1)/n\right).
$
\end{proposition}

\begin{remark}
\citet[Section~2]{chen2008extended} derive the additional EBIC penalty
by counting models within each class of equal dimension.
When all groups have a common rank $d$, there are $\binom{p}{k}$ candidate models of size $k$, each with $dk$ slope coefficients
and an intercept. Applying their construction to group supports yields
$
\operatorname{EBIC}_\gamma(s)
=L_n(\widehat\alpha_s^{\rm fin},\widehat{\vf}_s^{\rm fin})
+(2n)^{-1}(dk+1)\log n
+n^{-1}\gamma\log\binom{p}{k},
$
which reduces to the conventional EBIC for scalar predictors when $d=1$.
For heterogeneous group ranks, the BIC penalty accounts for the total
number of parameters, $d_s+1=1+\sum_{j\in s}d_j$, while the prior on
group supports retains the additional penalty
$n^{-1}\gamma\log\binom{p}{k}$.
For $s\supset S$,
$
d_s-d_S
=\sum_{j\in s\setminus S}d_j
\ge d_{\min}|s\setminus S|,
$
where $d_{\min}=\min_{j\le p}d_j$. Thus, each additional group incurs
a BIC penalty of at least $d_{\min}\log n/(2n)$.
Absorbing the $O_{\mathbb{P}}\{(d_s+1)/n\}$ remainder in
Proposition~\ref{prop:logdet-group-EBIC} into the dimension penalty,
we obtain, uniformly over nonempty candidate supports,
$
\operatorname{FEBIC}_\gamma(s)
=L_n(\widehat\alpha_s^{\rm fin},\widehat{\vf}_s^{\rm fin})
+(2n)^{-1}(d_s+1)\{\log n+O_{\mathbb{P}}(1)\}
+n^{-1}\gamma\log\binom{p}{k}.
$
Thus, FEBIC recovers the leading-order form of group EBIC while accommodating heterogeneous group dimensions.
\end{remark}

\subsection{Selection Consistency of FEBIC}
\label{sec:logdet_polynomial}

We now establish selection consistency of FEBIC over the candidate collection $\mathcal{S}_n$. The assumptions below regulate the covariance structure, the growth of the model space, the coverage and complexity of the candidate collection, and the strength of the active signals.

\begin{assumption}
\label{ass:febic_spectral_complexity}
For every $s\subset[p]$ with $1\le|s|\le(K+1)q$, Assumption~\ref{def:active-covariance-class} holds with $S$ replaced by $s$, with the same constants.
\end{assumption}

\begin{remark}
Assumption~\ref{ass:febic_spectral_complexity} extends the covariance requirements imposed on the active support to all supports relevant for model comparison. It provides a support-wise analogue of \cite[Conditions~2 and~5]{guo2025variable}.

\end{remark}

\begin{assumption}
\label{ass:logdet_polynomial_growth}
Assume that $p\to\infty$ and $q\geq 1$. Define
$\chi=\min\{3/2,2-1/(2r)\}>1$. Suppose that
$
q=o\left(
n^{(\chi-1)\{1-1/(2r)\}/\chi}
\right),
\;\;
q\log p=O\left(n^{1/\chi}\right),
\;\;
\log q=o(\log p),
$
where $r>1/2$ is as in Assumption~\ref{def:active-covariance-class}.
\end{assumption}

\begin{remark}
Assumption~\ref{ass:logdet_polynomial_growth} controls the growth of the active set and the complexity of the competing model space relative to the sample size.
The growth restrictions on $q$ and $q\log p$ can equivalently be expressed as
$
q=\begin{cases}
o\!\left(n^{(2r-1)^2/\{2r(4r-1)\}}\right),&1/2<r<1,\\
o\!\left(n^{(2r-1)/(6r)}\right),&r\geq 1,
\end{cases},\;\;
q\log p=\begin{cases}
O\!\left(n^{2r/(4r-1)}\right),&1/2<r<1,\\
O(n^{2/3}),&r\geq 1.
\end{cases}
$
For $r\geq 1$, an admissible regime is
$
q\asymp n^b,\;\; \log p\asymp n^\kappa,\;\; 0\le b<(2r-1)/(6r),\;\; 0<\kappa\le 2/3-b.
$
More rapid decay of the covariance eigenvalues permits faster growth of the number of active predictors relative to the sample size. As shown in Theorem~\ref{thm:t4-post-selection-refit}, the weaker growth conditions in Assumption~\ref{ass:febic_growth} suffice for post-selection ridge refitting. Assumption~\ref{ass:logdet_polynomial_growth} tightens the bound on $q\log p$ from $o(n)$ to $O(n^{1/\chi})$, with $\chi>1$, and further restricts $q$ through the eigenvalue decay rate $r$.
Establishing FEBIC selection consistency requires uniform control of both the fitted ridge objective and the log-determinant penalty across competing supports.
These restrictions reflect both the number of possible supports, with $\log\binom{p}{q}\sim q\log p$ at size $q$, and the upper bound on the effective dimension of each functional group, of order $n^{1/(2r)}$ at $\lambda_s=\lambda_0/n$.
\end{remark}

\begin{assumption}
\label{ass:febic_path}
Under the joint law at $(\alpha_0,\vf_0)$, the candidate path
$\mathcal{S}_n$ satisfies, for some $\delta_n\in[0,1]$,
$
\mathbb{P}\left(
S\in\mathcal{S}_n,
\;\;
\max_{s\in\mathcal{S}_n}|s|\le Kq
\right)
\geq 1-\delta_n.
$
\end{assumption}

\begin{remark}
The candidate-path condition allows FEBIC to accommodate a broad
range of candidate-model generation procedures. For example, the spline
group lasso \citep[Section~2]{gertheiss2013variable} and feature
selection for functional classification (FSFC) \citep[Section~2.4]{boschi2024fsfc} generate candidate paths of the form
$
\mathcal{S}_n
=\{\widehat{S}(\boldsymbol\lambda):
\boldsymbol\lambda\in\Lambda_n\},
$
where $\Lambda_n$ is a tuning grid that may be refined as $n$ increases.
Suppose that there exists $\boldsymbol\lambda_n\in\Lambda_n$ such that
$\mathbb{P}\{\widehat{S}(\boldsymbol\lambda_n)=S\}\to1$. Since $q$ is unknown, following \citet{luo2014sequential}, one may restrict the candidate path using a sample-size-dependent constraint
$
\mathcal{S}_n^{(c)}
=\{s\in\mathcal{S}_n:|s|\le\lfloor cn\rfloor\},
$
for some fixed $0<c<1$. By Assumption~\ref{ass:logdet_polynomial_growth}, $q=o(n)$,
so $q\le\lfloor cn\rfloor$ for all sufficiently large $n$. Hence
$
\mathbb{P}\{S\in\mathcal{S}_n^{(c)}\}
=\mathbb{P}\{S\in\mathcal{S}_n\}
\ge \mathbb{P}\{\widehat{S}(\boldsymbol\lambda_n)=S\}
\longrightarrow 1.
$
However, since $\lfloor cn\rfloor/q\to\infty$, this restriction
alone is insufficient to ensure the model size control required
by Assumption~\ref{ass:febic_path}, namely,
$
\mathbb{P}\!\left\{
\max_{s\in\mathcal{S}_n^{(c)}}|s|\le Kq
\right\}\longrightarrow 1.
$
The condition $\mathbb{P}\{S\in\mathcal{S}_n\}\to1$ is supported by existing selection consistency results for functional regression.
For fixed $p$ and $q$, \citet[Theorem~1]{lian2013shrinkage}
establishes selection consistency for a group SCAD estimator
based on empirical functional principal components.
Allowing both $p$ and $q$ to diverge,
\citet[Theorem~1 and Corollary~1]{fan2015functional}
establish exact support recovery for a local minimizer of
group-penalized least squares with Gaussian errors under
appropriate growth conditions.
\end{remark}

\begin{assumption}
\label{ass:febic_compatibility}
There exists a fixed constant $\underline{\kappa}_T>0$ such that, for every support $s$ satisfying
$|s|\le Kq$ and every $\vh=(h_j)_{j\in s\cup S}\in L_2^{|s\cup S|}$,
\begin{eqnarray*}
&& \mathbb{E}\left[\left(
\sum_{j\in s\cup S}\langle \widetilde{X}_j,h_j\rangle_2
\right)^2\right]
\ge
\underline{\kappa}_T
\sum_{j\in s\cup S}\mathbb{E}\left[\langle \widetilde{X}_j,h_j\rangle_2^2\right].
\end{eqnarray*}
\end{assumption}
\begin{remark}
Over the combined support $s\cup S$, Assumptions~\ref{ass:febic_spectral_complexity} and~\ref{ass:febic_compatibility} imply
$
\underline{\kappa}_T Q^{(s\cup S,s\cup S)}
\preceq
T^{(s\cup S,s\cup S)}
\preceq
\overline{\kappa}_T Q^{(s\cup S,s\cup S)},
\;\; |s|\le Kq.
$ The lower bound prevents cancellation among functional groups on the combined support, while the upper bound extends equation~(3.3) of
\citet{guo2025variable} to these supports.
Uncorrelated groups satisfy both bounds with
$\underline{\kappa}_T=\overline{\kappa}_T=1$.
\end{remark}

\begin{assumption}[Spectral lower bound]
\label{ass:logdet_polynomial}
For a fixed $\underline c_T>0$ and $r$ as in Assumption~\ref{def:active-covariance-class},
$
\mu_{j,\ell}\ge\underline c_T\ell^{-2r},\;\; j\le p,\;\;\ell\geq 1.
$
\end{assumption}

\begin{remark}
Proposition~3 and Corollary~2 of \cite{guo2025variable}, applied with $S$ replaced by $s\cup S$, imply that
the decreasing eigenvalues
$\{\mu_{s\cup S,\ell}:\ell\ge 1\}$ of
$T^{(s\cup S,s\cup S)}$ satisfy
$
\mu_{s\cup S,\,|s\cup S|(k-1)+j}
\le
\overline{\kappa}_T c_T k^{-2r},
\;\;
k\ge 1,\;\; j=1,\ldots,|s\cup S|.
$
For each functional predictor, Assumptions~\ref{ass:febic_spectral_complexity} and~\ref{ass:logdet_polynomial} imply
$
\underline c_T\ell^{-2r}\le\mu_{j,\ell}\le c_T\ell^{-2r},\;\; j\le p,\;\;\ell\geq 1.
$
For a single functional predictor, these bounds reduce to the spectral condition imposed on the RKHS-transformed covariance operator in Theorems~1--2 of \citet{cai2012minimax}.
\end{remark}

\begin{assumption}
\label{ass:logdet_signal}
Let $G_n^2=\min_{j\in S}\|(T^{(j,j)})^{1/2}f_{0j}\|_2^2$ denote the signal strength.
\begin{eqnarray}
&& n^{1/(2r)}+q\log p=o(nG_n^2).
\label{eq:febic_min_signal}
\end{eqnarray}
\end{assumption}

\begin{remark}
With $p_n=p$ and $p_{0n}=q$, the minimum-signal condition in
equation~(2) of \citet{luo2013extended} becomes
$
q\log p=o\left(n\min_{j\in S}|\beta_{nj}|^2\right).
$
For functional predictors, Assumption~\ref{ass:logdet_signal}
takes the form
$
q\log p+n^{1/(2r)}
=o(nG_n^2),
$
retaining the model-count term $q\log p$ while introducing the additional term $n^{1/(2r)}$ for the spectral complexity of each functional predictor.
\end{remark}

\begin{theorem}[Selection consistency]
\label{thm:logdet-polynomial}
For every candidate support, take
$\lambda_s=\lambda_0/n$ with fixed $\lambda_0>0$.
Suppose that Assumptions~\ref{ass:t1-3}--\ref{ass:subGauss}
and
\ref{ass:febic_spectral_complexity}--\ref{ass:logdet_signal}
hold, and that $\delta_n\to0$ in Assumption~\ref{ass:febic_path}.
If a fixed $\gamma\ge0$ satisfies
$
\gamma>1-\log n/(2\log p)
$
for all sufficiently large $n$, then for any measurable minimizer,
$
\widehat{S}_\gamma
\in
\argmin_{s\in\mathcal{S}_n}
\operatorname{FEBIC}_\gamma(s),
\;\;
\mathbb{P}(\widehat{S}_\gamma=S)\longrightarrow  1.
$
\end{theorem}

Theorem~\ref{thm:logdet-polynomial} establishes the selection consistency of FEBIC over the candidate collection, provided that Assumption~\ref{ass:febic_path} and the stated regularity and signal conditions hold. In conjunction with Theorem~\ref{thm:t4-post-selection-refit}, this result links consistent model selection to oracle-rate prediction after ridge refitting. Importantly, the consistency guarantee is formulated for a candidate collection rather than a particular path-generation algorithm. Section~\ref{sec:model} develops a generalized functional elastic-net estimator as one theoretically justified approach to
generating such candidate models.

\section{Functional Elastic-Net Estimator for H-GFLMs}
\label{sec:model}

To construct candidate models for FEBIC, we extend the fEnet of \citet{guo2025variable} from functional linear regression to GFLMs. The resulting estimator provides a computationally tractable candidate-generation procedure with support recovery guarantees.
We define the estimator as
\begin{eqnarray}
(\widehat{\alpha},\widehat{\vf})
&\in&
\argmin_{\substack{
\alpha\in\mathbb{R},\\
\vf\in L_2^p
}}
\left\{
L_n(\alpha,\vf)
+\lambda_1\sum_{j=1}^p\|\Psi_j f_j\|_2
+\frac{\lambda_2}{2}\|\vf\|_2^2
\right\},\nonumber\\
\widehat{\beta}_j
&=&
L_{K_j}^{1/2}\widehat{f}_j
\;\; (j\in[p]),
\;\;
\widehat{S}
=
\{j\in[p]:\widehat{f}_j\ne0\}.
\label{eq:intercept-elastic-net}
\end{eqnarray}

Here $\widehat{\vf}=(\widehat{f}_j)_{j=1}^p$ and
$\lambda_1,\lambda_2>0$ are regularization parameters.
The operator $\Psi_j:L_2\to L_2$ standardizes the $j$th functional
predictor group and may be prespecified or constructed from
the observed predictors.
The group penalty induces sparsity across functional predictors,
whereas the squared $L_2$ penalty controls the RKHS norm and
regularizes the underlying inverse problem. For any support $s$, the gradient and Hessian of the empirical negative log-likelihood with respect to the intercept and the functional coefficients indexed by $s$ are given by
$
\nabla_{\alpha,\vf_s}L_n(\alpha,\vf)
=
n^{-1}\sum_{i=1}^n
\{\psi'(\theta_i)-Y_i\}\bar{\vX}_{i,s},
\;\;
\nabla_{\alpha,\vf_s}^2L_n(\alpha,\vf)
=
\bar{H}_n^{(s,s)}(\alpha,\vf).
$ Since the intercept is unpenalized, any minimizer of
\eqref{eq:intercept-elastic-net}, if it exists,
satisfies the intercept score equation
$
s_{n,\alpha}(\widehat{\alpha},\widehat{\vf})
=
\partial_\alpha
L_n(\widehat{\alpha},\widehat{\vf})
=
\frac{1}{n}\sum_{i=1}^n
\left\{
\psi'(\theta_i(\widehat{\alpha},\widehat{\vf}))
-Y_i
\right\}
=0.
$ To establish support recovery, we introduce the population information operators and the associated regularity conditions.
At the true parameter, define the population functional information blocks by
$
H_0^{(A,B)}
=
\mathbb{E}\left[
\psi''(\theta_{i,0})
\widetilde{\vX}_{i,A}
\otimes
\widetilde{\vX}_{i,B}
\right],
\;\;
A,B\subseteq[p].
$
The information conditions involve the active functional block
$H_0^{(S,S)}$.

\begin{assumption}
\label{ass:t1-1}
Assume that the transformed covariates
$\widetilde{\vX}_1,\ldots,\widetilde{\vX}_n$
are i.i.d.\ centred Gaussian random elements in $L_2^p$
with covariance operator $T$. For all $j\le p$,
$
\bopnorm{T^{(j,j)}}{2}{2}=1,
\;\;
\operatorname{tr}\{T^{(j,j)}\}\le\tau.
$
For fixed $0<\underline\kappa\le\overline\kappa<\infty$,
$
\underline\kappa T^{(S,S)}
\preceq
H_0^{(S,S)}
\preceq
\overline\kappa T^{(S,S)}.
$
\end{assumption}

\begin{remark}
The covariance bounds in Assumption~\ref{ass:t1-1} are
analogous to Condition~2 of \citet{guo2025variable}.
Under the centred Gaussian design, suppose that
$\langle\vf_0,T\vf_0\rangle_2\le C_0$ for some fixed $C_0<\infty$.
For logistic regression, the population information satisfies
$
\underline{\kappa}T^{(S,S)}
\preceq
H_0^{(S,S)}
\preceq
4^{-1} T^{(S,S)},
$
whereas for Poisson regression,
$
e^{-C}T^{(S,S)}
\preceq
H_0^{(S,S)}
\preceq
(1+C_0)e^{C+C_0/2}T^{(S,S)}.
$
Here $\underline{\kappa}>0$ depends only on $C_0$ and $C$.
These examples illustrate how the information comparability
condition can be verified for commonly used generalized response models.
\end{remark}

\begin{assumption}
\label{ass:t1-2}
For each $j=1,\ldots,p$, $\Psi_j:L_2\to L_2$
is self-adjoint and measurable with respect to
$\sigma(\widetilde{X}_{1j},\ldots,\widetilde{X}_{nj})$.
Moreover, there exist fixed constants
$0<C_{\min}\le C_{\max}<\infty$
such that, uniformly in $j$, the spectrum of $\Psi_j$
lies in $[C_{\min},C_{\max}]$ almost surely.
\end{assumption}

\begin{remark}
Following \citet{guo2025variable}, we also consider
$\Psi_j=\bigl(T_n^{(j,j)}+c\,\mathbf{I}_j\bigr)^{1/2}$,
where $c>0$ is fixed and $T_n^{(j,j)}$ denotes the empirical covariance operator
of the transformed observations in group $j$. For this choice, the upper spectral bound
in Assumption~\ref{ass:t1-2} need only hold with high probability.
Under Assumptions~\ref{ass:febic_growth} and~\ref{ass:t1-1}, we may take
$C_{\min}=\sqrt{c}$ and any fixed $C_{\max}>\sqrt{1+c}$.
\end{remark}

We next define quantities that characterize active-inactive dependence and the effective dimension of the active functional subspace. Define
\[
\kappa_H(\lambda_2)=
\bopnorm{
H_0^{(S,S)}
\left(H_0^{(S,S)}+\lambda_2\mathbf{I}_S\right)^{-1}
}{\infty}{\infty}.
\]
The active-to-inactive Gaussian regression operator and the
effective dimension of the active functional predictors are
$
\mathcal{B}_{S^cS}
=
T^{(S^c,S)}
\{T^{(S,S)}\}^{-},
\;\;
N_S(\lambda_2)
=
\operatorname{tr}\left[
T^{(S,S)}
\{T^{(S,S)}+\lambda_2\mathbf{I}_S\}^{-1}
\right].
$
Here $\{T^{(S,S)}\}^{-}$ denotes the Moore--Penrose
inverse of $T^{(S,S)}$, and $\mathcal{B}_{S^cS}$ is understood as the bounded extension of
the corresponding operator product.

\begin{assumption}[Population irrepresentability]
\label{ass:t1-4}
There exists a fixed $\gamma_0\in(0,1/2)$ such that
$
\kappa_H(\lambda_2)
\bopnorm{\mathcal{B}_{S^cS}}{\infty}{\infty}
\le
C_{\min}C^{-1}_{\max}
(1-2\gamma_0).
$
\end{assumption}

\begin{remark}
By Lemma~S.12 of \cite{guo2025variable}, the joint Gaussian
design admits the decomposition
$
\widetilde{\vX}_{i,S^c}
=
\mathcal{B}_{S^cS}\widetilde{\vX}_{i,S}
+
E_{i,S^c},
$
where
$E_{i,S^c}\mathrel{\perp\!\!\!\perp}\widetilde{\vX}_{i,S}$
and
$\mathbb{E}[E_{i,S^c}]=0$. Because $\vf_0$ is supported on $S$, the weight
$\psi''(\theta_{i,0})$ is measurable with respect to
$\widetilde{\vX}_{i,S}$. Consequently,
$
H_0^{(S^c,S)}
=
\mathbb{E}\left[
\psi''(\theta_{i,0})
\widetilde{\vX}_{i,S^c}
\otimes
\widetilde{\vX}_{i,S}
\right]=
\mathcal{B}_{S^cS}H_0^{(S,S)}.
$ For Gaussian regression with unit variance,
$H_0^{(S,S)}=T^{(S,S)}$, so Assumption~\ref{ass:t1-4}
reduces to Condition~3 of \citet{guo2025variable} with margin $2\gamma_0$.
\end{remark}

To control interactions among the active functional groups,
let $D_H^{(S,S)}=\operatorname{diag}\{H_0^{(j,j)}:j\in S\}$
be the block-diagonal part of $H_0^{(S,S)}$ and define
\begin{eqnarray*}
&& a_H(\lambda_2)
=
\bopnorm{
\left(D_H^{(S,S)}+\lambda_2\mathbf{I}_S\right)^{-1/2}
\left(H_0^{(S,S)}-D_H^{(S,S)}\right)
\left(D_H^{(S,S)}+\lambda_2\mathbf{I}_S\right)^{-1/2}
}{\infty}{\infty}.
\end{eqnarray*}

\begin{assumption}
\label{ass:t1-hessian-block}
There exists a constant $a_0$ such that
$
a_H(\lambda_2)\le a_0<1.
$
\end{assumption}

\begin{remark}
Assumption~\ref{ass:t1-hessian-block} controls dependence
among the active functional groups after normalization by
the population ridge information.
For Gaussian regression with unit variance,
$H_0^{(S,S)}=T^{(S,S)}$ and $D_H^{(S,S)}=Q^{(S,S)}$.
Condition~4 of \citet{guo2025variable} instead imposes
$
\bopnorm{
\left(T^{(S,S)}-Q^{(S,S)}\right)
\left(Q^{(S,S)}+\lambda_2\mathbf{I}_S\right)^{-1}
}{\infty}{\infty}
<1.
$
Both conditions provide blockwise control of the regularized
inverse; see Lemma~S.4 of \citet{guo2025variable}.
\end{remark}

The following condition controls the variation in
likelihood curvature over the relevant estimation neighbourhood.

\begin{assumption}
\label{ass:t1-local-predictor}
The tuning parameters satisfy
$
q^2\lambda_1^2\lambda_2^{-1}
\{N_S(\lambda_2)+\log n\}
=o(1).
$
\end{assumption}

\begin{remark}
Assumption~\ref{ass:t1-local-predictor} controls the variation
in likelihood curvature along the estimation path, which is absent in Gaussian linear regression.
Under Assumption~\ref{def:active-covariance-class},
$N_S(\lambda_2)=O(q\lambda_2^{-1/(2r)})$.
Consequently, when
$\lambda_1\asymp\lambda_2\asymp\lambda$,
the condition is satisfied if
$
q^3\lambda^{1-1/(2r)}\to0,
\;\;
q^2\lambda\log n\to0.
$
\end{remark}

We now state the support recovery result.
Let $C_{\vg}>0$ be a sufficiently large
constant, and define
\begin{eqnarray*}
G_{T,n}&=&
\frac{C_{\vg}\underline\kappa^{-1/2}}
{(1-a_0)\lambda_2^{1/2}}
\left\{
\left(C_{\max}+\dfrac{1}{4}\right)\lambda_1
+\lambda_2\|\vf_{0S}\|_\infty
\right\},\\
S_{\vg}^{T}&=&
\left\{
j\in S:
\|(T^{(j,j)})^{1/2}f_{0j}\|_2>G_{T,n}
\right\}.
\end{eqnarray*}
The set $S_{\vg}^{T}$ comprises active functional predictors with signal strengths exceeding $G_{T,n}$.
The following theorem establishes that the fEnet estimator excludes inactive groups and retains active groups whose signals exceed the prespecified threshold.

\begin{theorem}[Support recovery of the fEnet]
\label{thm:t1}
Let $1\le q<p$.
Suppose that Assumptions~\ref{ass:t1-3} and
\ref{ass:t1-1}--\ref{ass:t1-local-predictor} hold.
Let $A_1,A_2>0$ be sufficiently large constants and
$a_1,a_2>0$ sufficiently small constants.
Suppose
\begin{eqnarray}
&& \begin{array}{c}
A_1\max\left\{
\left(\frac{\log p}{n}\right)^{1/2},
\frac{\lambda_2}{q^{3/2}}
\right\}
\leq\lambda_1<a_1,\;\; \dfrac{n\lambda_2^2}{q^3}\to\infty,
\\
A_2\frac{q\log(p-q)}{n}
\leq\lambda_2<a_2,\;\;
\frac{\lambda_2}{\lambda_1}
<
\frac{C_{\max}}
{(3/\gamma_0-2)\|\vf_{0S}\|_\infty}.
\end{array}
\label{eq:t1-tuning-range}
\end{eqnarray}
Then the minimizer
$(\widehat{\alpha},\widehat{\vf})$
in~\eqref{eq:intercept-elastic-net} exists and is unique with probability at least $1-C/n$.
On the event where the minimizer does not exist, define $(\widehat{\alpha},\widehat{\vf})=\vzero.$
For a fixed $C>0$ and all sufficiently large $n$,
$
\mathbb{P}(S_{\vg}^{T}\subseteq\widehat{S}\subseteq S)
\geq
1-Cn^{-1}\lambda_2^{-2}q^3.
$
In particular, $S_{\vg}^{T}=S$ gives
$\mathbb{P}(\widehat{S}=S)\to 1$.
\end{theorem}

Theorem~\ref{thm:t1} establishes support recovery
for the generalized fEnet. In particular, exact support recovery holds with probability tending to one when all active signals exceed the prescribed threshold. This result justifies using fEnet to construct candidate models for FEBIC. We next relate its tuning-parameter path to the
candidate-path condition in
Assumption~\ref{ass:febic_path}.

\begin{remark}
Define the intercept-only threshold
\[
\lambda_{1,\max} = \max_{j\le p}
\left\|\Psi_j^{-1}\left\{n^{-1}\sum_{i=1}^n
\widetilde{X}_{ij}(Y_i-\overline Y)\right\}\right\|_2.
\]
Whenever the fit in~\eqref{eq:intercept-elastic-net}
exists and $\lambda_2>0$,
$
\widehat{S}=\varnothing $ if and only if $
\lambda_1\ge\lambda_{1,\max}.
$
If $\lambda_{1,\max}=0$, the solution path contains only
the empty support.
Otherwise, candidate supports can be generated over
progressively refined grids
$\mathcal{T}_n\subset(0,1]$ and
$\mathcal{R}_n\subset(0,\infty)$ for the ratios
$\lambda_1/\lambda_{1,\max}$ and
$\lambda_2/\lambda_1$, respectively.
Specifically, let
$
\Lambda_n
=
\left\{
(t\lambda_{1,\max},\zeta t\lambda_{1,\max}):
t\in\mathcal{T}_n,\ \zeta\in\mathcal{R}_n
\right\}.
$ Suppose a deterministic tuning pair satisfies the conditions of Theorem~\ref{thm:t1} with $S_{\vg}^T=S$. If, with probability tending to one, some pair in $\Lambda_n$ yields the same support, then
$
\mathbb{P}\left\{
S\in
\left\{
\widehat{S}(\lambda_1,\lambda_2):
(\lambda_1,\lambda_2)\in\Lambda_n
\right\}
\right\}
\longrightarrow 1.
$
Thus, the support recovery result ensures that the
candidate collection $\mathcal{S}_n$ contains the true support with probability tending to one.
The required size control over the entire candidate collection, however, must be imposed separately through Assumption~\ref{ass:febic_path}.
\end{remark}

\section[Computational Approximation and Theoretical Guarantees]{Computational Approximation and\\Theoretical Guarantees}
\label{sec:logdet_empirical}

We describe the computational implementation of fEnet, FEBIC scoring,
and post-selection ridge refitting using truncated empirical eigenfunction
expansions. Our methodology is developed in
the original functional space, with truncation introduced only for computation purposes. In particular, the finite-dimensional FEBIC retains the complexity penalty of the original functional-space criterion. We further establish theoretical guarantees for this computational approximation. Detailed computational procedures are provided in Appendix~\ref{sec:supp-computation}.

\subsection{Empirical-Basis Implementation}
\label{sec:emp-design}

For high-dimensional functional predictors, we implement the
functional-space procedures using truncated empirical eigenspaces
\citep[Section~4.1]{guo2025variable}. For $1\le M\le n$, let
$
M_j=M\wedge\operatorname{rank}(T_n^{(j,j)})$,
and denote by $\widehat\varphi_{j1},\ldots,\widehat{\varphi}_{jM_j}$ the
leading $M_j$ orthonormal eigenfunctions of
$
T_n^{(j,j)}
=n^{-1}\sum_{i=1}^n
\widetilde{X}_{ij}\otimes\widetilde{X}_{ij},
$
ordered by decreasing eigenvalues
$\widehat\mu_{j,\ell}$. We extend the eigenvalue sequence by zero beyond the empirical rank,
resolve ties using a fixed measurable rule,
and use the same training-sample bases and scaling operators across candidate supports. Represent each $f_j$ as
$
f_j(t)
=
\sum_{\ell=1}^{M_j}
c_{j\ell}\widehat\varphi_{j\ell}(t)
$
with coefficient vector
$
\vc_j=(c_{j\ell})_{\ell=1}^{M_j}.
$
Define the $n\times M_j$ score matrix and the
$M_j\times M_j$ penalty matrix by
$
\vGamma_j
=
\left(
\langle\widetilde{X}_{ij},
\widehat\varphi_{j\ell}\rangle_2
\right)_{i,\ell},
\;\;
\vH_j
=
\left(
\langle
\Psi_j\widehat\varphi_{j\ell},
\Psi_j\widehat\varphi_{jk}
\rangle_2
\right)_{\ell,k}.
$
Orthonormality gives
$\|f_j\|_2=\|\vc_j\|_2$.
For each $(\lambda_1,\lambda_2)\in\Lambda_n$, we can minimize
\eqref{eq:intercept-elastic-net} over the retained empirical eigenspaces
using iteratively reweighted least squares (IRLS) with blockwise updates
or an accelerated proximal gradient (APG) algorithm.

Write $\vd_j=\vH_j^{1/2}\vc_j$ and $\vone=(1,\ldots,1)^\top$. To generate candidate supports, we replace $\lambda_{1,\max}$ in $\Lambda_n$ with
$
\max_{j\le p}
\left\|
n^{-1}
\vH_j^{-1/2}\vGamma_j^\top
(\vY_n-\overline Y\vone)
\right\|_2.
$
The distinct supports
$
\widehat{S}_M(\lambda_1,\lambda_2)
=
\{j:\widehat{\vd}_j(\lambda_1,\lambda_2)\ne0\}
$
generated over this grid form the candidate collection $\mathcal{S}_n$. For each candidate support $s\in\mathcal{S}_n$, define
$
\vGamma_s=(\vGamma_j:j\in s),
\;\;
\bar{\vGamma}_s=(\vone,\vGamma_s),
$
and
$
\vc=(\alpha,(\vc_j)_{j\in s}).
$
Let $\mathbf{I}_{j,M}$ denote the identity matrix on $\mathbb{R}^{M_j}$, and define
$
\bar{\mathbf{I}}_{s,M}^{\,0}
=
\operatorname{diag}
\left(0,(\mathbf{I}_{j,M})_{j\in s}\right).
$
Setting $(\lambda_1,\lambda_2)=(0,\lambda_s)$, we obtain
$\breve{\vc}^{0}
=
\argmin_{\vc}
\left\{
n^{-1}\sum_{i=1}^n
\left[
\psi\{(\bar{\vGamma}_s \vc)_i\}
-Y_i(\bar{\vGamma}_s \vc)_i
\right]
+
0.5\lambda_s
\vc^\top\bar{\mathbf{I}}_{s,M}^{\,0}\vc
\right\}.
$
Denote this fit in function coordinates by
$(\breve\alpha_{s,M}^{0},\breve{\vf}_{s,M}^{0})$. Using the corresponding fitted weights $W$, we compute
\[
\operatorname{FEBIC}_{\gamma,M}(s)
=
J_{n,s}(
\breve\alpha_{s,M}^{0},
\breve{\vf}_{s,M}^{0};\lambda_s
)+
\frac{1}{2n}
\log\det\left\{
\bar{\mathbf{I}}_{s,M}^{\,0}
+
\lambda_0^{-1}
\bar{\vGamma}_s^\top
W\bar{\vGamma}_s
\right\}+
\frac{\gamma}{n}\log\binom{p}{|s|}.
\]
Here $\lambda_s=\lambda_0/n$, and $W=\operatorname{diag}(w_i)$ is evaluated at the ridge fit on support $s$ where $w_i=\psi''\{(\bar{\vGamma}_s\breve{\vc}^{0})_i\}$. The log-determinant can be computed
efficiently using a Schur complement with respect to the intercept and Cholesky factorization; see Appendix~\ref{sec:schur}. When all empirical eigenfunctions are retained, the finite-dimensional criterion coincides exactly with the original functional-space FEBIC. Select
$
\widehat{S}_{\gamma,M}
\in
\argmin_{s\in\mathcal{S}_n}
\operatorname{FEBIC}_{\gamma,M}(s).
$
On the selected support
$s=\widehat{S}_{\gamma,M}$, the FEBIC-scoring fit is
$
(\widehat\alpha_M^{\,0},\widehat{\vf}_M^{\,0})
=
(\breve\alpha_{s,M}^{0},\breve{\vf}_{s,M}^{0}).
$
For nonempty $s$, the final prediction refit is obtained by minimizing the objective in~\eqref{eq:intercept-elastic-net} over the retained empirical eigenspaces for $s$, with $\lambda_1=0$ and
$\lambda_2=\widetilde\lambda_s$ as in~\eqref{eq:febic_lambda_scale}, yielding
$
(\widehat\alpha_M,\widehat{\vf}_M)
=
(\breve\alpha_{s,M},\breve{\vf}_{s,M}),
$
with the intercept-only fit $\breve\alpha_\varnothing=(\psi')^{-1}(\overline Y)$
on $\{\overline Y\in\psi'(\mathbb{R})\}$ when $s=\varnothing$.
The scoring regularization is distinct from that used for the final prediction refit.

\subsection{Theoretical Guarantees}

We next investigate whether the computational approximation preserves the theoretical guarantees established for the original functional-space procedures. The following proposition establishes conditions
under which the finite-dimensional implementation retains FEBIC selection
consistency, post-selection prediction rates, and fEnet support recovery.

\begin{proposition}[Empirical-basis FEBIC, prediction refit, and fEnet]
\label{prop:empirical-basis-prediction}
Let $\gamma\ge0$ be fixed and $1\le M=M_n\le n$,
with $M_n\to\infty$.
Suppose that Assumptions~\ref{ass:t1-3}--\ref{ass:subGauss},
~\ref{ass:febic_spectral_complexity}-- \ref{ass:logdet_polynomial_growth},
and \ref{ass:febic_compatibility} hold. For FEBIC, take  $\lambda_s=\lambda_0/n$, where $\lambda_0>0$ is fixed. For prediction on nonempty supports, take
$
\widetilde{\lambda}_s\asymp(|s|/n)^{2r/(2r+1)},
$
and fit only the intercept when $s=\varnothing$.

\begin{enumerate}

\item[\textup{(i)}]
Suppose that Assumption~\ref{ass:febic_path} holds with
$\delta_n\to 0$, and that Assumptions
\ref{ass:logdet_polynomial} and \ref{ass:logdet_signal} also hold.
If, for some fixed $c_M>0$ and all sufficiently large $n$,
\begin{eqnarray}
&& \gamma>1-\frac{\log n}{2\log p},
\;\;
M_n\ge c_M n^{1/(2r)},
\label{eq:empirical_basis_selection_truncation}
\end{eqnarray}
then
$
\mathbb{P}(\widehat{S}_{\gamma,M}=S)
\longrightarrow 1.
$

\item[\textup{(ii)}]
If $M_n\ge c_Mn^{1/(2r)}$ for some fixed $c_M>0$
and $\mathbb{P}(\widehat{S}_{\gamma,M}=S)\to1$,
then the final refit satisfies
$
\max\biggl\{
d^2\bigl(
(\widehat\alpha_M,\widehat{\vf}_M),
(\alpha_0,\vf_0)
\bigr),
L(\widehat\alpha_M,\widehat{\vf}_M),
\mathcal{R}\bigl(
(\widehat\alpha_M,\widehat{\vf}_M),
(\alpha_0,\vf_0)
\bigr)
\biggr\}
=
O_{\mathbb{P}}\left\{
(q/n)^{2r/(2r+1)}
\right\}.
$

\item[\textup{(iii)}]
Suppose that Assumption~\ref{ass:febic_path} holds
with $\delta_n\to0$.
If
\begin{eqnarray}
&& M_n^{-2r}
=
O\left\{
\frac{q(n^{1/(2r)}+\log p)}{n}
\right\},
\label{eq:empirical_basis_truncation}
\end{eqnarray}
then the refit on $\widehat{S}_{\gamma,M}$ satisfies
\begin{eqnarray}
&&\max\biggl\{
d^2\bigl(
(\widehat\alpha_M,\widehat{\vf}_M),
(\alpha_0,\vf_0)
\bigr),
\;\;
L(\widehat\alpha_M,\widehat{\vf}_M),
\;\;
\mathcal{R}\bigl(
(\widehat\alpha_M,\widehat{\vf}_M),
(\alpha_0,\vf_0)
\bigr)
\biggr\}\nonumber\\
&&\;\; =
O_{\mathbb{P}}\left\{
\frac{q(n^{1/(2r)}+\log p)}{n}
+M^{-2r}
\right\}
=o_{\mathbb{P}}(1).
\label{eq:empirical_basis_prediction_rate}
\end{eqnarray}

\item[\textup{(iv)}]
Suppose, in addition, that the conditions of Theorem~\ref{thm:t1} hold.
Let $\widehat{S}_M$ be the support obtained by minimizing
\eqref{eq:intercept-elastic-net} over the retained empirical eigenfunctions.
If $M_n\ge c_Mn^{1/(2r)}$ for some fixed $c_M>0$,
then, for any sufficiently large fixed $C_{\vg}$,
$
\mathbb{P}\left(
S_{\vg}^{T}\subseteq\widehat{S}_M\subseteq S
\right)
\longrightarrow 1.
$
In particular, if $S_{\vg}^{T}=S$, then
$\mathbb{P}(\widehat{S}_M=S)\to1$.

\end{enumerate}
\end{proposition}

\begin{remark}
For part~\textup{(iii)}, $M_n=\lceil n^{1/(2r+1)}\rceil$
satisfies~\eqref{eq:empirical_basis_truncation}.
If $\sup_{u\in\mathbb{R}}\psi''(u)<\infty$, the refit bound
\eqref{eq:empirical_basis_prediction_rate} holds for any $M_n\to\infty$ under the remaining conditions of part~\textup{(iii)}. When all empirical eigenfunctions are retained, $\operatorname{FEBIC}_{\gamma,M}(s)=\operatorname{FEBIC}_\gamma(s)$
for every candidate support $s$, and selection consistency follows directly from
Theorem~\ref{thm:logdet-polynomial} under its stated conditions.
\end{remark}

\section{Simulation Studies}
\label{sec:simulation}

In this section, we evaluate the finite-sample performance of the proposed methods in model selection and prediction under various response distributions and predictor covariance structures. In particular, we assess the performance of FEBIC in selecting models along different regularization paths.

We generate Gaussian, Logistic and Poisson responses from model~\eqref{eq:intercept-model}, with intercept $\alpha_0=1$. We consider $(n,p,q)=(500,50,5),(300,100,5)$ and $(200,200,10)$, where $n,p,$ and $q$ denote the training sample size, the number of functional predictors, and the number of active predictors, respectively. The true support is $S=\{1,\ldots,q\}$. Each functional predictor is observed at 151 equally spaced points on $[0,1]$ and is generated as
\[
 X_{ij}(t)=\sum_{k=1}^{20}\xi_{ijk}2^{1/2}\cos(k\pi t)\mathpunct{,}
\]
where the score vectors $(\xi_{i1k},\ldots,\xi_{ipk})^\top$ are independent centred Gaussian vectors across $i$ and $k$, with $\operatorname{cov}(\xi_{ijk},\xi_{i\ell k})=\nu_k\rho^{|j-\ell|}$. We consider $\rho\in\{0,0.3,0.75\}$ to represent different levels of dependence among predictors. The active coefficient functions are generated as
\[
 \beta_{0j}(t)=4c_{\mathrm{SNR}}\sum_{k=1}^{20}(-1)^{u_{jk}}\varpi_k\phi_k(t),
 \;\; j\in S,
\]
and $\beta_{0j}=0$ for $j\notin S$, where $u_{jk}$ are independent $\operatorname{Bernoulli}(1/2)$ random variables, $\varpi_k$ are coefficient weights, and $c_{\mathrm{SNR}}>0$ controls the signal strength. Three scenarios are considered to investigate the interplay between the coefficient functions and the covariance structure of the predictors.

(1) \textit{Scenario I (aligned bases and spectral decay).}
Set $\phi_k(t)=2^{1/2}\cos(k\pi t)$ and
$\nu_k=\varpi_k=\exp(-k/4)$,  so that the dominant coefficient components align with directions of substantial predictor variation.

(2) \textit{Scenario II (different bases).} Set
$\phi_k(t)=2^{1/2}\sin(k\pi t)$ and
$\nu_k=\varpi_k=\exp(-k/4)$, so that the coefficient functions and predictors are represented in different bases.

(3) \textit{Scenario III (misaligned spectral structures).} Set
$\phi_k(t)=2^{1/2}\cos(k\pi t)$,
$\varpi_k=k^{-2}$ and $\nu_k=(|k-10|+1)^{-2}$. Although the predictors and  coefficient functions share the same basis, the dominant coefficient components correspond to directions of relatively small predictor variation.

Each setting is replicated 500 times, with an independent test sample of size 500 generated in each replication. Coefficient signs are independently redrawn across replications, and $c_{\mathrm{SNR}}$ is calibrated separately for each replication to achieve a common signal-to-noise ratio
\[
 \mathrm{SNR}=\operatorname{var}_{\vX}\{\mathbb{E}(Y\mid\vX)\}/
 \mathbb{E}_{\vX}\{\operatorname{var}(Y\mid\vX)\}=5.
\]

We compare the proposed fEnet with the B-spline-based method of \citet{gertheiss2013variable} and two competitors tailored to the response type: fEnet ($L_2$) of \citet{guo2025variable} for Gaussian responses and the functional principal component analysis (FPCA)-based FSFC
of \citet{boschi2024fsfc} for logistic and Poisson responses. The latter is extended here to accommodate Poisson responses. The competing methods are implemented using their published code, with the aforementioned extension where necessary. For all methods, we retain $M=10$ coordinates per predictor for candidate model generation and selection. We compare FEBIC, EBIC, and cross-validation (CV) along each method's candidate path. Implementation details are provided in Appendix~\ref{sec:sim-implementation}. To assess prediction performance separately from the shrinkage induced by candidate model generation, models selected by FEBIC, EBIC or fEnet CV-refit are subsequently refitted using a common RKHS ridge estimator with $M=15$ coordinates per selected predictor. The ridge penalty is parameterized as
$\widetilde{\lambda}_s=a\widehat\delta_s^{\,2}$, where $a$ is selected by a separate five-fold CV over $\{10^{-5.5},10^{-5},10^{-4.5},10^{-4},
10^{-3.5},10^{-3}\}$. The empirical critical radius is recomputed within each training fold, and the selected multiplier is subsequently applied to the squared critical radius computed from the full training sample. For native CV, predictions are obtained directly from the selected fit without the common RKHS ridge refit.

We assess model selection accuracy using the positive discovery rate (PDR) and false discovery rate (FDR), defined
for an estimated support $\widehat S$ as $\mathrm{PDR}=|\widehat S\cap S|/|S|$ and $\mathrm{FDR}=|\widehat S\setminus S|/
\max\{1,|\widehat S|\}$, respectively. Prediction accuracy is measured by the relative prediction error (RER),
$\mathrm{RER}=\sum_i(\widehat\mu_i-\mu_i)^2/
\sum_i\mu_i^2$, where $\mu_i$ and $\widehat\mu_i$ are the true and fitted
conditional means for the independent test observations. We report the means and standard deviations across 500 replications, with PDR and FDR expressed as percentages. Tables~\ref{tab:sim-logistic-s1-setting2}--\ref{tab:sim-logistic-s3-setting2} present the results for the three logistic scenarios with $(n,p,q)=(300,100,5)$. The remaining logistic results, together with those for Gaussian and Poisson responses, are reported in
Tables~\ref{tab:sim-logistic-s1-setting1}--\ref{tab:sim-logistic-s3-setting5}, \ref{tab:sim-gaussian-s1-setting1}--\ref{tab:sim-gaussian-s3-setting5}, and \ref{tab:sim-poisson-s1-setting1}--\ref{tab:sim-poisson-s3-setting5}, respectively. Several conclusions emerge from these results.

First, under the common FEBIC selection rule, fEnet exhibits favourable
model selection performance across the three response families.
It achieves the highest mean PDR while maintaining a mean FDR either
below 10\% or no higher than those of both competing paths in
66.67\%, 70.37\%, and 62.96\% of the Gaussian, logistic, and Poisson
settings, respectively. For Gaussian responses, fEnet and fEnet ($L_2$)
yield comparable PDR and RER at $(n,p,q)=(500,50,5)$ and $(300,100,5)$,
as well as similar FDR at $\rho=0$ and $0.30$. The advantage of fEnet is particularly evident for logistic and Poisson responses under strong correlation and spectral mismatch. In Scenario~III with $\rho=0.75$, fEnet consistently achieves higher PDR and lower FDR and RER than both the B-spline- and FPCA-based paths across all three $(n,p,q)$ configurations.
For instance, in Table~\ref{tab:sim-logistic-s3-setting2} with
$\rho=0.75$, fEnet--FEBIC achieves a PDR of 93.60\%, an FDR of 14.50\%,
and an RER of 0.0562, compared with 88.20\%, 18.11\%, and 0.0737
for the B-spline method and 58.52\%, 74.80\%, and 0.1817 for FSFC,
respectively.

Second, FEBIC provides a favourable balance between signal recovery,
false discoveries, and prediction across candidate collections.
Compared with native CV, FEBIC yields lower mean FDR and RER in
93.42\% and 88.89\% of the comparisons, respectively. Averaged equally over settings and paths, FEBIC reduces the mean FDR from 64.50\% to 10.57\%, with only a modest decrease in mean PDR from 90.61\% to 87.29\%. These results show that FEBIC markedly reduces false discoveries with a modest average loss in signal recovery while improving prediction in most comparisons. Relative to EBIC, FEBIC achieves at least as high a mean PDR in every comparison and lower mean RER in 73.25\% of the comparisons. This proportion rises further to 97.53\% in the high-dimensional setting $(n,p,q)=(200,200,10)$, indicating a more pronounced predictive advantage. On the fEnet path, we further compare FEBIC with CV-refit. FEBIC attains a mean FDR either below that of CV-refit or below 10\% in 93.83\% of the 81 settings, among which 68.42\% also exhibit a mean PDR at least as high as that of CV-refit. FEBIC thus provides a theoretically justified model-selection criterion that combines good signal recovery with relatively low empirical false discovery rates while avoiding the computational burden of repeated fitting and validation in CV-refit.

Finally, Tables~\ref{tab:gaussian-fenet-gamma-sensitivity}--\ref{tab:poisson-fenet-gamma-sensitivity} investigate the sensitivity of FEBIC to $\gamma\in\{0,0.25,0.5,0.75,1\}$ along the fixed fEnet candidate collection at $(n,p,q)=(200,200,10)$. As expected, increasing $\gamma$ generally leads to more conservative model selection, with lower PDR and FDR.
The results suggest that $\gamma=0.5$ provides a reasonable compromise,
while larger values may be preferred when false discovery control
is of primary concern.

\begin{table}[H]
\spacingset{1}
\centering
\pdfbookmark[2]{Logistic Responses}{logistic-results}
\pdfbookmark[3]{(n, p, q) = (300, 100, 5)}{tab:sim-logistic-s1-setting2}
\caption{Logistic, Scenario~I, $(n,p,q)=(300,100,5)$: mean (SD) over 500 replications.}
\label{tab:sim-logistic-s1-setting2}
\fontsize{10}{11.5}\selectfont
\setlength{\tabcolsep}{2pt}
\renewcommand{\arraystretch}{1.1}
\begin{tabular*}{\linewidth}{@{\extracolsep{\fill}}ll*{9}{c}@{}}
\toprule
& & \multicolumn{3}{c}{$\rho=0$} & \multicolumn{3}{c}{$\rho=0.30$} & \multicolumn{3}{c}{$\rho=0.75$} \\
\cmidrule(lr){3-5}\cmidrule(lr){6-8}\cmidrule(lr){9-11}
Method & Rule & PDR (\%) & FDR (\%) & RER & PDR (\%) & FDR (\%) & RER & PDR (\%) & FDR (\%) & RER \\
\midrule
fEnet & CV & \msd{100.00}{0.00} & \msd{90.57}{2.14} & \msd{0.1768}{0.0178} & \msd{100.00}{0.00} & \msd{90.37}{2.55} & \msd{0.1786}{0.0256} & \msd{99.96}{0.89} & \msd{90.09}{3.03} & \msd{0.1693}{0.0469} \\
\addlinespace[4pt]
 & CV-refit & \msd{100.00}{0.00} & \msd{1.78}{5.69} & \msd{0.0514}{0.0143} & \msd{99.52}{3.06} & \msd{4.71}{10.21} & \msd{0.0564}{0.0255} & \msd{95.64}{9.94} & \msd{12.87}{14.87} & \msd{0.0653}{0.0376} \\
\addlinespace[4pt]
 & FEBIC & \msd{100.00}{0.00} & \msd{0.37}{2.45} & \msd{0.0500}{0.0133} & \msd{100.00}{0.00} & \msd{1.98}{6.44} & \msd{0.0507}{0.0159} & \msd{95.80}{10.70} & \msd{8.45}{12.95} & \msd{0.0602}{0.0330} \\
\addlinespace[4pt]
 & EBIC & \msd{100.00}{0.00} & \msd{0.20}{1.82} & \msd{0.0496}{0.0128} & \msd{98.84}{7.67} & \msd{0.87}{3.70} & \msd{0.0541}{0.0340} & \msd{71.20}{28.92} & \msd{1.52}{5.65} & \msd{0.1095}{0.0741} \\
\midrule
B-spline & CV & \msd{100.00}{0.00} & \msd{87.65}{2.42} & \msd{0.0982}{0.0156} & \msd{100.00}{0.00} & \msd{87.21}{2.71} & \msd{0.0999}{0.0185} & \msd{99.60}{2.80} & \msd{83.55}{5.27} & \msd{0.1030}{0.0280} \\
\addlinespace[4pt]
 & FEBIC & \msd{100.00}{0.00} & \msd{0.40}{2.55} & \msd{0.0502}{0.0135} & \msd{100.00}{0.00} & \msd{0.61}{3.35} & \msd{0.0496}{0.0150} & \msd{90.20}{14.07} & \msd{6.95}{12.33} & \msd{0.0722}{0.0358} \\
\bottomrule
\end{tabular*}
\par\smallskip
\begin{minipage}{\textwidth}
\footnotesize
FEBIC: $(\lambda_0,\gamma)=(3\times10^{-4},0.5)$; EBIC: $\gamma=0.5$.
\end{minipage}
\end{table}

\clearpage

\begin{table}[H]
\spacingset{1}
\centering
\caption{Logistic, Scenario~II, $(n,p,q)=(300,100,5)$: mean (SD) over 500 replications.}
\label{tab:sim-logistic-s2-setting2}
\fontsize{10}{11.5}\selectfont
\setlength{\tabcolsep}{2pt}
\renewcommand{\arraystretch}{1.1}
\begin{tabular*}{\linewidth}{@{\extracolsep{\fill}}ll*{9}{c}@{}}
\toprule
& & \multicolumn{3}{c}{$\rho=0$} & \multicolumn{3}{c}{$\rho=0.30$} & \multicolumn{3}{c}{$\rho=0.75$} \\
\cmidrule(lr){3-5}\cmidrule(lr){6-8}\cmidrule(lr){9-11}
Method & Rule & PDR (\%) & FDR (\%) & RER & PDR (\%) & FDR (\%) & RER & PDR (\%) & FDR (\%) & RER \\
\midrule
fEnet & CV & \msd{100.00}{0.00} & \msd{91.21}{1.77} & \msd{0.1634}{0.0204} & \msd{100.00}{0.00} & \msd{91.03}{1.84} & \msd{0.1616}{0.0242} & \msd{99.72}{2.35} & \msd{90.06}{3.17} & \msd{0.1500}{0.0402} \\
\addlinespace[4pt]
 & CV-refit & \msd{99.20}{3.92} & \msd{2.31}{6.84} & \msd{0.0581}{0.0241} & \msd{97.76}{6.68} & \msd{3.47}{9.46} & \msd{0.0639}{0.0330} & \msd{95.96}{9.42} & \msd{11.34}{13.90} & \msd{0.0643}{0.0337} \\
\addlinespace[4pt]
 & FEBIC & \msd{99.92}{1.26} & \msd{1.19}{4.85} & \msd{0.0540}{0.0171} & \msd{99.56}{2.94} & \msd{2.21}{6.94} & \msd{0.0555}{0.0207} & \msd{95.20}{11.23} & \msd{5.84}{11.40} & \msd{0.0610}{0.0303} \\
\addlinespace[4pt]
 & EBIC & \msd{99.32}{4.24} & \msd{0.56}{3.43} & \msd{0.0552}{0.0245} & \msd{96.88}{11.10} & \msd{0.34}{2.61} & \msd{0.0621}{0.0409} & \msd{71.36}{27.78} & \msd{1.36}{5.25} & \msd{0.1042}{0.0660} \\
\midrule
B-spline & CV & \msd{100.00}{0.00} & \msd{87.48}{2.46} & \msd{0.1057}{0.0176} & \msd{100.00}{0.00} & \msd{86.99}{2.59} & \msd{0.1063}{0.0176} & \msd{98.60}{5.11} & \msd{82.85}{5.56} & \msd{0.1105}{0.0302} \\
\addlinespace[4pt]
 & FEBIC & \msd{99.96}{0.89} & \msd{0.94}{4.10} & \msd{0.0535}{0.0163} & \msd{99.80}{1.99} & \msd{1.87}{6.18} & \msd{0.0541}{0.0184} & \msd{87.96}{14.71} & \msd{5.85}{11.73} & \msd{0.0753}{0.0354} \\
\bottomrule
\end{tabular*}
\par\smallskip
\begin{minipage}{\textwidth}
\footnotesize
FEBIC: $(\lambda_0,\gamma)=(3\times10^{-4},0.5)$; EBIC: $\gamma=0.5$.
\end{minipage}
\end{table}

\vfill

\begin{table}[H]
\spacingset{1}
\centering
\caption{Logistic, Scenario~III, $(n,p,q)=(300,100,5)$: mean (SD) over 500 replications.}
\label{tab:sim-logistic-s3-setting2}
\fontsize{10}{11.5}\selectfont
\setlength{\tabcolsep}{2pt}
\renewcommand{\arraystretch}{1.1}
\begin{tabular*}{\linewidth}{@{\extracolsep{\fill}}ll*{9}{c}@{}}
\toprule
& & \multicolumn{3}{c}{$\rho=0$} & \multicolumn{3}{c}{$\rho=0.30$} & \multicolumn{3}{c}{$\rho=0.75$} \\
\cmidrule(lr){3-5}\cmidrule(lr){6-8}\cmidrule(lr){9-11}
Method & Rule & PDR (\%) & FDR (\%) & RER & PDR (\%) & FDR (\%) & RER & PDR (\%) & FDR (\%) & RER \\
\midrule
fEnet & CV & \msd{100.00}{0.00} & \msd{94.24}{0.43} & \msd{0.0935}{0.0133} & \msd{100.00}{0.00} & \msd{94.15}{0.49} & \msd{0.0968}{0.0193} & \msd{99.68}{2.51} & \msd{93.53}{1.44} & \msd{0.1110}{0.0433} \\
\addlinespace[4pt]
 & CV-refit & \msd{100.00}{0.00} & \msd{0.92}{3.91} & \msd{0.0395}{0.0101} & \msd{99.92}{1.26} & \msd{4.50}{9.88} & \msd{0.0418}{0.0148} & \msd{93.60}{11.70} & \msd{21.17}{21.00} & \msd{0.0623}{0.0419} \\
\addlinespace[4pt]
 & FEBIC & \msd{100.00}{0.00} & \msd{1.87}{5.66} & \msd{0.0407}{0.0112} & \msd{100.00}{0.00} & \msd{2.95}{7.36} & \msd{0.0404}{0.0122} & \msd{93.60}{12.30} & \msd{14.50}{16.89} & \msd{0.0562}{0.0355} \\
\addlinespace[4pt]
 & EBIC & \msd{100.00}{0.00} & \msd{0.10}{1.29} & \msd{0.0388}{0.0094} & \msd{98.36}{9.87} & \msd{0.87}{3.85} & \msd{0.0443}{0.0358} & \msd{50.48}{28.88} & \msd{1.20}{5.01} & \msd{0.1356}{0.0775} \\
\midrule
B-spline & CV & \msd{100.00}{0.00} & \msd{85.58}{3.87} & \msd{0.0992}{0.0172} & \msd{100.00}{0.00} & \msd{84.99}{4.74} & \msd{0.0993}{0.0202} & \msd{98.52}{5.39} & \msd{83.53}{5.86} & \msd{0.0969}{0.0304} \\
\addlinespace[4pt]
 & FEBIC & \msd{100.00}{0.00} & \msd{2.80}{6.78} & \msd{0.0415}{0.0118} & \msd{100.00}{0.00} & \msd{3.62}{7.82} & \msd{0.0413}{0.0127} & \msd{88.20}{13.49} & \msd{18.11}{19.47} & \msd{0.0737}{0.0393} \\
\bottomrule
\end{tabular*}
\par\smallskip
\begin{minipage}{\textwidth}
\footnotesize
FEBIC: $(\lambda_0,\gamma)=(3\times10^{-4},0.5)$; EBIC: $\gamma=0.5$.
\end{minipage}
\end{table}

\clearpage

\begin{table}[H]
\spacingset{1}
\centering
\pdfbookmark[3]{Scenario I}{tab:sim-logistic-s1-setting1}
\caption{Logistic, Scenario~I, $(n,p,q)=(500,50,5)$: mean (SD) over 500 replications.}
\label{tab:sim-logistic-s1-setting1}
\fontsize{10}{11.5}\selectfont
\setlength{\tabcolsep}{2pt}
\renewcommand{\arraystretch}{1.1}
\begin{tabular*}{\linewidth}{@{\extracolsep{\fill}}ll*{9}{c}@{}}
\toprule
& & \multicolumn{3}{c}{$\rho=0$} & \multicolumn{3}{c}{$\rho=0.30$} & \multicolumn{3}{c}{$\rho=0.75$} \\
\cmidrule(lr){3-5}\cmidrule(lr){6-8}\cmidrule(lr){9-11}
Method & Rule & PDR (\%) & FDR (\%) & RER & PDR (\%) & FDR (\%) & RER & PDR (\%) & FDR (\%) & RER \\
\midrule
fEnet & CV & \msd{100.00}{0.00} & \msd{88.87}{0.96} & \msd{0.1374}{0.0137} & \msd{100.00}{0.00} & \msd{88.77}{1.17} & \msd{0.1355}{0.0192} & \msd{100.00}{0.00} & \msd{88.83}{1.57} & \msd{0.1176}{0.0305} \\
\addlinespace[4pt]
 & CV-refit & \msd{100.00}{0.00} & \msd{0.35}{2.65} & \msd{0.0306}{0.0081} & \msd{100.00}{0.00} & \msd{0.59}{3.19} & \msd{0.0305}{0.0085} & \msd{99.48}{3.19} & \msd{11.58}{13.98} & \msd{0.0343}{0.0171} \\
\addlinespace[4pt]
 & FEBIC & \msd{100.00}{0.00} & \msd{0.17}{1.66} & \msd{0.0305}{0.0080} & \msd{100.00}{0.00} & \msd{0.13}{1.49} & \msd{0.0302}{0.0081} & \msd{99.80}{2.36} & \msd{7.28}{11.50} & \msd{0.0314}{0.0132} \\
\addlinespace[4pt]
 & EBIC & \msd{100.00}{0.00} & \msd{4.17}{7.22} & \msd{0.0324}{0.0086} & \msd{100.00}{0.00} & \msd{4.47}{7.39} & \msd{0.0324}{0.0092} & \msd{95.80}{13.07} & \msd{8.01}{9.63} & \msd{0.0390}{0.0279} \\
\midrule
B-spline & CV & \msd{100.00}{0.00} & \msd{85.28}{2.34} & \msd{0.0615}{0.0098} & \msd{100.00}{0.00} & \msd{84.79}{2.58} & \msd{0.0625}{0.0117} & \msd{100.00}{0.00} & \msd{82.08}{3.46} & \msd{0.0608}{0.0151} \\
\addlinespace[4pt]
 & FEBIC & \msd{100.00}{0.00} & \msd{0.20}{1.82} & \msd{0.0306}{0.0080} & \msd{100.00}{0.00} & \msd{0.22}{2.09} & \msd{0.0304}{0.0085} & \msd{99.36}{3.95} & \msd{4.68}{10.30} & \msd{0.0319}{0.0138} \\
\bottomrule
\end{tabular*}
\par\smallskip
\begin{minipage}{\textwidth}
\footnotesize
FEBIC: $(\lambda_0,\gamma)=(3\times10^{-4},0.5)$; EBIC: $\gamma=0.5$.
\end{minipage}
\end{table}

\vfill

\begin{table}[H]
\spacingset{1}
\centering
\caption{Logistic, Scenario~I, $(n,p,q)=(200,200,10)$: mean (SD) over 500 replications.}
\label{tab:sim-logistic-s1-setting5}
\fontsize{10}{11.5}\selectfont
\setlength{\tabcolsep}{2pt}
\renewcommand{\arraystretch}{1.1}
\begin{tabular*}{\linewidth}{@{\extracolsep{\fill}}ll*{9}{c}@{}}
\toprule
& & \multicolumn{3}{c}{$\rho=0$} & \multicolumn{3}{c}{$\rho=0.30$} & \multicolumn{3}{c}{$\rho=0.75$} \\
\cmidrule(lr){3-5}\cmidrule(lr){6-8}\cmidrule(lr){9-11}
Method & Rule & PDR (\%) & FDR (\%) & RER & PDR (\%) & FDR (\%) & RER & PDR (\%) & FDR (\%) & RER \\
\midrule
fEnet & CV & \msd{99.40}{2.46} & \msd{84.52}{4.14} & \msd{0.2639}{0.0284} & \msd{97.76}{4.92} & \msd{83.17}{5.63} & \msd{0.2617}{0.0345} & \msd{91.80}{9.95} & \msd{80.61}{8.22} & \msd{0.2230}{0.0526} \\
\addlinespace[4pt]
 & CV-refit & \msd{59.36}{28.29} & \msd{14.82}{15.52} & \msd{0.2923}{0.0696} & \msd{56.74}{23.20} & \msd{10.33}{14.95} & \msd{0.2706}{0.0640} & \msd{68.76}{20.30} & \msd{6.53}{10.66} & \msd{0.1669}{0.0602} \\
\addlinespace[4pt]
 & FEBIC & \msd{72.22}{22.33} & \msd{15.77}{14.24} & \msd{0.2588}{0.0637} & \msd{63.78}{23.79} & \msd{11.40}{14.50} & \msd{0.2557}{0.0651} & \msd{54.68}{23.21} & \msd{3.79}{8.75} & \msd{0.1796}{0.0593} \\
\addlinespace[4pt]
 & EBIC & \msd{0.04}{0.63} & \msd{0.00}{0.00} & \msd{0.4161}{0.0220} & \msd{0.42}{2.29} & \msd{0.00}{0.00} & \msd{0.4153}{0.0247} & \msd{7.80}{10.46} & \msd{0.00}{0.00} & \msd{0.3434}{0.0902} \\
\midrule
B-spline & CV & \msd{98.92}{3.36} & \msd{77.03}{5.03} & \msd{0.2225}{0.0318} & \msd{97.06}{5.62} & \msd{76.04}{5.87} & \msd{0.2225}{0.0349} & \msd{77.92}{12.63} & \msd{72.86}{9.43} & \msd{0.1891}{0.0453} \\
\addlinespace[4pt]
 & FEBIC & \msd{78.14}{20.43} & \msd{16.00}{13.96} & \msd{0.2419}{0.0627} & \msd{67.58}{22.83} & \msd{12.46}{14.70} & \msd{0.2480}{0.0632} & \msd{44.94}{17.08} & \msd{4.57}{9.56} & \msd{0.1880}{0.0524} \\
\bottomrule
\end{tabular*}
\par\smallskip
\begin{minipage}{\textwidth}
\footnotesize
FEBIC: $(\lambda_0,\gamma)=(3\times10^{-4},0.5)$; EBIC: $\gamma=0.5$.
\end{minipage}
\end{table}

\clearpage

\begin{table}[H]
\spacingset{1}
\centering
\pdfbookmark[3]{Scenario II}{tab:sim-logistic-s2-setting1}
\caption{Logistic, Scenario~II, $(n,p,q)=(500,50,5)$: mean (SD) over 500 replications.}
\label{tab:sim-logistic-s2-setting1}
\fontsize{10}{11.5}\selectfont
\setlength{\tabcolsep}{2pt}
\renewcommand{\arraystretch}{1.1}
\begin{tabular*}{\linewidth}{@{\extracolsep{\fill}}ll*{9}{c}@{}}
\toprule
& & \multicolumn{3}{c}{$\rho=0$} & \multicolumn{3}{c}{$\rho=0.30$} & \multicolumn{3}{c}{$\rho=0.75$} \\
\cmidrule(lr){3-5}\cmidrule(lr){6-8}\cmidrule(lr){9-11}
Method & Rule & PDR (\%) & FDR (\%) & RER & PDR (\%) & FDR (\%) & RER & PDR (\%) & FDR (\%) & RER \\
\midrule
fEnet & CV & \msd{100.00}{0.00} & \msd{88.85}{0.94} & \msd{0.1202}{0.0164} & \msd{100.00}{0.00} & \msd{88.76}{1.02} & \msd{0.1178}{0.0181} & \msd{100.00}{0.00} & \msd{88.63}{1.39} & \msd{0.1021}{0.0258} \\
\addlinespace[4pt]
 & CV-refit & \msd{100.00}{0.00} & \msd{0.50}{2.85} & \msd{0.0323}{0.0084} & \msd{99.96}{0.89} & \msd{0.48}{3.03} & \msd{0.0325}{0.0096} & \msd{99.40}{3.42} & \msd{8.76}{11.45} & \msd{0.0333}{0.0153} \\
\addlinespace[4pt]
 & FEBIC & \msd{100.00}{0.00} & \msd{0.39}{2.66} & \msd{0.0324}{0.0086} & \msd{100.00}{0.00} & \msd{0.10}{1.29} & \msd{0.0322}{0.0090} & \msd{99.52}{3.55} & \msd{5.06}{9.39} & \msd{0.0312}{0.0113} \\
\addlinespace[4pt]
 & EBIC & \msd{100.00}{0.00} & \msd{3.92}{7.13} & \msd{0.0342}{0.0092} & \msd{100.00}{0.00} & \msd{4.41}{7.45} & \msd{0.0343}{0.0100} & \msd{95.44}{14.33} & \msd{7.15}{9.18} & \msd{0.0387}{0.0260} \\
\midrule
B-spline & CV & \msd{100.00}{0.00} & \msd{85.36}{2.24} & \msd{0.0658}{0.0112} & \msd{100.00}{0.00} & \msd{84.78}{2.46} & \msd{0.0658}{0.0117} & \msd{99.96}{0.89} & \msd{81.86}{3.62} & \msd{0.0657}{0.0164} \\
\addlinespace[4pt]
 & FEBIC & \msd{100.00}{0.00} & \msd{0.36}{2.55} & \msd{0.0323}{0.0086} & \msd{100.00}{0.00} & \msd{0.13}{1.49} & \msd{0.0322}{0.0090} & \msd{97.96}{6.69} & \msd{4.60}{10.14} & \msd{0.0352}{0.0174} \\
\bottomrule
\end{tabular*}
\par\smallskip
\begin{minipage}{\textwidth}
\footnotesize
FEBIC: $(\lambda_0,\gamma)=(3\times10^{-4},0.5)$; EBIC: $\gamma=0.5$.
\end{minipage}
\end{table}

\vfill

\begin{table}[H]
\spacingset{1}
\centering
\caption{Logistic, Scenario~II, $(n,p,q)=(200,200,10)$: mean (SD) over 500 replications.}
\label{tab:sim-logistic-s2-setting5}
\fontsize{10}{11.5}\selectfont
\setlength{\tabcolsep}{2pt}
\renewcommand{\arraystretch}{1.1}
\begin{tabular*}{\linewidth}{@{\extracolsep{\fill}}ll*{9}{c}@{}}
\toprule
& & \multicolumn{3}{c}{$\rho=0$} & \multicolumn{3}{c}{$\rho=0.30$} & \multicolumn{3}{c}{$\rho=0.75$} \\
\cmidrule(lr){3-5}\cmidrule(lr){6-8}\cmidrule(lr){9-11}
Method & Rule & PDR (\%) & FDR (\%) & RER & PDR (\%) & FDR (\%) & RER & PDR (\%) & FDR (\%) & RER \\
\midrule
fEnet & CV & \msd{98.02}{4.33} & \msd{85.18}{3.78} & \msd{0.2615}{0.0289} & \msd{96.32}{7.19} & \msd{84.41}{5.02} & \msd{0.2575}{0.0356} & \msd{91.94}{9.81} & \msd{81.76}{7.51} & \msd{0.2107}{0.0483} \\
\addlinespace[4pt]
 & CV-refit & \msd{52.18}{26.47} & \msd{14.34}{18.25} & \msd{0.3033}{0.0670} & \msd{50.40}{22.90} & \msd{9.36}{15.21} & \msd{0.2788}{0.0612} & \msd{70.10}{19.74} & \msd{5.71}{10.58} & \msd{0.1659}{0.0568} \\
\addlinespace[4pt]
 & FEBIC & \msd{65.08}{19.90} & \msd{16.09}{14.50} & \msd{0.2695}{0.0575} & \msd{61.78}{19.30} & \msd{11.98}{14.01} & \msd{0.2537}{0.0569} & \msd{57.08}{20.12} & \msd{3.74}{8.34} & \msd{0.1745}{0.0541} \\
\addlinespace[4pt]
 & EBIC & \msd{0.06}{0.77} & \msd{0.00}{0.00} & \msd{0.4173}{0.0212} & \msd{0.48}{2.40} & \msd{0.00}{0.00} & \msd{0.4153}{0.0237} & \msd{7.54}{10.66} & \msd{0.00}{0.00} & \msd{0.3454}{0.0897} \\
\midrule
B-spline & CV & \msd{95.54}{7.54} & \msd{76.29}{5.14} & \msd{0.2444}{0.0336} & \msd{92.54}{9.50} & \msd{75.15}{7.24} & \msd{0.2426}{0.0400} & \msd{75.74}{12.65} & \msd{72.70}{9.42} & \msd{0.1945}{0.0465} \\
\addlinespace[4pt]
 & FEBIC & \msd{66.98}{18.61} & \msd{16.35}{14.46} & \msd{0.2650}{0.0587} & \msd{61.18}{19.76} & \msd{13.49}{14.74} & \msd{0.2578}{0.0604} & \msd{46.98}{15.89} & \msd{5.18}{10.64} & \msd{0.1854}{0.0523} \\
\bottomrule
\end{tabular*}
\par\smallskip
\begin{minipage}{\textwidth}
\footnotesize
FEBIC: $(\lambda_0,\gamma)=(3\times10^{-4},0.5)$; EBIC: $\gamma=0.5$.
\end{minipage}
\end{table}

\clearpage

\begin{table}[H]
\spacingset{1}
\centering
\pdfbookmark[3]{Scenario III}{tab:sim-logistic-s3-setting1}
\caption{Logistic, Scenario~III, $(n,p,q)=(500,50,5)$: mean (SD) over 500 replications.}
\label{tab:sim-logistic-s3-setting1}
\fontsize{10}{11.5}\selectfont
\setlength{\tabcolsep}{2pt}
\renewcommand{\arraystretch}{1.1}
\begin{tabular*}{\linewidth}{@{\extracolsep{\fill}}ll*{9}{c}@{}}
\toprule
& & \multicolumn{3}{c}{$\rho=0$} & \multicolumn{3}{c}{$\rho=0.30$} & \multicolumn{3}{c}{$\rho=0.75$} \\
\cmidrule(lr){3-5}\cmidrule(lr){6-8}\cmidrule(lr){9-11}
Method & Rule & PDR (\%) & FDR (\%) & RER & PDR (\%) & FDR (\%) & RER & PDR (\%) & FDR (\%) & RER \\
\midrule
fEnet & CV & \msd{100.00}{0.00} & \msd{89.79}{0.27} & \msd{0.0655}{0.0098} & \msd{100.00}{0.00} & \msd{89.78}{0.34} & \msd{0.0665}{0.0125} & \msd{100.00}{0.00} & \msd{89.67}{0.65} & \msd{0.0684}{0.0221} \\
\addlinespace[4pt]
 & CV-refit & \msd{100.00}{0.00} & \msd{0.52}{3.03} & \msd{0.0281}{0.0070} & \msd{100.00}{0.00} & \msd{0.42}{2.75} & \msd{0.0275}{0.0069} & \msd{99.68}{2.51} & \msd{16.55}{18.28} & \msd{0.0304}{0.0155} \\
\addlinespace[4pt]
 & FEBIC & \msd{100.00}{0.00} & \msd{1.93}{5.78} & \msd{0.0290}{0.0079} & \msd{100.00}{0.00} & \msd{1.58}{5.28} & \msd{0.0282}{0.0076} & \msd{99.68}{2.81} & \msd{10.46}{14.65} & \msd{0.0280}{0.0119} \\
\addlinespace[4pt]
 & EBIC & \msd{100.00}{0.00} & \msd{4.06}{7.21} & \msd{0.0293}{0.0073} & \msd{100.00}{0.00} & \msd{4.90}{7.60} & \msd{0.0290}{0.0076} & \msd{87.72}{24.26} & \msd{7.92}{10.27} & \msd{0.0455}{0.0392} \\
\midrule
B-spline & CV & \msd{100.00}{0.00} & \msd{84.24}{2.86} & \msd{0.0677}{0.0116} & \msd{100.00}{0.00} & \msd{83.77}{2.99} & \msd{0.0672}{0.0129} & \msd{100.00}{0.00} & \msd{81.63}{4.47} & \msd{0.0620}{0.0205} \\
\addlinespace[4pt]
 & FEBIC & \msd{100.00}{0.00} & \msd{2.17}{6.02} & \msd{0.0291}{0.0079} & \msd{100.00}{0.00} & \msd{2.10}{5.95} & \msd{0.0284}{0.0076} & \msd{99.32}{3.63} & \msd{12.87}{16.08} & \msd{0.0310}{0.0132} \\
\bottomrule
\end{tabular*}
\par\smallskip
\begin{minipage}{\textwidth}
\footnotesize
FEBIC: $(\lambda_0,\gamma)=(3\times10^{-4},0.5)$; EBIC: $\gamma=0.5$.
\end{minipage}
\end{table}

\vfill

\begin{table}[H]
\spacingset{1}
\centering
\caption{Logistic, Scenario~III, $(n,p,q)=(200,200,10)$: mean (SD) over 500 replications.}
\label{tab:sim-logistic-s3-setting5}
\fontsize{10}{11.5}\selectfont
\setlength{\tabcolsep}{2pt}
\renewcommand{\arraystretch}{1.1}
\begin{tabular*}{\linewidth}{@{\extracolsep{\fill}}ll*{9}{c}@{}}
\toprule
& & \multicolumn{3}{c}{$\rho=0$} & \multicolumn{3}{c}{$\rho=0.30$} & \multicolumn{3}{c}{$\rho=0.75$} \\
\cmidrule(lr){3-5}\cmidrule(lr){6-8}\cmidrule(lr){9-11}
Method & Rule & PDR (\%) & FDR (\%) & RER & PDR (\%) & FDR (\%) & RER & PDR (\%) & FDR (\%) & RER \\
\midrule
fEnet & CV & \msd{99.94}{0.77} & \msd{93.21}{1.42} & \msd{0.1891}{0.0267} & \msd{99.76}{1.66} & \msd{92.93}{1.89} & \msd{0.1956}{0.0353} & \msd{91.66}{10.53} & \msd{90.69}{4.35} & \msd{0.1806}{0.0593} \\
\addlinespace[4pt]
 & CV-refit & \msd{90.64}{11.96} & \msd{41.05}{21.73} & \msd{0.1761}{0.0561} & \msd{76.72}{19.05} & \msd{33.47}{27.45} & \msd{0.2063}{0.0618} & \msd{66.62}{18.35} & \msd{13.67}{19.39} & \msd{0.1470}{0.0661} \\
\addlinespace[4pt]
 & FEBIC & \msd{85.04}{11.90} & \msd{20.32}{13.10} & \msd{0.1685}{0.0556} & \msd{72.34}{15.68} & \msd{17.15}{15.55} & \msd{0.1950}{0.0583} & \msd{53.58}{17.24} & \msd{6.72}{11.62} & \msd{0.1524}{0.0594} \\
\addlinespace[4pt]
 & EBIC & \msd{0.04}{0.63} & \msd{0.00}{0.00} & \msd{0.4169}{0.0207} & \msd{0.68}{2.67} & \msd{0.00}{0.00} & \msd{0.4130}{0.0257} & \msd{10.98}{11.57} & \msd{0.00}{0.00} & \msd{0.2987}{0.1091} \\
\midrule
B-spline & CV & \msd{99.92}{0.89} & \msd{76.86}{5.62} & \msd{0.1762}{0.0241} & \msd{98.36}{5.11} & \msd{76.09}{6.66} & \msd{0.1816}{0.0331} & \msd{70.84}{15.26} & \msd{71.99}{11.42} & \msd{0.1817}{0.0548} \\
\addlinespace[4pt]
 & FEBIC & \msd{92.62}{8.31} & \msd{17.07}{11.78} & \msd{0.1346}{0.0476} & \msd{82.30}{13.46} & \msd{20.55}{14.33} & \msd{0.1690}{0.0552} & \msd{46.88}{13.69} & \msd{11.81}{15.49} & \msd{0.1653}{0.0640} \\
\bottomrule
\end{tabular*}
\par\smallskip
\begin{minipage}{\textwidth}
\footnotesize
FEBIC: $(\lambda_0,\gamma)=(3\times10^{-4},0.5)$; EBIC: $\gamma=0.5$.
\end{minipage}
\end{table}

\clearpage

\begin{table}[H]
\spacingset{1}
\centering
\pdfbookmark[2]{Gaussian Responses}{gaussian-results}
\pdfbookmark[3]{Scenario I}{tab:sim-gaussian-s1-setting1}
\caption{Gaussian, Scenario~I, $(n,p,q)=(500,50,5)$: mean (SD) over 500 replications.}
\label{tab:sim-gaussian-s1-setting1}
\fontsize{10}{11.5}\selectfont
\setlength{\tabcolsep}{2pt}
\renewcommand{\arraystretch}{1.1}
\begin{tabular*}{\linewidth}{@{\extracolsep{\fill}}ll*{9}{c}@{}}
\toprule
& & \multicolumn{3}{c}{$\rho=0$} & \multicolumn{3}{c}{$\rho=0.30$} & \multicolumn{3}{c}{$\rho=0.75$} \\
\cmidrule(lr){3-5}\cmidrule(lr){6-8}\cmidrule(lr){9-11}
Method & Rule & PDR (\%) & FDR (\%) & RER & PDR (\%) & FDR (\%) & RER & PDR (\%) & FDR (\%) & RER \\
\midrule
fEnet & CV & \msd{100.00}{0.00} & \msd{89.48}{0.89} & \msd{0.1111}{0.0129} & \msd{100.00}{0.00} & \msd{89.34}{1.25} & \msd{0.1073}{0.0173} & \msd{100.00}{0.00} & \msd{88.69}{3.32} & \msd{0.0851}{0.0277} \\
\addlinespace[4pt]
 & CV-refit & \msd{100.00}{0.00} & \msd{0.36}{2.55} & \msd{0.0157}{0.0037} & \msd{100.00}{0.00} & \msd{0.56}{3.11} & \msd{0.0156}{0.0038} & \msd{100.00}{0.00} & \msd{9.86}{11.93} & \msd{0.0162}{0.0049} \\
\addlinespace[4pt]
 & FEBIC & \msd{100.00}{0.00} & \msd{0.00}{0.00} & \msd{0.0156}{0.0036} & \msd{100.00}{0.00} & \msd{0.00}{0.00} & \msd{0.0154}{0.0036} & \msd{99.96}{0.89} & \msd{6.11}{9.96} & \msd{0.0154}{0.0049} \\
\addlinespace[4pt]
 & EBIC & \msd{100.00}{0.00} & \msd{0.00}{0.00} & \msd{0.0156}{0.0036} & \msd{100.00}{0.00} & \msd{0.00}{0.00} & \msd{0.0154}{0.0036} & \msd{99.16}{5.07} & \msd{5.44}{9.34} & \msd{0.0168}{0.0105} \\
\midrule
B-spline & CV & \msd{100.00}{0.00} & \msd{70.63}{11.43} & \msd{0.0291}{0.0063} & \msd{100.00}{0.00} & \msd{71.24}{11.31} & \msd{0.0300}{0.0066} & \msd{100.00}{0.00} & \msd{76.38}{9.12} & \msd{0.0342}{0.0092} \\
\addlinespace[4pt]
 & FEBIC & \msd{100.00}{0.00} & \msd{0.00}{0.00} & \msd{0.0156}{0.0036} & \msd{100.00}{0.00} & \msd{0.00}{0.00} & \msd{0.0154}{0.0036} & \msd{99.92}{1.26} & \msd{0.86}{4.44} & \msd{0.0147}{0.0046} \\
\bottomrule
\end{tabular*}
\par\smallskip
\begin{minipage}{\textwidth}
\footnotesize
FEBIC: $(\lambda_0,\gamma)=(3\times10^{-4},0.5)$; EBIC: $\gamma=0.5$.
\end{minipage}
\end{table}

\vfill

\begin{table}[H]
\spacingset{1}
\centering
\caption{Gaussian, Scenario~I, $(n,p,q)=(300,100,5)$: mean (SD) over 500 replications.}
\label{tab:sim-gaussian-s1-setting2}
\fontsize{10}{11.5}\selectfont
\setlength{\tabcolsep}{2pt}
\renewcommand{\arraystretch}{1.1}
\begin{tabular*}{\linewidth}{@{\extracolsep{\fill}}ll*{9}{c}@{}}
\toprule
& & \multicolumn{3}{c}{$\rho=0$} & \multicolumn{3}{c}{$\rho=0.30$} & \multicolumn{3}{c}{$\rho=0.75$} \\
\cmidrule(lr){3-5}\cmidrule(lr){6-8}\cmidrule(lr){9-11}
Method & Rule & PDR (\%) & FDR (\%) & RER & PDR (\%) & FDR (\%) & RER & PDR (\%) & FDR (\%) & RER \\
\midrule
fEnet & CV & \msd{100.00}{0.00} & \msd{90.32}{2.70} & \msd{0.1799}{0.0190} & \msd{100.00}{0.00} & \msd{90.41}{2.99} & \msd{0.1802}{0.0342} & \msd{99.96}{0.89} & \msd{90.68}{4.21} & \msd{0.1629}{0.0679} \\
\addlinespace[4pt]
 & CV-refit & \msd{100.00}{0.00} & \msd{0.27}{2.09} & \msd{0.0250}{0.0060} & \msd{100.00}{0.00} & \msd{0.58}{3.28} & \msd{0.0247}{0.0061} & \msd{99.40}{3.64} & \msd{13.56}{14.86} & \msd{0.0294}{0.0180} \\
\addlinespace[4pt]
 & FEBIC & \msd{100.00}{0.00} & \msd{0.07}{1.05} & \msd{0.0249}{0.0060} & \msd{100.00}{0.00} & \msd{0.03}{0.75} & \msd{0.0245}{0.0059} & \msd{99.56}{3.44} & \msd{7.70}{12.17} & \msd{0.0263}{0.0147} \\
\addlinespace[4pt]
 & EBIC & \msd{100.00}{0.00} & \msd{0.00}{0.00} & \msd{0.0248}{0.0058} & \msd{100.00}{0.00} & \msd{0.00}{0.00} & \msd{0.0245}{0.0058} & \msd{92.64}{13.23} & \msd{3.98}{8.70} & \msd{0.0416}{0.0340} \\
\midrule
B-spline & CV & \msd{100.00}{0.00} & \msd{77.22}{9.73} & \msd{0.0520}{0.0124} & \msd{100.00}{0.00} & \msd{77.80}{9.47} & \msd{0.0544}{0.0136} & \msd{99.92}{1.26} & \msd{79.96}{10.53} & \msd{0.0658}{0.0217} \\
\addlinespace[4pt]
 & FEBIC & \msd{100.00}{0.00} & \msd{0.07}{1.05} & \msd{0.0249}{0.0060} & \msd{100.00}{0.00} & \msd{0.03}{0.75} & \msd{0.0245}{0.0059} & \msd{98.80}{5.08} & \msd{4.38}{10.21} & \msd{0.0278}{0.0163} \\
\bottomrule
\end{tabular*}
\par\smallskip
\begin{minipage}{\textwidth}
\footnotesize
FEBIC: $(\lambda_0,\gamma)=(3\times10^{-4},0.5)$; EBIC: $\gamma=0.5$.
\end{minipage}
\end{table}

\clearpage

\begin{table}[H]
\spacingset{1}
\centering
\caption{Gaussian, Scenario~I, $(n,p,q)=(200,200,10)$: mean (SD) over 500 replications.}
\label{tab:sim-gaussian-s1-setting5}
\fontsize{10}{11.5}\selectfont
\setlength{\tabcolsep}{2pt}
\renewcommand{\arraystretch}{1.1}
\begin{tabular*}{\linewidth}{@{\extracolsep{\fill}}ll*{9}{c}@{}}
\toprule
& & \multicolumn{3}{c}{$\rho=0$} & \multicolumn{3}{c}{$\rho=0.30$} & \multicolumn{3}{c}{$\rho=0.75$} \\
\cmidrule(lr){3-5}\cmidrule(lr){6-8}\cmidrule(lr){9-11}
Method & Rule & PDR (\%) & FDR (\%) & RER & PDR (\%) & FDR (\%) & RER & PDR (\%) & FDR (\%) & RER \\
\midrule
fEnet & CV & \msd{100.00}{0.00} & \msd{87.11}{3.25} & \msd{0.3186}{0.0442} & \msd{99.94}{0.77} & \msd{86.65}{3.65} & \msd{0.3178}{0.0583} & \msd{96.88}{5.99} & \msd{81.42}{8.91} & \msd{0.2710}{0.0997} \\
\addlinespace[4pt]
 & CV-refit & \msd{96.64}{6.93} & \msd{22.93}{15.83} & \msd{0.1417}{0.0738} & \msd{90.24}{11.98} & \msd{21.36}{17.42} & \msd{0.1806}{0.0929} & \msd{85.54}{14.31} & \msd{11.43}{13.26} & \msd{0.1240}{0.0747} \\
\addlinespace[4pt]
 & FEBIC & \msd{95.44}{7.13} & \msd{11.21}{9.57} & \msd{0.1261}{0.0700} & \msd{90.30}{9.71} & \msd{13.02}{11.85} & \msd{0.1626}{0.0838} & \msd{80.66}{14.08} & \msd{6.75}{11.05} & \msd{0.1237}{0.0646} \\
\addlinespace[4pt]
 & EBIC & \msd{79.74}{13.83} & \msd{2.90}{5.53} & \msd{0.2520}{0.1244} & \msd{71.06}{13.53} & \msd{2.63}{5.91} & \msd{0.2774}{0.1051} & \msd{50.60}{14.56} & \msd{1.35}{5.48} & \msd{0.2202}{0.0788} \\
\midrule
B-spline & CV & \msd{100.00}{0.00} & \msd{80.39}{5.18} & \msd{0.1828}{0.0387} & \msd{99.98}{0.45} & \msd{79.99}{5.68} & \msd{0.1881}{0.0443} & \msd{91.12}{9.11} & \msd{71.66}{11.73} & \msd{0.1828}{0.0654} \\
\addlinespace[4pt]
 & FEBIC & \msd{98.50}{4.05} & \msd{6.26}{7.64} & \msd{0.0934}{0.0468} & \msd{95.22}{7.53} & \msd{8.81}{9.64} & \msd{0.1167}{0.0618} & \msd{70.48}{12.45} & \msd{6.99}{11.36} & \msd{0.1457}{0.0625} \\
\bottomrule
\end{tabular*}
\par\smallskip
\begin{minipage}{\textwidth}
\footnotesize
FEBIC: $(\lambda_0,\gamma)=(3\times10^{-4},0.5)$; EBIC: $\gamma=0.5$.
\end{minipage}
\end{table}

\vfill

\begin{table}[H]
\spacingset{1}
\centering
\pdfbookmark[3]{Scenario II}{tab:sim-gaussian-s2-setting1}
\caption{Gaussian, Scenario~II, $(n,p,q)=(500,50,5)$: mean (SD) over 500 replications.}
\label{tab:sim-gaussian-s2-setting1}
\fontsize{10}{11.5}\selectfont
\setlength{\tabcolsep}{2pt}
\renewcommand{\arraystretch}{1.1}
\begin{tabular*}{\linewidth}{@{\extracolsep{\fill}}ll*{9}{c}@{}}
\toprule
& & \multicolumn{3}{c}{$\rho=0$} & \multicolumn{3}{c}{$\rho=0.30$} & \multicolumn{3}{c}{$\rho=0.75$} \\
\cmidrule(lr){3-5}\cmidrule(lr){6-8}\cmidrule(lr){9-11}
Method & Rule & PDR (\%) & FDR (\%) & RER & PDR (\%) & FDR (\%) & RER & PDR (\%) & FDR (\%) & RER \\
\midrule
fEnet & CV & \msd{100.00}{0.00} & \msd{88.27}{1.78} & \msd{0.0851}{0.0142} & \msd{100.00}{0.00} & \msd{88.27}{1.93} & \msd{0.0830}{0.0165} & \msd{100.00}{0.00} & \msd{87.60}{3.76} & \msd{0.0665}{0.0210} \\
\addlinespace[4pt]
 & CV-refit & \msd{100.00}{0.00} & \msd{0.50}{2.85} & \msd{0.0164}{0.0039} & \msd{100.00}{0.00} & \msd{0.50}{3.20} & \msd{0.0162}{0.0039} & \msd{99.96}{0.89} & \msd{7.42}{10.37} & \msd{0.0161}{0.0050} \\
\addlinespace[4pt]
 & FEBIC & \msd{100.00}{0.00} & \msd{0.07}{1.05} & \msd{0.0162}{0.0036} & \msd{100.00}{0.00} & \msd{0.13}{1.49} & \msd{0.0161}{0.0037} & \msd{100.00}{0.00} & \msd{4.20}{8.02} & \msd{0.0153}{0.0042} \\
\addlinespace[4pt]
 & EBIC & \msd{100.00}{0.00} & \msd{0.00}{0.00} & \msd{0.0162}{0.0036} & \msd{100.00}{0.00} & \msd{0.00}{0.00} & \msd{0.0160}{0.0036} & \msd{98.56}{5.76} & \msd{3.43}{7.42} & \msd{0.0175}{0.0100} \\
\midrule
B-spline & CV & \msd{100.00}{0.00} & \msd{72.72}{10.29} & \msd{0.0326}{0.0065} & \msd{100.00}{0.00} & \msd{73.80}{9.53} & \msd{0.0334}{0.0072} & \msd{100.00}{0.00} & \msd{77.00}{8.66} & \msd{0.0368}{0.0110} \\
\addlinespace[4pt]
 & FEBIC & \msd{100.00}{0.00} & \msd{0.07}{1.05} & \msd{0.0162}{0.0036} & \msd{100.00}{0.00} & \msd{0.13}{1.49} & \msd{0.0161}{0.0037} & \msd{99.92}{1.26} & \msd{1.67}{6.27} & \msd{0.0152}{0.0046} \\
\bottomrule
\end{tabular*}
\par\smallskip
\begin{minipage}{\textwidth}
\footnotesize
FEBIC: $(\lambda_0,\gamma)=(3\times10^{-4},0.5)$; EBIC: $\gamma=0.5$.
\end{minipage}
\end{table}

\clearpage

\begin{table}[H]
\spacingset{1}
\centering
\caption{Gaussian, Scenario~II, $(n,p,q)=(300,100,5)$: mean (SD) over 500 replications.}
\label{tab:sim-gaussian-s2-setting2}
\fontsize{10}{11.5}\selectfont
\setlength{\tabcolsep}{2pt}
\renewcommand{\arraystretch}{1.1}
\begin{tabular*}{\linewidth}{@{\extracolsep{\fill}}ll*{9}{c}@{}}
\toprule
& & \multicolumn{3}{c}{$\rho=0$} & \multicolumn{3}{c}{$\rho=0.30$} & \multicolumn{3}{c}{$\rho=0.75$} \\
\cmidrule(lr){3-5}\cmidrule(lr){6-8}\cmidrule(lr){9-11}
Method & Rule & PDR (\%) & FDR (\%) & RER & PDR (\%) & FDR (\%) & RER & PDR (\%) & FDR (\%) & RER \\
\midrule
fEnet & CV & \msd{100.00}{0.00} & \msd{90.20}{2.52} & \msd{0.1436}{0.0248} & \msd{100.00}{0.00} & \msd{90.12}{2.75} & \msd{0.1434}{0.0320} & \msd{99.88}{1.55} & \msd{89.50}{5.08} & \msd{0.1306}{0.0517} \\
\addlinespace[4pt]
 & CV-refit & \msd{100.00}{0.00} & \msd{0.33}{2.34} & \msd{0.0263}{0.0058} & \msd{100.00}{0.00} & \msd{0.74}{4.01} & \msd{0.0262}{0.0063} & \msd{99.48}{3.43} & \msd{9.75}{12.69} & \msd{0.0287}{0.0167} \\
\addlinespace[4pt]
 & FEBIC & \msd{100.00}{0.00} & \msd{0.07}{1.05} & \msd{0.0261}{0.0058} & \msd{100.00}{0.00} & \msd{0.30}{2.22} & \msd{0.0259}{0.0060} & \msd{99.64}{2.95} & \msd{5.59}{10.54} & \msd{0.0263}{0.0115} \\
\addlinespace[4pt]
 & EBIC & \msd{100.00}{0.00} & \msd{0.00}{0.00} & \msd{0.0261}{0.0056} & \msd{100.00}{0.00} & \msd{0.20}{1.82} & \msd{0.0258}{0.0057} & \msd{93.12}{12.50} & \msd{2.72}{6.85} & \msd{0.0384}{0.0289} \\
\midrule
B-spline & CV & \msd{100.00}{0.00} & \msd{78.43}{9.00} & \msd{0.0598}{0.0133} & \msd{100.00}{0.00} & \msd{78.89}{8.76} & \msd{0.0617}{0.0149} & \msd{99.72}{2.35} & \msd{79.44}{10.49} & \msd{0.0730}{0.0258} \\
\addlinespace[4pt]
 & FEBIC & \msd{100.00}{0.00} & \msd{0.17}{1.66} & \msd{0.0262}{0.0060} & \msd{100.00}{0.00} & \msd{0.37}{2.45} & \msd{0.0260}{0.0062} & \msd{97.56}{7.36} & \msd{5.87}{12.01} & \msd{0.0317}{0.0195} \\
\bottomrule
\end{tabular*}
\par\smallskip
\begin{minipage}{\textwidth}
\footnotesize
FEBIC: $(\lambda_0,\gamma)=(3\times10^{-4},0.5)$; EBIC: $\gamma=0.5$.
\end{minipage}
\end{table}

\vfill

\begin{table}[H]
\spacingset{1}
\centering
\caption{Gaussian, Scenario~II, $(n,p,q)=(200,200,10)$: mean (SD) over 500 replications.}
\label{tab:sim-gaussian-s2-setting5}
\fontsize{10}{11.5}\selectfont
\setlength{\tabcolsep}{2pt}
\renewcommand{\arraystretch}{1.1}
\begin{tabular*}{\linewidth}{@{\extracolsep{\fill}}ll*{9}{c}@{}}
\toprule
& & \multicolumn{3}{c}{$\rho=0$} & \multicolumn{3}{c}{$\rho=0.30$} & \multicolumn{3}{c}{$\rho=0.75$} \\
\cmidrule(lr){3-5}\cmidrule(lr){6-8}\cmidrule(lr){9-11}
Method & Rule & PDR (\%) & FDR (\%) & RER & PDR (\%) & FDR (\%) & RER & PDR (\%) & FDR (\%) & RER \\
\midrule
fEnet & CV & \msd{99.92}{0.89} & \msd{88.02}{2.67} & \msd{0.2925}{0.0485} & \msd{99.78}{1.47} & \msd{87.35}{3.09} & \msd{0.2933}{0.0620} & \msd{97.06}{5.87} & \msd{81.62}{8.35} & \msd{0.2412}{0.0876} \\
\addlinespace[4pt]
 & CV-refit & \msd{90.10}{10.99} & \msd{19.94}{15.35} & \msd{0.1801}{0.0760} & \msd{84.96}{13.41} & \msd{17.03}{15.67} & \msd{0.1959}{0.0922} & \msd{85.88}{13.63} & \msd{9.10}{11.53} & \msd{0.1183}{0.0669} \\
\addlinespace[4pt]
 & FEBIC & \msd{91.20}{8.36} & \msd{13.42}{11.13} & \msd{0.1569}{0.0689} & \msd{88.04}{9.92} & \msd{14.06}{12.78} & \msd{0.1693}{0.0776} & \msd{84.04}{12.36} & \msd{6.06}{9.89} & \msd{0.1110}{0.0525} \\
\addlinespace[4pt]
 & EBIC & \msd{73.74}{12.89} & \msd{2.53}{5.62} & \msd{0.2648}{0.1031} & \msd{68.82}{13.34} & \msd{2.69}{6.63} & \msd{0.2664}{0.1004} & \msd{51.60}{15.16} & \msd{0.85}{3.92} & \msd{0.2109}{0.0754} \\
\midrule
B-spline & CV & \msd{99.92}{0.89} & \msd{80.63}{5.05} & \msd{0.2105}{0.0469} & \msd{99.62}{2.11} & \msd{79.88}{5.46} & \msd{0.2162}{0.0542} & \msd{88.08}{9.97} & \msd{71.27}{11.71} & \msd{0.1966}{0.0718} \\
\addlinespace[4pt]
 & FEBIC & \msd{94.18}{7.24} & \msd{11.27}{9.47} & \msd{0.1302}{0.0577} & \msd{89.84}{9.72} & \msd{12.80}{11.68} & \msd{0.1527}{0.0712} & \msd{70.14}{11.49} & \msd{8.40}{12.08} & \msd{0.1465}{0.0673} \\
\bottomrule
\end{tabular*}
\par\smallskip
\begin{minipage}{\textwidth}
\footnotesize
FEBIC: $(\lambda_0,\gamma)=(3\times10^{-4},0.5)$; EBIC: $\gamma=0.5$.
\end{minipage}
\end{table}

\clearpage

\begin{table}[H]
\spacingset{1}
\centering
\pdfbookmark[3]{Scenario III}{tab:sim-gaussian-s3-setting1}
\caption{Gaussian, Scenario~III, $(n,p,q)=(500,50,5)$: mean (SD) over 500 replications.}
\label{tab:sim-gaussian-s3-setting1}
\fontsize{10}{11.5}\selectfont
\setlength{\tabcolsep}{2pt}
\renewcommand{\arraystretch}{1.1}
\begin{tabular*}{\linewidth}{@{\extracolsep{\fill}}ll*{9}{c}@{}}
\toprule
& & \multicolumn{3}{c}{$\rho=0$} & \multicolumn{3}{c}{$\rho=0.30$} & \multicolumn{3}{c}{$\rho=0.75$} \\
\cmidrule(lr){3-5}\cmidrule(lr){6-8}\cmidrule(lr){9-11}
Method & Rule & PDR (\%) & FDR (\%) & RER & PDR (\%) & FDR (\%) & RER & PDR (\%) & FDR (\%) & RER \\
\midrule
fEnet & CV & \msd{100.00}{0.00} & \msd{85.28}{3.56} & \msd{0.0357}{0.0058} & \msd{100.00}{0.00} & \msd{85.44}{3.87} & \msd{0.0368}{0.0081} & \msd{100.00}{0.00} & \msd{86.06}{7.16} & \msd{0.0408}{0.0150} \\
\addlinespace[4pt]
 & CV-refit & \msd{100.00}{0.00} & \msd{0.89}{4.80} & \msd{0.0162}{0.0039} & \msd{100.00}{0.00} & \msd{1.54}{6.36} & \msd{0.0163}{0.0043} & \msd{100.00}{0.00} & \msd{13.05}{13.09} & \msd{0.0159}{0.0052} \\
\addlinespace[4pt]
 & FEBIC & \msd{100.00}{0.00} & \msd{3.81}{8.17} & \msd{0.0174}{0.0047} & \msd{100.00}{0.00} & \msd{3.67}{8.42} & \msd{0.0172}{0.0049} & \msd{100.00}{0.00} & \msd{7.42}{9.96} & \msd{0.0151}{0.0047} \\
\addlinespace[4pt]
 & EBIC & \msd{100.00}{0.00} & \msd{0.00}{0.00} & \msd{0.0159}{0.0033} & \msd{100.00}{0.00} & \msd{0.00}{0.00} & \msd{0.0157}{0.0034} & \msd{97.84}{8.12} & \msd{5.37}{8.86} & \msd{0.0175}{0.0112} \\
\midrule
B-spline & CV & \msd{100.00}{0.00} & \msd{78.51}{7.47} & \msd{0.0420}{0.0079} & \msd{100.00}{0.00} & \msd{79.64}{6.50} & \msd{0.0434}{0.0099} & \msd{100.00}{0.00} & \msd{79.43}{7.98} & \msd{0.0422}{0.0158} \\
\addlinespace[4pt]
 & FEBIC & \msd{100.00}{0.00} & \msd{3.26}{7.35} & \msd{0.0171}{0.0043} & \msd{100.00}{0.00} & \msd{3.30}{7.69} & \msd{0.0170}{0.0047} & \msd{99.96}{0.89} & \msd{6.24}{10.67} & \msd{0.0154}{0.0048} \\
\bottomrule
\end{tabular*}
\par\smallskip
\begin{minipage}{\textwidth}
\footnotesize
FEBIC: $(\lambda_0,\gamma)=(3\times10^{-4},0.5)$; EBIC: $\gamma=0.5$.
\end{minipage}
\end{table}

\vfill

\begin{table}[H]
\spacingset{1}
\centering
\caption{Gaussian, Scenario~III, $(n,p,q)=(300,100,5)$: mean (SD) over 500 replications.}
\label{tab:sim-gaussian-s3-setting2}
\fontsize{10}{11.5}\selectfont
\setlength{\tabcolsep}{2pt}
\renewcommand{\arraystretch}{1.1}
\begin{tabular*}{\linewidth}{@{\extracolsep{\fill}}ll*{9}{c}@{}}
\toprule
& & \multicolumn{3}{c}{$\rho=0$} & \multicolumn{3}{c}{$\rho=0.30$} & \multicolumn{3}{c}{$\rho=0.75$} \\
\cmidrule(lr){3-5}\cmidrule(lr){6-8}\cmidrule(lr){9-11}
Method & Rule & PDR (\%) & FDR (\%) & RER & PDR (\%) & FDR (\%) & RER & PDR (\%) & FDR (\%) & RER \\
\midrule
fEnet & CV & \msd{100.00}{0.00} & \msd{89.85}{3.23} & \msd{0.0586}{0.0112} & \msd{100.00}{0.00} & \msd{89.81}{3.90} & \msd{0.0610}{0.0165} & \msd{99.24}{3.83} & \msd{87.66}{13.53} & \msd{0.0783}{0.0364} \\
\addlinespace[4pt]
 & CV-refit & \msd{100.00}{0.00} & \msd{0.85}{4.26} & \msd{0.0232}{0.0057} & \msd{100.00}{0.00} & \msd{1.05}{4.42} & \msd{0.0230}{0.0059} & \msd{99.20}{4.67} & \msd{19.04}{18.58} & \msd{0.0279}{0.0198} \\
\addlinespace[4pt]
 & FEBIC & \msd{100.00}{0.00} & \msd{5.67}{9.87} & \msd{0.0262}{0.0079} & \msd{100.00}{0.00} & \msd{5.10}{9.55} & \msd{0.0256}{0.0079} & \msd{99.76}{2.18} & \msd{13.61}{16.17} & \msd{0.0253}{0.0141} \\
\addlinespace[4pt]
 & EBIC & \msd{100.00}{0.00} & \msd{0.00}{0.00} & \msd{0.0227}{0.0051} & \msd{100.00}{0.00} & \msd{0.00}{0.00} & \msd{0.0225}{0.0055} & \msd{84.32}{18.88} & \msd{4.90}{9.84} & \msd{0.0514}{0.0419} \\
\midrule
B-spline & CV & \msd{100.00}{0.00} & \msd{80.96}{7.17} & \msd{0.0723}{0.0144} & \msd{100.00}{0.00} & \msd{80.79}{7.83} & \msd{0.0729}{0.0179} & \msd{99.64}{2.66} & \msd{81.08}{10.52} & \msd{0.0697}{0.0275} \\
\addlinespace[4pt]
 & FEBIC & \msd{100.00}{0.00} & \msd{4.88}{9.03} & \msd{0.0256}{0.0073} & \msd{100.00}{0.00} & \msd{4.32}{8.70} & \msd{0.0252}{0.0080} & \msd{98.96}{4.62} & \msd{19.58}{19.74} & \msd{0.0301}{0.0146} \\
\bottomrule
\end{tabular*}
\par\smallskip
\begin{minipage}{\textwidth}
\footnotesize
FEBIC: $(\lambda_0,\gamma)=(3\times10^{-4},0.5)$; EBIC: $\gamma=0.5$.
\end{minipage}
\end{table}

\clearpage

\begin{table}[H]
\spacingset{1}
\centering
\caption{Gaussian, Scenario~III, $(n,p,q)=(200,200,10)$: mean (SD) over 500 replications.}
\label{tab:sim-gaussian-s3-setting5}
\fontsize{10}{11.5}\selectfont
\setlength{\tabcolsep}{2pt}
\renewcommand{\arraystretch}{1.1}
\begin{tabular*}{\linewidth}{@{\extracolsep{\fill}}ll*{9}{c}@{}}
\toprule
& & \multicolumn{3}{c}{$\rho=0$} & \multicolumn{3}{c}{$\rho=0.30$} & \multicolumn{3}{c}{$\rho=0.75$} \\
\cmidrule(lr){3-5}\cmidrule(lr){6-8}\cmidrule(lr){9-11}
Method & Rule & PDR (\%) & FDR (\%) & RER & PDR (\%) & FDR (\%) & RER & PDR (\%) & FDR (\%) & RER \\
\midrule
fEnet & CV & \msd{100.00}{0.00} & \msd{91.67}{1.88} & \msd{0.1595}{0.0365} & \msd{100.00}{0.00} & \msd{91.98}{2.29} & \msd{0.1728}{0.0473} & \msd{93.62}{9.06} & \msd{86.86}{9.04} & \msd{0.1942}{0.0954} \\
\addlinespace[4pt]
 & CV-refit & \msd{98.96}{3.43} & \msd{20.10}{16.45} & \msd{0.0787}{0.0389} & \msd{95.88}{7.18} & \msd{32.98}{23.09} & \msd{0.1180}{0.0620} & \msd{81.42}{15.58} & \msd{17.61}{20.17} & \msd{0.1196}{0.0833} \\
\addlinespace[4pt]
 & FEBIC & \msd{99.68}{1.87} & \msd{12.28}{12.06} & \msd{0.0636}{0.0255} & \msd{97.08}{5.17} & \msd{24.58}{17.67} & \msd{0.0960}{0.0533} & \msd{83.96}{13.62} & \msd{21.06}{20.28} & \msd{0.1094}{0.0793} \\
\addlinespace[4pt]
 & EBIC & \msd{81.56}{13.20} & \msd{0.92}{3.28} & \msd{0.2054}{0.1136} & \msd{67.76}{15.78} & \msd{1.93}{5.48} & \msd{0.2571}{0.1053} & \msd{44.38}{15.44} & \msd{1.70}{6.56} & \msd{0.2093}{0.0906} \\
\midrule
B-spline & CV & \msd{100.00}{0.00} & \msd{76.22}{6.94} & \msd{0.1490}{0.0280} & \msd{100.00}{0.00} & \msd{76.66}{6.95} & \msd{0.1522}{0.0344} & \msd{89.92}{12.29} & \msd{75.01}{11.72} & \msd{0.1697}{0.0684} \\
\addlinespace[4pt]
 & FEBIC & \msd{99.94}{0.77} & \msd{6.62}{8.24} & \msd{0.0572}{0.0169} & \msd{99.32}{2.82} & \msd{16.08}{12.72} & \msd{0.0699}{0.0301} & \msd{73.40}{13.27} & \msd{31.90}{21.84} & \msd{0.1496}{0.0777} \\
\bottomrule
\end{tabular*}
\par\smallskip
\begin{minipage}{\textwidth}
\footnotesize
FEBIC: $(\lambda_0,\gamma)=(3\times10^{-4},0.5)$; EBIC: $\gamma=0.5$.
\end{minipage}
\end{table}

\vfill

\begin{table}[H]
\spacingset{1}
\centering
\pdfbookmark[2]{Poisson Responses}{poisson-results}
\pdfbookmark[3]{Scenario I}{tab:sim-poisson-s1-setting1}
\caption{Poisson, Scenario~I, $(n,p,q)=(500,50,5)$: mean (SD) over 500 replications.}
\label{tab:sim-poisson-s1-setting1}
\fontsize{10}{11.5}\selectfont
\setlength{\tabcolsep}{2pt}
\renewcommand{\arraystretch}{1.1}
\begin{tabular*}{\linewidth}{@{\extracolsep{\fill}}ll*{9}{c}@{}}
\toprule
& & \multicolumn{3}{c}{$\rho=0$} & \multicolumn{3}{c}{$\rho=0.30$} & \multicolumn{3}{c}{$\rho=0.75$} \\
\cmidrule(lr){3-5}\cmidrule(lr){6-8}\cmidrule(lr){9-11}
Method & Rule & PDR (\%) & FDR (\%) & RER & PDR (\%) & FDR (\%) & RER & PDR (\%) & FDR (\%) & RER \\
\midrule
fEnet & CV & \msd{100.00}{0.00} & \msd{86.48}{2.83} & \msd{0.1117}{0.0311} & \msd{100.00}{0.00} & \msd{86.09}{3.10} & \msd{0.1098}{0.0357} & \msd{100.00}{0.00} & \msd{85.61}{4.55} & \msd{0.0888}{0.0392} \\
\addlinespace[4pt]
 & CV-refit & \msd{100.00}{0.00} & \msd{0.62}{3.89} & \msd{0.0235}{0.0089} & \msd{100.00}{0.00} & \msd{1.12}{4.92} & \msd{0.0235}{0.0082} & \msd{99.88}{1.55} & \msd{13.22}{14.58} & \msd{0.0252}{0.0153} \\
\addlinespace[4pt]
 & FEBIC & \msd{100.00}{0.00} & \msd{0.00}{0.00} & \msd{0.0232}{0.0085} & \msd{99.96}{0.89} & \msd{0.10}{1.29} & \msd{0.0232}{0.0091} & \msd{99.36}{3.95} & \msd{6.21}{10.67} & \msd{0.0244}{0.0210} \\
\addlinespace[4pt]
 & EBIC & \msd{100.00}{0.00} & \msd{0.00}{0.00} & \msd{0.0232}{0.0085} & \msd{99.96}{0.89} & \msd{0.10}{1.29} & \msd{0.0232}{0.0091} & \msd{91.84}{14.01} & \msd{2.91}{7.49} & \msd{0.0393}{0.0353} \\
\midrule
B-spline & CV & \msd{100.00}{0.00} & \msd{73.04}{10.41} & \msd{0.0538}{0.0219} & \msd{100.00}{0.00} & \msd{73.41}{10.27} & \msd{0.0538}{0.0245} & \msd{100.00}{0.00} & \msd{76.41}{8.24} & \msd{0.0532}{0.0276} \\
\addlinespace[4pt]
 & FEBIC & \msd{100.00}{0.00} & \msd{0.00}{0.00} & \msd{0.0232}{0.0085} & \msd{100.00}{0.00} & \msd{0.03}{0.75} & \msd{0.0230}{0.0079} & \msd{98.64}{5.64} & \msd{3.11}{8.19} & \msd{0.0242}{0.0163} \\
\bottomrule
\end{tabular*}
\par\smallskip
\begin{minipage}{\textwidth}
\footnotesize
FEBIC: $(\lambda_0,\gamma)=(3\times10^{-4},0.5)$; EBIC: $\gamma=0.5$.
\end{minipage}
\end{table}

\clearpage

\begin{table}[H]
\spacingset{1}
\centering
\caption{Poisson, Scenario~I, $(n,p,q)=(300,100,5)$: mean (SD) over 500 replications.}
\label{tab:sim-poisson-s1-setting2}
\fontsize{10}{11.5}\selectfont
\setlength{\tabcolsep}{2pt}
\renewcommand{\arraystretch}{1.1}
\begin{tabular*}{\linewidth}{@{\extracolsep{\fill}}ll*{9}{c}@{}}
\toprule
& & \multicolumn{3}{c}{$\rho=0$} & \multicolumn{3}{c}{$\rho=0.30$} & \multicolumn{3}{c}{$\rho=0.75$} \\
\cmidrule(lr){3-5}\cmidrule(lr){6-8}\cmidrule(lr){9-11}
Method & Rule & PDR (\%) & FDR (\%) & RER & PDR (\%) & FDR (\%) & RER & PDR (\%) & FDR (\%) & RER \\
\midrule
fEnet & CV & \msd{100.00}{0.00} & \msd{87.44}{4.26} & \msd{0.1757}{0.0458} & \msd{100.00}{0.00} & \msd{87.47}{4.43} & \msd{0.1717}{0.0471} & \msd{99.72}{2.35} & \msd{86.32}{8.25} & \msd{0.1538}{0.0622} \\
\addlinespace[4pt]
 & CV-refit & \msd{100.00}{0.00} & \msd{2.74}{7.52} & \msd{0.0402}{0.0157} & \msd{99.92}{1.26} & \msd{6.54}{11.86} & \msd{0.0427}{0.0212} & \msd{97.16}{7.85} & \msd{15.74}{17.54} & \msd{0.0540}{0.0404} \\
\addlinespace[4pt]
 & FEBIC & \msd{100.00}{0.00} & \msd{0.23}{1.96} & \msd{0.0383}{0.0145} & \msd{99.92}{1.26} & \msd{2.03}{6.17} & \msd{0.0388}{0.0165} & \msd{92.76}{12.77} & \msd{5.40}{10.63} & \msd{0.0564}{0.0405} \\
\addlinespace[4pt]
 & EBIC & \msd{100.00}{0.00} & \msd{0.23}{1.96} & \msd{0.0383}{0.0145} & \msd{99.32}{3.63} & \msd{1.34}{4.78} & \msd{0.0419}{0.0258} & \msd{75.80}{19.88} & \msd{2.26}{6.89} & \msd{0.0957}{0.0599} \\
\midrule
B-spline & CV & \msd{100.00}{0.00} & \msd{78.91}{7.90} & \msd{0.1022}{0.0379} & \msd{100.00}{0.00} & \msd{79.23}{8.48} & \msd{0.1018}{0.0368} & \msd{99.00}{4.54} & \msd{78.07}{12.41} & \msd{0.1004}{0.0410} \\
\addlinespace[4pt]
 & FEBIC & \msd{100.00}{0.00} & \msd{0.00}{0.00} & \msd{0.0380}{0.0139} & \msd{100.00}{0.00} & \msd{0.48}{3.03} & \msd{0.0374}{0.0140} & \msd{88.36}{14.65} & \msd{4.46}{10.17} & \msd{0.0662}{0.0433} \\
\bottomrule
\end{tabular*}
\par\smallskip
\begin{minipage}{\textwidth}
\footnotesize
FEBIC: $(\lambda_0,\gamma)=(3\times10^{-4},0.5)$; EBIC: $\gamma=0.5$.
\end{minipage}
\end{table}

\vfill

\begin{table}[H]
\spacingset{1}
\centering
\caption{Poisson, Scenario~I, $(n,p,q)=(200,200,10)$: mean (SD) over 500 replications.}
\label{tab:sim-poisson-s1-setting5}
\fontsize{10}{11.5}\selectfont
\setlength{\tabcolsep}{2pt}
\renewcommand{\arraystretch}{1.1}
\begin{tabular*}{\linewidth}{@{\extracolsep{\fill}}ll*{9}{c}@{}}
\toprule
& & \multicolumn{3}{c}{$\rho=0$} & \multicolumn{3}{c}{$\rho=0.30$} & \multicolumn{3}{c}{$\rho=0.75$} \\
\cmidrule(lr){3-5}\cmidrule(lr){6-8}\cmidrule(lr){9-11}
Method & Rule & PDR (\%) & FDR (\%) & RER & PDR (\%) & FDR (\%) & RER & PDR (\%) & FDR (\%) & RER \\
\midrule
fEnet & CV & \msd{99.70}{1.93} & \msd{83.53}{3.93} & \msd{0.3140}{0.0607} & \msd{98.74}{4.36} & \msd{82.68}{5.10} & \msd{0.3073}{0.0672} & \msd{89.90}{12.05} & \msd{76.40}{11.83} & \msd{0.2516}{0.0858} \\
\addlinespace[4pt]
 & CV-refit & \msd{79.70}{21.85} & \msd{35.58}{18.60} & \msd{0.2972}{0.1075} & \msd{69.50}{22.35} & \msd{26.46}{20.85} & \msd{0.3073}{0.1077} & \msd{70.54}{19.44} & \msd{11.36}{15.34} & \msd{0.1829}{0.1027} \\
\addlinespace[4pt]
 & FEBIC & \msd{64.04}{15.84} & \msd{14.42}{12.65} & \msd{0.3407}{0.1070} & \msd{58.94}{15.45} & \msd{10.70}{13.00} & \msd{0.3245}{0.0971} & \msd{51.40}{14.92} & \msd{3.80}{9.16} & \msd{0.2125}{0.0893} \\
\addlinespace[4pt]
 & EBIC & \msd{43.40}{14.86} & \msd{7.26}{12.28} & \msd{0.4288}{0.0892} & \msd{42.68}{13.30} & \msd{4.89}{10.51} & \msd{0.3876}{0.0917} & \msd{35.06}{13.70} & \msd{1.78}{6.99} & \msd{0.2665}{0.0908} \\
\midrule
B-spline & CV & \msd{99.62}{2.46} & \msd{78.27}{5.35} & \msd{0.2708}{0.0648} & \msd{98.28}{4.37} & \msd{77.49}{6.09} & \msd{0.2683}{0.0709} & \msd{81.22}{12.58} & \msd{69.49}{14.42} & \msd{0.2199}{0.0788} \\
\addlinespace[4pt]
 & FEBIC & \msd{66.22}{15.67} & \msd{11.24}{11.54} & \msd{0.3257}{0.1039} & \msd{60.32}{14.98} & \msd{9.62}{11.87} & \msd{0.3170}{0.0957} & \msd{45.74}{12.41} & \msd{4.94}{10.22} & \msd{0.2157}{0.0805} \\
\bottomrule
\end{tabular*}
\par\smallskip
\begin{minipage}{\textwidth}
\footnotesize
FEBIC: $(\lambda_0,\gamma)=(3\times10^{-4},0.5)$; EBIC: $\gamma=0.5$.
\end{minipage}
\end{table}

\clearpage

\begin{table}[H]
\spacingset{1}
\centering
\pdfbookmark[3]{Scenario II}{tab:sim-poisson-s2-setting1}
\caption{Poisson, Scenario~II, $(n,p,q)=(500,50,5)$: mean (SD) over 500 replications.}
\label{tab:sim-poisson-s2-setting1}
\fontsize{10}{11.5}\selectfont
\setlength{\tabcolsep}{2pt}
\renewcommand{\arraystretch}{1.1}
\begin{tabular*}{\linewidth}{@{\extracolsep{\fill}}ll*{9}{c}@{}}
\toprule
& & \multicolumn{3}{c}{$\rho=0$} & \multicolumn{3}{c}{$\rho=0.30$} & \multicolumn{3}{c}{$\rho=0.75$} \\
\cmidrule(lr){3-5}\cmidrule(lr){6-8}\cmidrule(lr){9-11}
Method & Rule & PDR (\%) & FDR (\%) & RER & PDR (\%) & FDR (\%) & RER & PDR (\%) & FDR (\%) & RER \\
\midrule
fEnet & CV & \msd{100.00}{0.00} & \msd{84.80}{3.86} & \msd{0.0872}{0.0246} & \msd{100.00}{0.00} & \msd{84.84}{3.71} & \msd{0.0871}{0.0275} & \msd{100.00}{0.00} & \msd{83.96}{6.85} & \msd{0.0733}{0.0269} \\
\addlinespace[4pt]
 & CV-refit & \msd{100.00}{0.00} & \msd{0.54}{3.21} & \msd{0.0242}{0.0083} & \msd{100.00}{0.00} & \msd{1.06}{4.40} & \msd{0.0245}{0.0086} & \msd{99.60}{3.33} & \msd{9.34}{12.17} & \msd{0.0250}{0.0127} \\
\addlinespace[4pt]
 & FEBIC & \msd{100.00}{0.00} & \msd{0.00}{0.00} & \msd{0.0240}{0.0080} & \msd{100.00}{0.00} & \msd{0.03}{0.75} & \msd{0.0241}{0.0085} & \msd{98.80}{5.39} & \msd{3.60}{7.97} & \msd{0.0244}{0.0132} \\
\addlinespace[4pt]
 & EBIC & \msd{100.00}{0.00} & \msd{0.00}{0.00} & \msd{0.0240}{0.0080} & \msd{99.96}{0.89} & \msd{0.00}{0.00} & \msd{0.0242}{0.0095} & \msd{92.24}{13.66} & \msd{2.33}{6.64} & \msd{0.0344}{0.0238} \\
\midrule
B-spline & CV & \msd{100.00}{0.00} & \msd{74.76}{8.48} & \msd{0.0568}{0.0197} & \msd{100.00}{0.00} & \msd{75.41}{8.14} & \msd{0.0569}{0.0209} & \msd{99.92}{1.26} & \msd{76.32}{9.86} & \msd{0.0571}{0.0216} \\
\addlinespace[4pt]
 & FEBIC & \msd{100.00}{0.00} & \msd{0.00}{0.00} & \msd{0.0240}{0.0080} & \msd{100.00}{0.00} & \msd{0.00}{0.00} & \msd{0.0240}{0.0084} & \msd{96.76}{8.20} & \msd{2.93}{7.66} & \msd{0.0280}{0.0169} \\
\bottomrule
\end{tabular*}
\par\smallskip
\begin{minipage}{\textwidth}
\footnotesize
FEBIC: $(\lambda_0,\gamma)=(3\times10^{-4},0.5)$; EBIC: $\gamma=0.5$.
\end{minipage}
\end{table}

\vfill

\begin{table}[H]
\spacingset{1}
\centering
\caption{Poisson, Scenario~II, $(n,p,q)=(300,100,5)$: mean (SD) over 500 replications.}
\label{tab:sim-poisson-s2-setting2}
\fontsize{10}{11.5}\selectfont
\setlength{\tabcolsep}{2pt}
\renewcommand{\arraystretch}{1.1}
\begin{tabular*}{\linewidth}{@{\extracolsep{\fill}}ll*{9}{c}@{}}
\toprule
& & \multicolumn{3}{c}{$\rho=0$} & \multicolumn{3}{c}{$\rho=0.30$} & \multicolumn{3}{c}{$\rho=0.75$} \\
\cmidrule(lr){3-5}\cmidrule(lr){6-8}\cmidrule(lr){9-11}
Method & Rule & PDR (\%) & FDR (\%) & RER & PDR (\%) & FDR (\%) & RER & PDR (\%) & FDR (\%) & RER \\
\midrule
fEnet & CV & \msd{100.00}{0.00} & \msd{86.91}{4.23} & \msd{0.1501}{0.0449} & \msd{100.00}{0.00} & \msd{87.47}{3.59} & \msd{0.1515}{0.0456} & \msd{99.44}{3.30} & \msd{84.36}{8.84} & \msd{0.1375}{0.0578} \\
\addlinespace[4pt]
 & CV-refit & \msd{99.72}{2.35} & \msd{3.83}{9.14} & \msd{0.0444}{0.0229} & \msd{99.00}{4.54} & \msd{5.44}{11.01} & \msd{0.0484}{0.0302} & \msd{97.28}{7.84} & \msd{11.92}{14.91} & \msd{0.0505}{0.0366} \\
\addlinespace[4pt]
 & FEBIC & \msd{99.80}{1.99} & \msd{0.80}{4.13} & \msd{0.0417}{0.0197} & \msd{99.40}{3.42} & \msd{1.99}{6.37} & \msd{0.0433}{0.0250} & \msd{94.08}{11.05} & \msd{4.72}{10.06} & \msd{0.0507}{0.0341} \\
\addlinespace[4pt]
 & EBIC & \msd{98.96}{4.62} & \msd{0.19}{1.96} & \msd{0.0455}{0.0302} & \msd{97.28}{7.42} & \msd{0.64}{3.23} & \msd{0.0522}{0.0407} & \msd{77.32}{18.99} & \msd{1.62}{5.95} & \msd{0.0876}{0.0564} \\
\midrule
B-spline & CV & \msd{100.00}{0.00} & \msd{79.42}{7.69} & \msd{0.1065}{0.0375} & \msd{100.00}{0.00} & \msd{80.02}{7.50} & \msd{0.1095}{0.0391} & \msd{98.04}{6.09} & \msd{77.52}{11.39} & \msd{0.1101}{0.0453} \\
\addlinespace[4pt]
 & FEBIC & \msd{99.92}{1.26} & \msd{0.49}{2.94} & \msd{0.0407}{0.0172} & \msd{99.72}{2.35} & \msd{1.17}{4.78} & \msd{0.0410}{0.0189} & \msd{87.28}{13.69} & \msd{4.94}{10.62} & \msd{0.0663}{0.0423} \\
\bottomrule
\end{tabular*}
\par\smallskip
\begin{minipage}{\textwidth}
\footnotesize
FEBIC: $(\lambda_0,\gamma)=(3\times10^{-4},0.5)$; EBIC: $\gamma=0.5$.
\end{minipage}
\end{table}

\clearpage

\begin{table}[H]
\spacingset{1}
\centering
\caption{Poisson, Scenario~II, $(n,p,q)=(200,200,10)$: mean (SD) over 500 replications.}
\label{tab:sim-poisson-s2-setting5}
\fontsize{10}{11.5}\selectfont
\setlength{\tabcolsep}{2pt}
\renewcommand{\arraystretch}{1.1}
\begin{tabular*}{\linewidth}{@{\extracolsep{\fill}}ll*{9}{c}@{}}
\toprule
& & \multicolumn{3}{c}{$\rho=0$} & \multicolumn{3}{c}{$\rho=0.30$} & \multicolumn{3}{c}{$\rho=0.75$} \\
\cmidrule(lr){3-5}\cmidrule(lr){6-8}\cmidrule(lr){9-11}
Method & Rule & PDR (\%) & FDR (\%) & RER & PDR (\%) & FDR (\%) & RER & PDR (\%) & FDR (\%) & RER \\
\midrule
fEnet & CV & \msd{99.12}{3.04} & \msd{83.12}{4.26} & \msd{0.3138}{0.0686} & \msd{97.52}{5.96} & \msd{82.36}{5.10} & \msd{0.3084}{0.0670} & \msd{89.78}{10.64} & \msd{75.83}{11.48} & \msd{0.2437}{0.0776} \\
\addlinespace[4pt]
 & CV-refit & \msd{68.64}{23.99} & \msd{29.86}{20.37} & \msd{0.3273}{0.1037} & \msd{63.20}{22.57} & \msd{24.29}{21.04} & \msd{0.3199}{0.1070} & \msd{71.68}{18.74} & \msd{9.35}{13.71} & \msd{0.1793}{0.0852} \\
\addlinespace[4pt]
 & FEBIC & \msd{60.54}{14.39} & \msd{15.65}{13.44} & \msd{0.3382}{0.0935} & \msd{58.82}{14.13} & \msd{13.46}{13.43} & \msd{0.3196}{0.0971} & \msd{54.46}{14.94} & \msd{3.64}{8.66} & \msd{0.2008}{0.0761} \\
\addlinespace[4pt]
 & EBIC & \msd{42.64}{13.75} & \msd{7.14}{12.35} & \msd{0.4124}{0.0895} & \msd{41.80}{12.71} & \msd{4.56}{10.11} & \msd{0.3805}{0.0866} & \msd{33.96}{12.56} & \msd{0.67}{4.21} & \msd{0.2703}{0.0859} \\
\midrule
B-spline & CV & \msd{98.10}{4.54} & \msd{77.78}{6.11} & \msd{0.3011}{0.0705} & \msd{95.74}{7.57} & \msd{77.11}{6.35} & \msd{0.2969}{0.0687} & \msd{78.80}{12.18} & \msd{70.02}{12.76} & \msd{0.2342}{0.0739} \\
\addlinespace[4pt]
 & FEBIC & \msd{63.14}{14.32} & \msd{16.81}{13.43} & \msd{0.3286}{0.1020} & \msd{58.00}{14.06} & \msd{13.88}{13.59} & \msd{0.3230}{0.0963} & \msd{45.92}{12.18} & \msd{5.18}{11.12} & \msd{0.2175}{0.0775} \\
\bottomrule
\end{tabular*}
\par\smallskip
\begin{minipage}{\textwidth}
\footnotesize
FEBIC: $(\lambda_0,\gamma)=(3\times10^{-4},0.5)$; EBIC: $\gamma=0.5$.
\end{minipage}
\end{table}

\vfill

\begin{table}[H]
\spacingset{1}
\centering
\pdfbookmark[3]{Scenario III}{tab:sim-poisson-s3-setting1}
\caption{Poisson, Scenario~III, $(n,p,q)=(500,50,5)$: mean (SD) over 500 replications.}
\label{tab:sim-poisson-s3-setting1}
\fontsize{10}{11.5}\selectfont
\setlength{\tabcolsep}{2pt}
\renewcommand{\arraystretch}{1.1}
\begin{tabular*}{\linewidth}{@{\extracolsep{\fill}}ll*{9}{c}@{}}
\toprule
& & \multicolumn{3}{c}{$\rho=0$} & \multicolumn{3}{c}{$\rho=0.30$} & \multicolumn{3}{c}{$\rho=0.75$} \\
\cmidrule(lr){3-5}\cmidrule(lr){6-8}\cmidrule(lr){9-11}
Method & Rule & PDR (\%) & FDR (\%) & RER & PDR (\%) & FDR (\%) & RER & PDR (\%) & FDR (\%) & RER \\
\midrule
fEnet & CV & \msd{100.00}{0.00} & \msd{80.99}{6.05} & \msd{0.0559}{0.0241} & \msd{100.00}{0.00} & \msd{80.82}{7.54} & \msd{0.0580}{0.0256} & \msd{99.88}{1.55} & \msd{84.46}{8.91} & \msd{0.0614}{0.0284} \\
\addlinespace[4pt]
 & CV-refit & \msd{100.00}{0.00} & \msd{1.19}{5.54} & \msd{0.0221}{0.0086} & \msd{100.00}{0.00} & \msd{1.15}{5.25} & \msd{0.0219}{0.0097} & \msd{98.80}{5.53} & \msd{18.95}{17.85} & \msd{0.0277}{0.0196} \\
\addlinespace[4pt]
 & FEBIC & \msd{100.00}{0.00} & \msd{0.30}{2.22} & \msd{0.0218}{0.0083} & \msd{100.00}{0.00} & \msd{0.30}{2.67} & \msd{0.0217}{0.0096} & \msd{99.24}{4.41} & \msd{11.03}{14.82} & \msd{0.0237}{0.0142} \\
\addlinespace[4pt]
 & EBIC & \msd{100.00}{0.00} & \msd{0.00}{0.00} & \msd{0.0215}{0.0081} & \msd{99.96}{0.89} & \msd{0.00}{0.00} & \msd{0.0217}{0.0105} & \msd{85.80}{18.59} & \msd{5.22}{10.27} & \msd{0.0451}{0.0370} \\
\midrule
B-spline & CV & \msd{100.00}{0.00} & \msd{78.60}{7.68} & \msd{0.0611}{0.0229} & \msd{100.00}{0.00} & \msd{78.34}{8.59} & \msd{0.0609}{0.0220} & \msd{99.96}{0.89} & \msd{78.02}{9.00} & \msd{0.0550}{0.0240} \\
\addlinespace[4pt]
 & FEBIC & \msd{100.00}{0.00} & \msd{0.30}{2.22} & \msd{0.0218}{0.0084} & \msd{100.00}{0.00} & \msd{0.29}{2.33} & \msd{0.0217}{0.0096} & \msd{99.12}{4.11} & \msd{11.23}{13.85} & \msd{0.0241}{0.0119} \\
\bottomrule
\end{tabular*}
\par\smallskip
\begin{minipage}{\textwidth}
\footnotesize
FEBIC: $(\lambda_0,\gamma)=(3\times10^{-4},0.5)$; EBIC: $\gamma=0.5$.
\end{minipage}
\end{table}

\clearpage

\begin{table}[H]
\spacingset{1}
\centering
\caption{Poisson, Scenario~III, $(n,p,q)=(300,100,5)$: mean (SD) over 500 replications.}
\label{tab:sim-poisson-s3-setting2}
\fontsize{10}{11.5}\selectfont
\setlength{\tabcolsep}{2pt}
\renewcommand{\arraystretch}{1.1}
\begin{tabular*}{\linewidth}{@{\extracolsep{\fill}}ll*{9}{c}@{}}
\toprule
& & \multicolumn{3}{c}{$\rho=0$} & \multicolumn{3}{c}{$\rho=0.30$} & \multicolumn{3}{c}{$\rho=0.75$} \\
\cmidrule(lr){3-5}\cmidrule(lr){6-8}\cmidrule(lr){9-11}
Method & Rule & PDR (\%) & FDR (\%) & RER & PDR (\%) & FDR (\%) & RER & PDR (\%) & FDR (\%) & RER \\
\midrule
fEnet & CV & \msd{100.00}{0.00} & \msd{85.96}{5.48} & \msd{0.1018}{0.0403} & \msd{100.00}{0.00} & \msd{86.62}{6.37} & \msd{0.1052}{0.0444} & \msd{97.08}{7.18} & \msd{84.78}{16.14} & \msd{0.1174}{0.0586} \\
\addlinespace[4pt]
 & CV-refit & \msd{100.00}{0.00} & \msd{2.04}{7.44} & \msd{0.0334}{0.0135} & \msd{100.00}{0.00} & \msd{5.46}{12.64} & \msd{0.0354}{0.0177} & \msd{92.76}{12.26} & \msd{23.58}{23.50} & \msd{0.0620}{0.0491} \\
\addlinespace[4pt]
 & FEBIC & \msd{100.00}{0.00} & \msd{0.42}{2.75} & \msd{0.0326}{0.0128} & \msd{100.00}{0.00} & \msd{1.67}{5.77} & \msd{0.0328}{0.0140} & \msd{93.32}{12.64} & \msd{16.55}{18.92} & \msd{0.0526}{0.0425} \\
\addlinespace[4pt]
 & EBIC & \msd{100.00}{0.00} & \msd{0.03}{0.75} & \msd{0.0322}{0.0123} & \msd{99.36}{3.95} & \msd{0.86}{4.06} & \msd{0.0356}{0.0252} & \msd{65.12}{21.29} & \msd{3.22}{8.82} & \msd{0.1118}{0.0644} \\
\midrule
B-spline & CV & \msd{100.00}{0.00} & \msd{78.68}{9.21} & \msd{0.0988}{0.0344} & \msd{100.00}{0.00} & \msd{79.15}{8.60} & \msd{0.0989}{0.0361} & \msd{98.52}{5.39} & \msd{78.52}{13.73} & \msd{0.0952}{0.0391} \\
\addlinespace[4pt]
 & FEBIC & \msd{100.00}{0.00} & \msd{0.47}{2.75} & \msd{0.0324}{0.0125} & \msd{100.00}{0.00} & \msd{0.92}{3.91} & \msd{0.0322}{0.0133} & \msd{89.44}{14.00} & \msd{19.52}{20.99} & \msd{0.0628}{0.0402} \\
\bottomrule
\end{tabular*}
\par\smallskip
\begin{minipage}{\textwidth}
\footnotesize
FEBIC: $(\lambda_0,\gamma)=(3\times10^{-4},0.5)$; EBIC: $\gamma=0.5$.
\end{minipage}
\end{table}

\vfill

\begin{table}[H]
\spacingset{1}
\centering
\caption{Poisson, Scenario~III, $(n,p,q)=(200,200,10)$: mean (SD) over 500 replications.}
\label{tab:sim-poisson-s3-setting5}
\fontsize{10}{11.5}\selectfont
\setlength{\tabcolsep}{2pt}
\renewcommand{\arraystretch}{1.1}
\begin{tabular*}{\linewidth}{@{\extracolsep{\fill}}ll*{9}{c}@{}}
\toprule
& & \multicolumn{3}{c}{$\rho=0$} & \multicolumn{3}{c}{$\rho=0.30$} & \multicolumn{3}{c}{$\rho=0.75$} \\
\cmidrule(lr){3-5}\cmidrule(lr){6-8}\cmidrule(lr){9-11}
Method & Rule & PDR (\%) & FDR (\%) & RER & PDR (\%) & FDR (\%) & RER & PDR (\%) & FDR (\%) & RER \\
\midrule
fEnet & CV & \msd{100.00}{0.00} & \msd{92.09}{3.61} & \msd{0.2524}{0.0688} & \msd{99.74}{1.83} & \msd{91.99}{4.27} & \msd{0.2540}{0.0770} & \msd{88.98}{13.20} & \msd{85.32}{12.26} & \msd{0.2184}{0.0929} \\
\addlinespace[4pt]
 & CV-refit & \msd{93.64}{12.04} & \msd{49.51}{19.53} & \msd{0.1910}{0.0845} & \msd{81.58}{20.58} & \msd{42.95}{26.83} & \msd{0.2366}{0.0985} & \msd{62.98}{20.17} & \msd{16.68}{22.65} & \msd{0.1845}{0.1008} \\
\addlinespace[4pt]
 & FEBIC & \msd{83.92}{12.35} & \msd{22.90}{12.29} & \msd{0.2076}{0.0935} & \msd{73.26}{13.80} & \msd{23.07}{16.24} & \msd{0.2489}{0.1011} & \msd{60.68}{16.42} & \msd{14.99}{17.98} & \msd{0.1747}{0.0886} \\
\addlinespace[4pt]
 & EBIC & \msd{45.62}{13.66} & \msd{4.98}{9.96} & \msd{0.4092}{0.0899} & \msd{41.68}{13.31} & \msd{3.55}{8.61} & \msd{0.3653}{0.0932} & \msd{30.54}{12.77} & \msd{2.11}{8.52} & \msd{0.2568}{0.0946} \\
\midrule
B-spline & CV & \msd{99.98}{0.45} & \msd{76.96}{6.13} & \msd{0.2010}{0.0605} & \msd{99.36}{2.76} & \msd{77.12}{7.03} & \msd{0.2047}{0.0656} & \msd{77.36}{16.23} & \msd{71.81}{13.45} & \msd{0.2049}{0.0819} \\
\addlinespace[4pt]
 & FEBIC & \msd{91.06}{10.36} & \msd{16.38}{11.67} & \msd{0.1532}{0.0850} & \msd{79.84}{14.37} & \msd{20.41}{14.63} & \msd{0.2087}{0.0970} & \msd{50.76}{12.14} & \msd{19.00}{20.88} & \msd{0.2002}{0.0931} \\
\bottomrule
\end{tabular*}
\par\smallskip
\begin{minipage}{\textwidth}
\footnotesize
FEBIC: $(\lambda_0,\gamma)=(3\times10^{-4},0.5)$; EBIC: $\gamma=0.5$.
\end{minipage}
\end{table}

\clearpage

\begin{table}[H]
\spacingset{1}
\centering
\pdfbookmark[2]{Sensitivity to the FEBIC Penalty}{gamma-results}
\pdfbookmark[3]{Gaussian responses}{sensitivity-gaussian}
\caption{fEnet $\gamma$ sensitivity, Gaussian, $(n,p,q)=(200,200,10)$: mean (SD) over 500 replications.}
\label{tab:gaussian-fenet-gamma-sensitivity}
\fontsize{9}{10.5}\selectfont
\setlength{\tabcolsep}{2pt}
\renewcommand{\arraystretch}{1.36}
\begin{tabular*}{\linewidth}{@{\extracolsep{\fill}}l*{6}{c}@{}}
\toprule
& \multicolumn{2}{c}{$\rho=0$} & \multicolumn{2}{c}{$\rho=0.30$} & \multicolumn{2}{c}{$\rho=0.75$} \\
\cmidrule(lr){2-3}\cmidrule(lr){4-5}\cmidrule(lr){6-7}
Selection rule & PDR (\%) & FDR (\%) & PDR (\%) & FDR (\%) & PDR (\%) & FDR (\%) \\
\midrule
\multicolumn{7}{c}{\textit{Scenario~I}} \\
FEBIC ($\gamma=0.00$) & 96.14 (6.37) & 12.34 (10.26) & 91.66 (8.99) & 15.06 (12.59) & 84.52 (12.93) & 8.45 (12.46) \\
FEBIC ($\gamma=0.25$) & 95.94 (6.50) & 11.92 (10.00) & 91.00 (9.27) & 14.08 (12.12) & 82.60 (13.52) & 7.62 (11.96) \\
FEBIC ($\gamma=0.50$) & 95.44 (7.13) & 11.21 (9.57) & 90.30 (9.71) & 13.02 (11.85) & 80.66 (14.08) & 6.75 (11.05) \\
FEBIC ($\gamma=0.75$) & 95.06 (7.50) & 10.68 (9.23) & 89.48 (10.23) & 11.89 (11.47) & 79.02 (14.17) & 6.15 (10.74) \\
FEBIC ($\gamma=1.00$) & 94.54 (7.88) & 10.01 (8.86) & 88.88 (10.46) & 11.12 (11.11) & 77.00 (14.65) & 5.28 (10.06) \\
CV & 100.00 (0.00) & 87.11 (3.25) & 99.94 (0.77) & 86.65 (3.65) & 96.88 (5.99) & 81.42 (8.91) \\
CV-refit & 96.64 (6.93) & 22.93 (15.83) & 90.24 (11.98) & 21.36 (17.42) & 85.54 (14.31) & 11.43 (13.26) \\
EBIC ($\gamma=0.50$) & 79.74 (13.83) & 2.90 (5.53) & 71.06 (13.53) & 2.63 (5.91) & 50.60 (14.56) & 1.35 (5.48) \\
\midrule
\multicolumn{7}{c}{\textit{Scenario~II}} \\
FEBIC ($\gamma=0.00$) & 92.46 (7.71) & 15.32 (11.82) & 89.66 (9.39) & 16.72 (13.83) & 87.68 (10.99) & 8.44 (11.43) \\
FEBIC ($\gamma=0.25$) & 91.72 (8.07) & 14.24 (11.29) & 88.72 (9.76) & 15.19 (12.99) & 85.90 (11.92) & 7.25 (10.72) \\
FEBIC ($\gamma=0.50$) & 91.20 (8.36) & 13.42 (11.13) & 88.04 (9.92) & 14.06 (12.78) & 84.04 (12.36) & 6.06 (9.89) \\
FEBIC ($\gamma=0.75$) & 90.40 (8.69) & 12.31 (10.59) & 86.76 (10.65) & 12.45 (12.09) & 82.34 (12.83) & 5.34 (9.52) \\
FEBIC ($\gamma=1.00$) & 89.66 (9.05) & 11.20 (10.35) & 85.68 (11.10) & 11.17 (11.50) & 80.74 (13.11) & 4.68 (8.95) \\
CV & 99.92 (0.89) & 88.02 (2.67) & 99.78 (1.47) & 87.35 (3.09) & 97.06 (5.87) & 81.62 (8.35) \\
CV-refit & 90.10 (10.99) & 19.94 (15.35) & 84.96 (13.41) & 17.03 (15.67) & 85.88 (13.63) & 9.10 (11.53) \\
EBIC ($\gamma=0.50$) & 73.74 (12.89) & 2.53 (5.62) & 68.82 (13.34) & 2.69 (6.63) & 51.60 (15.16) & 0.85 (3.92) \\
\midrule
\multicolumn{7}{c}{\textit{Scenario~III}} \\
FEBIC ($\gamma=0.00$) & 99.90 (1.00) & 16.37 (13.92) & 98.28 (4.03) & 30.91 (18.31) & 88.24 (11.24) & 31.79 (21.89) \\
FEBIC ($\gamma=0.25$) & 99.80 (1.40) & 13.45 (12.45) & 97.76 (4.45) & 27.78 (18.18) & 86.38 (12.30) & 26.44 (21.05) \\
FEBIC ($\gamma=0.50$) & 99.68 (1.87) & 12.28 (12.06) & 97.08 (5.17) & 24.58 (17.67) & 83.96 (13.62) & 21.06 (20.28) \\
FEBIC ($\gamma=0.75$) & 99.58 (2.20) & 11.59 (11.68) & 96.42 (5.75) & 22.62 (17.06) & 82.28 (14.48) & 17.54 (18.38) \\
FEBIC ($\gamma=1.00$) & 99.42 (2.66) & 11.00 (11.17) & 95.60 (6.44) & 20.55 (16.27) & 79.98 (15.19) & 14.65 (16.91) \\
CV & 100.00 (0.00) & 91.67 (1.88) & 100.00 (0.00) & 91.98 (2.29) & 93.62 (9.06) & 86.86 (9.04) \\
CV-refit & 98.96 (3.43) & 20.10 (16.45) & 95.88 (7.18) & 32.98 (23.09) & 81.42 (15.58) & 17.61 (20.17) \\
EBIC ($\gamma=0.50$) & 81.56 (13.20) & 0.92 (3.28) & 67.76 (15.78) & 1.93 (5.48) & 44.38 (15.44) & 1.70 (6.56) \\
\bottomrule
\end{tabular*}
\end{table}

\clearpage

\begin{table}[H]
\spacingset{1}
\centering
\pdfbookmark[3]{Logistic responses}{sensitivity-logistic}
\caption{fEnet $\gamma$ sensitivity, Logistic, $(n,p,q)=(200,200,10)$: mean (SD) over 500 replications.}
\label{tab:logistic-fenet-gamma-sensitivity}
\fontsize{9}{10.5}\selectfont
\setlength{\tabcolsep}{2pt}
\renewcommand{\arraystretch}{1.36}
\begin{tabular*}{\linewidth}{@{\extracolsep{\fill}}l*{6}{c}@{}}
\toprule
& \multicolumn{2}{c}{$\rho=0$} & \multicolumn{2}{c}{$\rho=0.30$} & \multicolumn{2}{c}{$\rho=0.75$} \\
\cmidrule(lr){2-3}\cmidrule(lr){4-5}\cmidrule(lr){6-7}
Selection rule & PDR (\%) & FDR (\%) & PDR (\%) & FDR (\%) & PDR (\%) & FDR (\%) \\
\midrule
\multicolumn{7}{c}{\textit{Scenario~I}} \\
FEBIC ($\gamma=0.00$) & 92.00 (10.61) & 43.34 (22.17) & 86.76 (12.67) & 42.31 (23.89) & 72.18 (20.34) & 14.69 (19.45) \\
FEBIC ($\gamma=0.25$) & 82.54 (16.29) & 26.11 (17.96) & 74.48 (19.22) & 21.70 (19.91) & 63.10 (22.42) & 6.77 (11.87) \\
FEBIC ($\gamma=0.50$) & 72.22 (22.33) & 15.77 (14.24) & 63.78 (23.79) & 11.40 (14.50) & 54.68 (23.21) & 3.79 (8.75) \\
FEBIC ($\gamma=0.75$) & 58.70 (29.21) & 8.50 (11.10) & 52.92 (26.09) & 5.53 (10.16) & 45.92 (21.96) & 1.98 (6.28) \\
FEBIC ($\gamma=1.00$) & 38.80 (32.64) & 3.47 (7.45) & 38.70 (26.67) & 1.96 (6.27) & 39.02 (20.30) & 1.13 (4.85) \\
CV & 99.40 (2.46) & 84.52 (4.14) & 97.76 (4.92) & 83.17 (5.63) & 91.80 (9.95) & 80.61 (8.22) \\
CV-refit & 59.36 (28.29) & 14.82 (15.52) & 56.74 (23.20) & 10.33 (14.95) & 68.76 (20.30) & 6.53 (10.66) \\
EBIC ($\gamma=0.50$) & 0.04 (0.63) & 0.00 (0.00) & 0.42 (2.29) & 0.00 (0.00) & 7.80 (10.46) & 0.00 (0.00) \\
\midrule
\multicolumn{7}{c}{\textit{Scenario~II}} \\
FEBIC ($\gamma=0.00$) & 86.48 (12.11) & 45.37 (22.21) & 83.08 (13.45) & 42.82 (22.82) & 76.00 (17.15) & 16.64 (18.10) \\
FEBIC ($\gamma=0.25$) & 76.00 (15.83) & 26.38 (17.27) & 71.52 (16.93) & 22.66 (18.44) & 66.76 (19.61) & 7.87 (12.20) \\
FEBIC ($\gamma=0.50$) & 65.08 (19.90) & 16.09 (14.50) & 61.78 (19.30) & 11.98 (14.01) & 57.08 (20.12) & 3.74 (8.34) \\
FEBIC ($\gamma=0.75$) & 55.36 (22.35) & 9.36 (11.62) & 52.06 (21.69) & 6.32 (10.33) & 47.44 (20.33) & 1.76 (6.13) \\
FEBIC ($\gamma=1.00$) & 42.66 (25.61) & 4.95 (8.77) & 40.30 (22.53) & 2.44 (6.48) & 40.44 (19.31) & 1.00 (5.06) \\
CV & 98.02 (4.33) & 85.18 (3.78) & 96.32 (7.19) & 84.41 (5.02) & 91.94 (9.81) & 81.76 (7.51) \\
CV-refit & 52.18 (26.47) & 14.34 (18.25) & 50.40 (22.90) & 9.36 (15.21) & 70.10 (19.74) & 5.71 (10.58) \\
EBIC ($\gamma=0.50$) & 0.06 (0.77) & 0.00 (0.00) & 0.48 (2.40) & 0.00 (0.00) & 7.54 (10.66) & 0.00 (0.00) \\
\midrule
\multicolumn{7}{c}{\textit{Scenario~III}} \\
FEBIC ($\gamma=0.00$) & 95.98 (5.91) & 43.08 (16.04) & 89.14 (9.23) & 49.98 (16.98) & 76.08 (15.07) & 38.07 (21.10) \\
FEBIC ($\gamma=0.25$) & 90.92 (9.17) & 28.95 (14.88) & 80.48 (12.81) & 29.78 (17.72) & 63.62 (17.45) & 15.82 (17.19) \\
FEBIC ($\gamma=0.50$) & 85.04 (11.90) & 20.32 (13.10) & 72.34 (15.68) & 17.15 (15.55) & 53.58 (17.24) & 6.72 (11.62) \\
FEBIC ($\gamma=0.75$) & 79.82 (13.99) & 14.50 (11.73) & 65.32 (17.03) & 9.70 (12.00) & 46.10 (17.02) & 3.89 (9.11) \\
FEBIC ($\gamma=1.00$) & 71.48 (17.81) & 8.44 (9.96) & 56.70 (19.28) & 4.89 (8.33) & 40.30 (16.80) & 2.28 (7.48) \\
CV & 99.94 (0.77) & 93.21 (1.42) & 99.76 (1.66) & 92.93 (1.89) & 91.66 (10.53) & 90.69 (4.35) \\
CV-refit & 90.64 (11.96) & 41.05 (21.73) & 76.72 (19.05) & 33.47 (27.45) & 66.62 (18.35) & 13.67 (19.39) \\
EBIC ($\gamma=0.50$) & 0.04 (0.63) & 0.00 (0.00) & 0.68 (2.67) & 0.00 (0.00) & 10.98 (11.57) & 0.00 (0.00) \\
\bottomrule
\end{tabular*}
\end{table}

\clearpage

\begin{table}[H]
\spacingset{1}
\centering
\pdfbookmark[3]{Poisson responses}{sensitivity-poisson}
\caption{fEnet $\gamma$ sensitivity, Poisson, $(n,p,q)=(200,200,10)$: mean (SD) over 500 replications.}
\label{tab:poisson-fenet-gamma-sensitivity}
\fontsize{9}{10.5}\selectfont
\setlength{\tabcolsep}{2pt}
\renewcommand{\arraystretch}{1.36}
\begin{tabular*}{\linewidth}{@{\extracolsep{\fill}}l*{6}{c}@{}}
\toprule
& \multicolumn{2}{c}{$\rho=0$} & \multicolumn{2}{c}{$\rho=0.30$} & \multicolumn{2}{c}{$\rho=0.75$} \\
\cmidrule(lr){2-3}\cmidrule(lr){4-5}\cmidrule(lr){6-7}
Selection rule & PDR (\%) & FDR (\%) & PDR (\%) & FDR (\%) & PDR (\%) & FDR (\%) \\
\midrule
\multicolumn{7}{c}{\textit{Scenario~I}} \\
FEBIC ($\gamma=0.00$) & 67.18 (15.03) & 16.53 (12.54) & 62.04 (14.87) & 12.21 (13.25) & 54.72 (15.12) & 4.57 (10.08) \\
FEBIC ($\gamma=0.25$) & 65.88 (15.55) & 15.50 (12.55) & 60.26 (15.17) & 11.40 (13.13) & 53.26 (15.02) & 4.15 (9.52) \\
FEBIC ($\gamma=0.50$) & 64.04 (15.84) & 14.42 (12.65) & 58.94 (15.45) & 10.70 (13.00) & 51.40 (14.92) & 3.80 (9.16) \\
FEBIC ($\gamma=0.75$) & 61.82 (16.22) & 13.27 (12.51) & 57.42 (15.43) & 9.86 (12.85) & 49.14 (14.47) & 3.63 (9.09) \\
FEBIC ($\gamma=1.00$) & 60.12 (16.31) & 12.55 (12.35) & 56.06 (15.27) & 8.98 (12.57) & 47.48 (14.65) & 3.29 (8.74) \\
CV & 99.70 (1.93) & 83.53 (3.93) & 98.74 (4.36) & 82.68 (5.10) & 89.90 (12.05) & 76.40 (11.83) \\
CV-refit & 79.70 (21.85) & 35.58 (18.60) & 69.50 (22.35) & 26.46 (20.85) & 70.54 (19.44) & 11.36 (15.34) \\
EBIC ($\gamma=0.50$) & 43.40 (14.86) & 7.26 (12.28) & 42.68 (13.30) & 4.89 (10.51) & 35.06 (13.70) & 1.78 (6.99) \\
\midrule
\multicolumn{7}{c}{\textit{Scenario~II}} \\
FEBIC ($\gamma=0.00$) & 64.00 (14.48) & 18.32 (13.66) & 62.08 (13.71) & 15.88 (14.05) & 59.62 (14.58) & 4.79 (9.82) \\
FEBIC ($\gamma=0.25$) & 62.44 (14.35) & 17.08 (13.41) & 60.44 (13.96) & 14.63 (13.72) & 57.12 (14.74) & 4.06 (9.11) \\
FEBIC ($\gamma=0.50$) & 60.54 (14.39) & 15.65 (13.44) & 58.82 (14.13) & 13.46 (13.43) & 54.46 (14.94) & 3.64 (8.66) \\
FEBIC ($\gamma=0.75$) & 59.12 (14.77) & 14.61 (13.24) & 57.28 (13.89) & 12.25 (13.18) & 51.98 (14.95) & 3.15 (8.06) \\
FEBIC ($\gamma=1.00$) & 57.38 (14.68) & 13.42 (13.02) & 55.52 (14.01) & 11.16 (13.00) & 50.00 (14.79) & 2.76 (7.47) \\
CV & 99.12 (3.04) & 83.12 (4.26) & 97.52 (5.96) & 82.36 (5.10) & 89.78 (10.64) & 75.83 (11.48) \\
CV-refit & 68.64 (23.99) & 29.86 (20.37) & 63.20 (22.57) & 24.29 (21.04) & 71.68 (18.74) & 9.35 (13.71) \\
EBIC ($\gamma=0.50$) & 42.64 (13.75) & 7.14 (12.35) & 41.80 (12.71) & 4.56 (10.11) & 33.96 (12.56) & 0.67 (4.21) \\
\midrule
\multicolumn{7}{c}{\textit{Scenario~III}} \\
FEBIC ($\gamma=0.00$) & 87.52 (10.96) & 26.78 (12.79) & 78.20 (12.68) & 29.82 (16.51) & 65.86 (15.90) & 20.55 (20.06) \\
FEBIC ($\gamma=0.25$) & 85.96 (11.45) & 24.65 (12.37) & 75.42 (13.24) & 25.92 (16.60) & 62.96 (16.52) & 17.41 (18.98) \\
FEBIC ($\gamma=0.50$) & 83.92 (12.35) & 22.90 (12.29) & 73.26 (13.80) & 23.07 (16.24) & 60.68 (16.42) & 14.99 (17.98) \\
FEBIC ($\gamma=0.75$) & 81.66 (12.91) & 20.71 (12.36) & 70.90 (13.96) & 20.91 (15.87) & 57.66 (16.69) & 12.53 (17.03) \\
FEBIC ($\gamma=1.00$) & 79.68 (13.68) & 18.87 (12.08) & 68.74 (14.19) & 18.30 (15.51) & 55.26 (16.59) & 11.20 (16.19) \\
CV & 100.00 (0.00) & 92.09 (3.61) & 99.74 (1.83) & 91.99 (4.27) & 88.98 (13.20) & 85.32 (12.26) \\
CV-refit & 93.64 (12.04) & 49.51 (19.53) & 81.58 (20.58) & 42.95 (26.83) & 62.98 (20.17) & 16.68 (22.65) \\
EBIC ($\gamma=0.50$) & 45.62 (13.66) & 4.98 (9.96) & 41.68 (13.31) & 3.55 (8.61) & 30.54 (12.77) & 2.11 (8.52) \\
\bottomrule
\end{tabular*}
\end{table}

\clearpage

\section{Real Data Analysis}
\label{realdata}

\begin{figure}[p]
\spacingset{1}
\centering
\includegraphics[width=.40\linewidth]{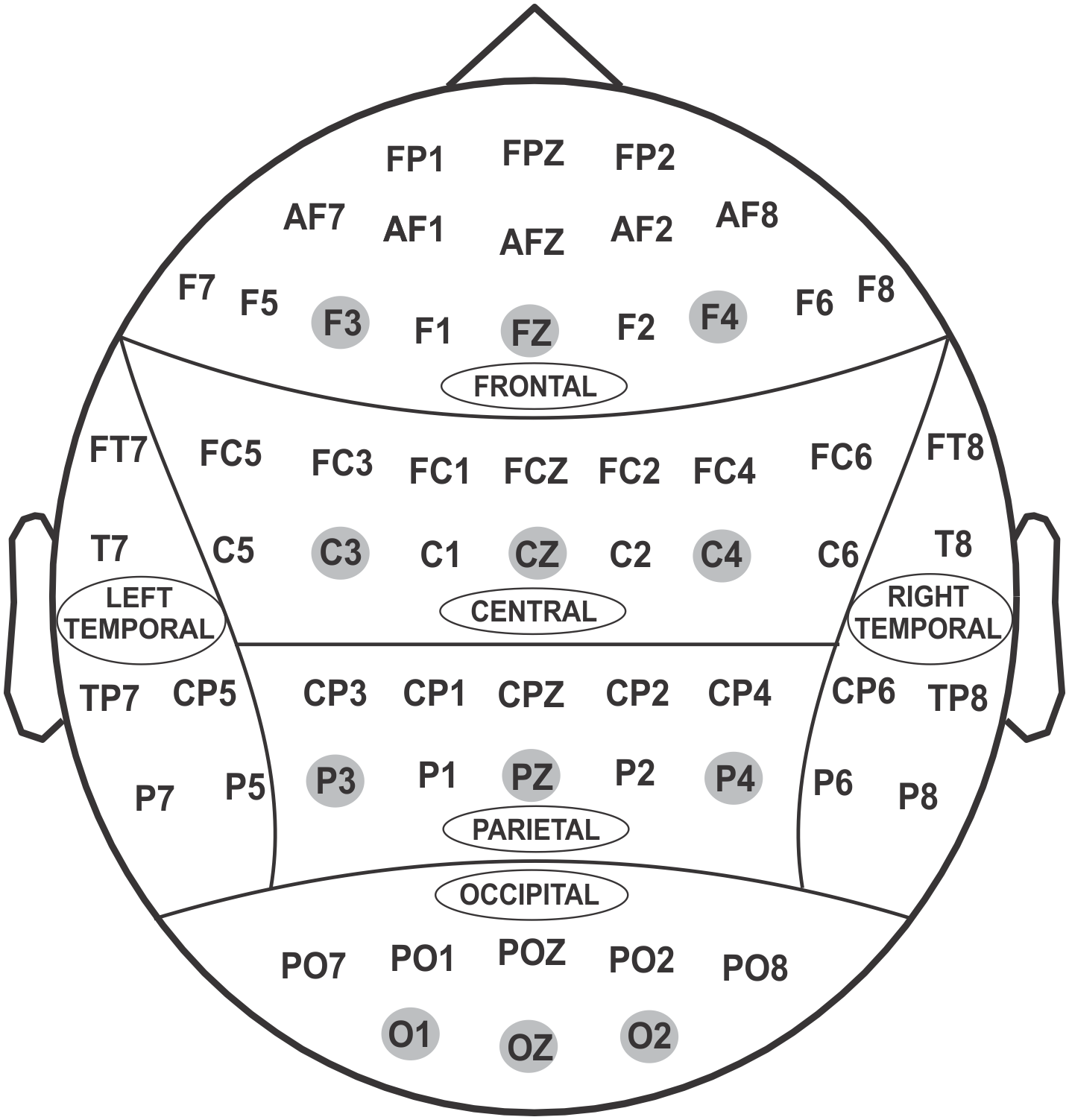}
\caption{EEG electrode locations \citep{kamarajan2015theta}.}
\label{fig:eeg-electrode-layout}
\par\medskip
\includegraphics[width=.98\linewidth,height=.85\textheight,keepaspectratio]{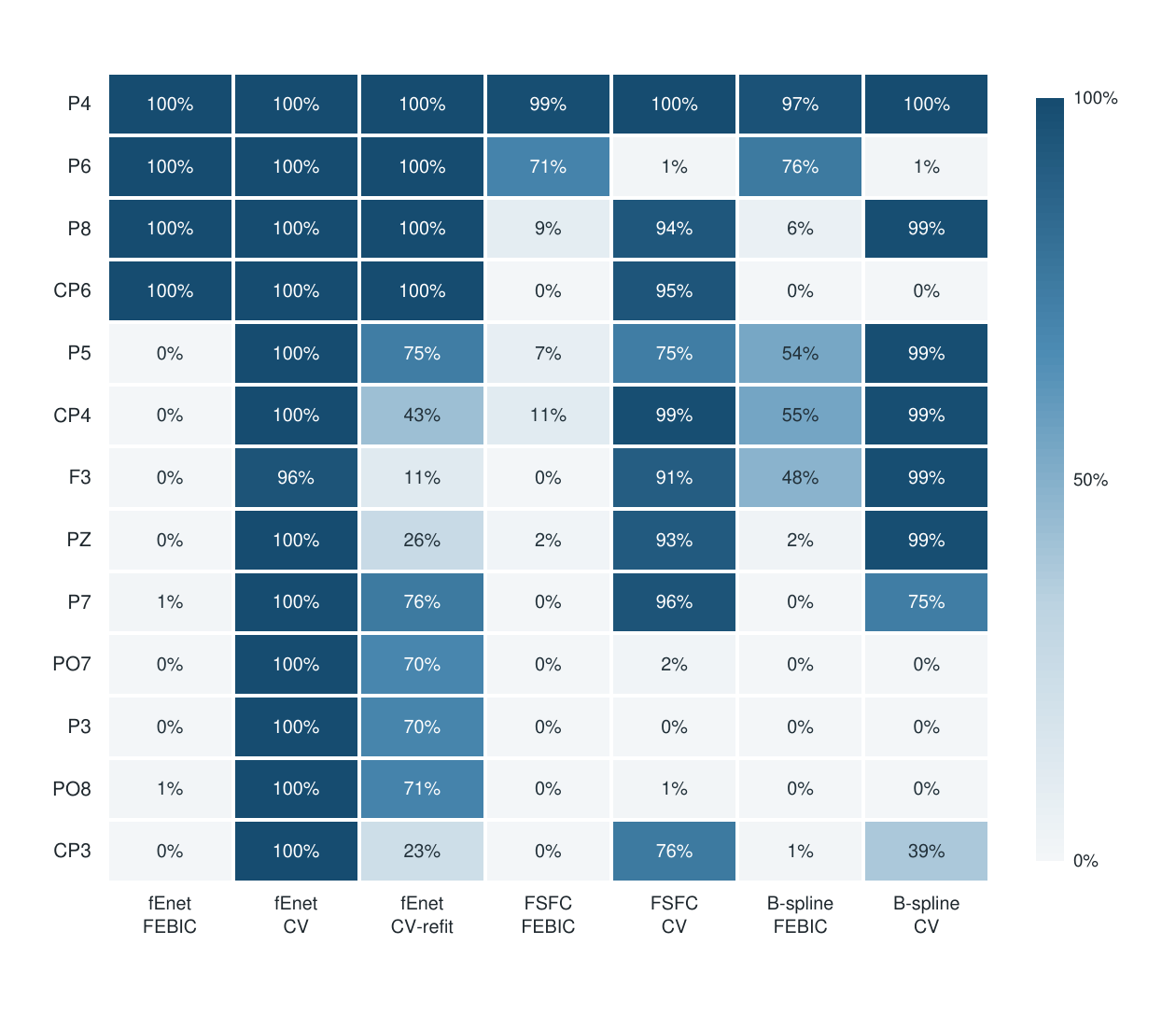}
\caption{EEG channel selection frequencies across 122 leave-one-out fits.}
\label{fig:eeg-frequency}
\end{figure}

We apply the proposed method to the electroencephalography (EEG)
data from the UCI alcoholism study
(\citealp{begleiter1995eeg}; \url{https://kdd.ics.uci.edu/databases/eeg/eeg.html}).
The data comprise 122 participants, including 77 with alcohol
dependence and 45 controls. For each participant, we average the
EEG trajectories across single-stimulus trials, with each trajectory
consisting of 256 measurements sampled at 256 Hz. After excluding
channels $X$, $Y$, and ND, we retain 61 channels as functional predictors
and use alcohol-dependence status as the binary response.
The scalp locations of these channels are shown in
Figure~\ref{fig:eeg-electrode-layout}. We fit a functional logistic regression model with an unpenalized intercept, coding alcohol dependence as one and control status as zero. The candidate sequences, tuning grids, model selection rules, and prediction procedures for fEnet, the B-spline method of \citet{gertheiss2013variable}, and the FPCA-based FSFC method of
\citet{boschi2024fsfc} follow those used in the logistic simulations
in Section~\ref{sec:simulation}. We evaluate all methods using leave-one-out cross-validation, with all preprocessing, tuning, and model selection performed within each training set. Table~\ref{tab:eeg61_results} reports the average number of selected channels, the percentage of participants misclassified (Error) and the area under the receiver operating characteristic curve (AUC). Both performance measures are computed from the pooled leave-one-out predictions. As fEnet--EBIC selects an empty model in all 122 fits, its AUC is reported as the no-discrimination benchmark of $0.500$.

\begin{figure}[p]
\spacingset{1}
\centering
\includegraphics[width=\linewidth,height=.80\textheight,keepaspectratio]{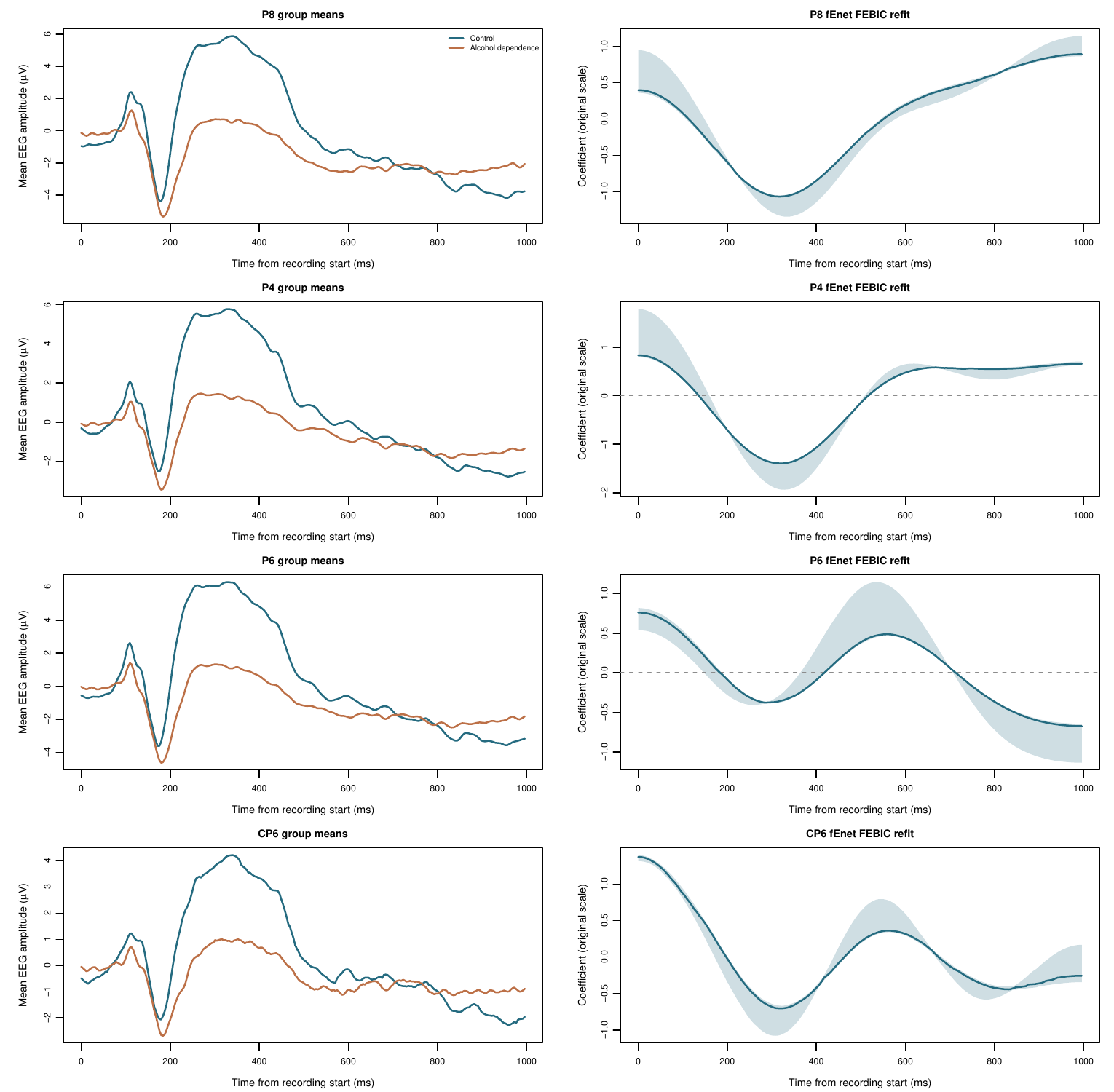}
\caption{Mean EEG trajectories (in $\mu$V; left) and fEnet--FEBIC coefficient functions (right). Coefficient curves and bands show the leave-one-out median and interquartile range.}
\label{fig:eeg-curves}
\end{figure}

Among the methods considered, fEnet--FEBIC achieves the joint lowest misclassification rate ($19.67\%$) and the highest AUC ($0.827$), while selecting an average of only 4.02 channels, compared with $24.59\%$, $0.787$, and 14.01 channels for fEnet--CV-refit, respectively. Under the same FEBIC criterion, the FSFC and B-spline paths yield higher misclassification rates of $20.49\%$ and $23.77\%$, respectively. Within each candidate path, EBIC selects the fewest channels but yields the highest misclassification rate. Figures~\ref{fig:eeg-electrode-layout}, \ref{fig:eeg-frequency}, and \ref{fig:eeg-curves} show the electrode locations, selection frequencies, group-specific mean trajectories, and estimated coefficient functions. Compared with CV, FEBIC selects substantially fewer channels. In particular, fEnet--FEBIC selects P4, P6, P8, and CP6 in all 122 fits, forming a spatially concentrated group over the right parietal and neighbouring regions. This pattern is consistent with the importance of parietal and central channels for alcohol-dependence classification reported by \citet{sangle2025explaining}. \citet{tcheslavski2019alcohol} also identified pronounced group differences in lower- and upper-alpha power at these four channels. At these channels, controls show higher mean EEG amplitudes around 250--450 ms. The negative estimated coefficients around 300--400 ms associate higher amplitudes in this interval with a lower fitted probability of alcohol dependence, after adjustment for the other selected channels. This direction agrees with the attenuated parietal P300 responses reported in the same dataset by \citet{kawala2026p300}.

\begin{table}[!htbp]
\spacingset{1}
\centering
\caption{EEG leave-one-out results for 122 participants. Parentheses give bootstrap SDs from 2,000 resamples of participants without refitting.}
\label{tab:eeg61_results}
\small
\setlength{\tabcolsep}{6pt}
\setlength{\belowcaptionskip}{1pt}
\renewcommand{\arraystretch}{1.12}
\begin{tabular}{clrrr}
\toprule
Candidate & Selection & Mean channels & Error (\%) & AUC \\
\midrule
\multirow{4}{*}{fEnet} & FEBIC & 4.02 & 19.67 (3.59) & 0.827 (0.040) \\
 & CV & 37.52 & 24.59 (3.84) & 0.792 (0.045) \\
 & CV-refit & 14.01 & 24.59 (3.86) & 0.787 (0.045) \\
 & EBIC & 0.00 & 36.89 (4.50) & 0.500 (0.000) \\
 \midrule

\multirow{3}{*}{FSFC} & FEBIC & 2.00 & 20.49 (3.60) & 0.788 (0.047) \\
 & CV & 11.38 & 26.23 (4.04) & 0.787 (0.045) \\
 & EBIC & 0.24 & 30.33 (4.15) & 0.314 (0.063) \\
 \midrule

\multirow{3}{*}{B-spline} & FEBIC & 3.40 & 23.77 (3.86) & 0.805 (0.042) \\
 & CV & 9.25 & 19.67 (3.58) & 0.806 (0.042) \\
 & EBIC & 0.29 & 31.97 (4.34) & 0.331 (0.061) \\
\bottomrule
\end{tabular}
\end{table}

\clearpage

\section{Discussion}
\label{discussion}

An interesting direction for future research is to extend the proposed framework to survival models with high-dimensional functional predictors. A key theoretical question is how the censoring mechanism affects the minimum signal strength required for consistent model selection.

\spacingset{1}
\section*{Declaration of the use of generative AI and AI-assisted technologies}

During the preparation of this work, the authors used ChatGPT to assist with English grammar and spelling checks, as well as to review the technical proofs and code. After using this tool, the authors reviewed and edited the content as necessary and take full responsibility for the accuracy and integrity of the publication.

\clearpage

\spacingset{1.8}
\appendix
\section{Computational Details}
\label{sec:supp-computation}

\subsection{Functional-space Computation}
\label{sec:supp-functional-updates}

For each $(\lambda_1,\lambda_2)\in\Lambda_n$, we can minimize
\eqref{eq:intercept-elastic-net} by either of the following algorithms.

\noindent\textit{(i) Iteratively reweighted least squares (IRLS).}
Given the current iterate, define
\begin{eqnarray*}
&& \theta_i
=
\alpha+\sum_{k=1}^p
\langle\widetilde{X}_{ik},f_k\rangle_2,
\;\;
w_i=\psi''(\theta_i),
\;\;
\widetilde{Y}_i
=
\theta_i+\frac{Y_i-\psi'(\theta_i)}{w_i}.
\end{eqnarray*}
Holding $w_i$ and $\widetilde{Y}_i$ fixed, we minimize
\begin{eqnarray*}
&& \frac{1}{2n}\sum_{i=1}^n
w_i
\left(
\widetilde{Y}_i-\alpha
-\sum_{k=1}^p
\langle\widetilde{X}_{ik},f_k\rangle_2
\right)^2
+
\lambda_1\sum_{k=1}^p\|\Psi_k f_k\|_2
+
\frac{\lambda_2}{2}\|\vf\|_2^2.
\end{eqnarray*}
The unpenalized intercept update and the partial response for group $j$ are
\begin{eqnarray*}
&& \alpha
\leftarrow
\frac{
\sum_i w_i
\left\{
\widetilde{Y}_i
-\sum_{k=1}^p
\langle\widetilde{X}_{ik},f_k\rangle_2
\right\}
}{
\sum_i w_i
},\;
\widetilde{Y}_i^{(j)}
=
\widetilde{Y}_i-\alpha
-\sum_{k\ne j}
\langle\widetilde{X}_{ik},f_k\rangle_2.
\end{eqnarray*}
For the group update, set
$
H_n^{(j,j)}(\alpha,\vf)
=
\frac{1}{n}\sum_{i=1}^n
w_i(\widetilde{X}_{ij}\otimes\widetilde{X}_{ij}),
\;\;
r_j
=
n^{-1}\sum_{i=1}^n
w_i\widetilde{Y}_i^{(j)}\widetilde{X}_{ij},
$
so the group update is
\begin{eqnarray*}
&& f_j
\leftarrow
\argmin_{f\in L_2}
\left\{
\frac{1}{2}
\langle f,
(H_n^{(j,j)}(\alpha,\vf)+\lambda_2\mathbf{I}_j)f
\rangle_2
-\langle r_j,f\rangle_2
+\lambda_1\|\Psi_j f\|_2
\right\}.
\end{eqnarray*}
Under Assumption~\ref{ass:t1-2}, the subgradient condition
sets $f_j=0$ if
$\|\Psi_j^{-1}r_j\|_2\le\lambda_1$.
Otherwise $f_j$ is the unique solution of
$
(H_n^{(j,j)}(\alpha,\vf)+\lambda_2\mathbf{I}_j)f_j
+
\lambda_1\frac{\Psi_j^2 f_j}{\|\Psi_j f_j\|_2}
=
r_j.
$
Starting from $f=r_j$, solve this equation iteratively via
\begin{eqnarray*}
&& f
\leftarrow
\left(
H_n^{(j,j)}(\alpha,\vf)
+\lambda_2\mathbf{I}_j
+\frac{\lambda_1}{\|\Psi_j f\|_2}\Psi_j^2
\right)^{-1}r_j
\end{eqnarray*}
with the working weights fixed.

After each blockwise sweep, a line search ensures descent in
\eqref{eq:intercept-elastic-net}, followed by updated IRLS weights.

\noindent\textit{(ii) Accelerated proximal gradient (APG).}
We use the extrapolation and backtracking steps of the fast iterative
shrinkage-thresholding algorithm (FISTA) of \citet{beck2009fast}.
Under Assumption~\ref{ass:t1-2}, each $\Psi_j$ is invertible.
We work in the coordinates $\Psi_j f_j$ and include the ridge penalty
in the smooth part $L_n(\alpha,\vf)+\lambda_2\|\vf\|_2^2/2$.

Let $\vartheta_k$ and $\bar{\vartheta}_k$ denote the current and extrapolated iterates,
respectively, with $\bar{\vartheta}_1=\vartheta_1$ and $a_1^{\mathrm{APG}}=1$.
Given $\bar{\vartheta}_k=(\bar{\alpha},\bar{\vf})$, define
\begin{eqnarray*}
&& \bar{\theta}_i=\bar{\alpha}+\sum_{j=1}^p
\langle\widetilde{X}_{ij},\bar{f}_j\rangle_2,
\;\;\bar{\mu}_i=\psi'(\bar{\theta}_i).
\end{eqnarray*}
For a step size $\eta_k>0$, the unpenalized intercept update is
$\alpha^+=\bar{\alpha}+\eta_k n^{-1}\sum_{i=1}^n(Y_i-\bar{\mu}_i)$.
For the group update, set
\begin{eqnarray*}
&& z_j=\Psi_j\bar{f}_j+\eta_k\Psi_j^{-1}
\left\{\frac{1}{n}\sum_{i=1}^n(Y_i-\bar{\mu}_i)\widetilde{X}_{ij}
-\lambda_2\bar{f}_j\right\}.
\end{eqnarray*}
Set $f_j^+=0$ if $\|z_j\|_2\le\eta_k\lambda_1$. Otherwise,
\begin{eqnarray*}
&& f_j^+=\left(1-\frac{\eta_k\lambda_1}{\|z_j\|_2}\right)\Psi_j^{-1}z_j.
\end{eqnarray*}
Write $\vartheta^+=(\alpha^+,\vf^+)$, where $\vf^+=(f_j^+)_{j=1}^p$.
Choose $\eta_k$ by backtracking until the quadratic upper bound
for the smooth part at $\bar{\vartheta}_k$ holds at $\vartheta^+$ in the transformed coordinates.
If the objective in~\eqref{eq:intercept-elastic-net} at $\vartheta^+$ exceeds
its value at $\vartheta_k$, discard the update, reset $\bar{\vartheta}_k=\vartheta_k$ and $a_k^{\mathrm{APG}}=1$,
and repeat the step. Otherwise, set $\vartheta_{k+1}=\vartheta^+$ and update
\begin{eqnarray*}
&& a_{k+1}^{\mathrm{APG}}=\frac{1+\sqrt{1+4(a_k^{\mathrm{APG}})^2}}{2},
\;\;\bar{\vartheta}_{k+1}=\vartheta_{k+1}+\frac{a_k^{\mathrm{APG}}-1}{a_{k+1}^{\mathrm{APG}}}(\vartheta_{k+1}-\vartheta_k).
\end{eqnarray*}
Repeat until convergence.

For either algorithm, the converged solutions yield
$
\widehat{S}(\lambda_1,\lambda_2)
=
\{j:\widehat{f}_j(\lambda_1,\lambda_2)\ne0\},
\;\;
\mathcal{S}_n
=
\left\{
\widehat{S}(\lambda_1,\lambda_2):
(\lambda_1,\lambda_2)\in\Lambda_n
\right\}.$
For each $s\in\mathcal{S}_n$, setting $(\lambda_1,\lambda_2)=(0,\lambda_s)$
and restricting the slope functions to $s$ gives
the ridge fit $(\breve{\alpha}_s^{0},\breve{\vf}_s^{0})$
minimizing $J_{n,s}(\alpha,\vf_s;\lambda_s)$.
FEBIC is then evaluated using the criterion in Section~\ref{sec:thmfebic},
with $\lambda_s=\lambda_0/n$. This scoring regularization is
distinct from the tuning level used for the final prediction refit.
The determinant can be evaluated exactly on $\mathbb{R}\oplus V_s$, where
$
V_s
=
\operatorname{span}
\{\widetilde{\vX}_{i,s}:i\le n\},$
since the operator is the identity on
$\{0\}\oplus V_s^\perp$. Select
$
\widehat{S}_\gamma
\in
\argmin_{s\in\mathcal{S}_n}
\operatorname{FEBIC}_\gamma(s)
$
and refit on $s=\widehat{S}_\gamma$ with $\lambda_1=0$
and $
\lambda_2=\widetilde{\lambda}_s
\asymp
(|s|/n)^{2r/(2r+1)}$
for $s\ne\varnothing$. An empty support gives
$
\breve{\alpha}_\varnothing
=
(\psi')^{-1}(\overline{Y})
$
on $\{\overline{Y}\in\psi'(\mathbb{R})\}$.

\subsection{Finite-Dimensional Implementation}
\label{sec:supp-finite-updates}

We use the empirical eigenspaces, score matrices and penalty matrices
defined in Section~\ref{sec:emp-design}.

In the coordinates
$
\vd_j=\vH_j^{1/2}\vc_j,$
we have
$
\|\Psi_j f_j\|_2
=
(\vc_j^\top\vH_j\vc_j)^{1/2}
=
\|\vd_j\|_2,
\;\;
\langle\widetilde{X}_{ij},f_j\rangle_2
=
(\vGamma_j\vH_j^{-1/2}\vd_j)_i.
$
For discretely observed curves, $L_{K_j}^{1/2}$ is computed
by eigendecomposition, and the entries of $\vGamma_j$
and $\vH_j$ by numerical quadrature. Write $\vone=(1,\ldots,1)^\top$.

\noindent\textit{(i) Iteratively reweighted least squares (IRLS).}
For fixed $W=\operatorname{diag}(w_i)$ and
$\widetilde{\vY}_n=(\widetilde{Y}_i)_{i=1}^n$,
the intercept update and partial response are
\begin{eqnarray*}
&& \alpha
\leftarrow
\frac{
\vone^\top W
\left(
\widetilde{\vY}_n
-\sum_{k=1}^p
\vGamma_k\vH_k^{-1/2}\vd_k
\right)
}{
\vone^\top W\vone
},\;
\widetilde{\vY}_n^{(j)}
=
\widetilde{\vY}_n-\alpha\vone
-\sum_{k\ne j}
\vGamma_k\vH_k^{-1/2}\vd_k.
\end{eqnarray*}
With $\mathbf{I}_{j,M}$ the identity on $\mathbb{R}^{M_j}$,
the resulting group update is
\begin{eqnarray*}
&& \vd_j
\leftarrow
\argmin_{\vd}
\left\{
\frac{1}{2}\vd^\top\vOmega_j\vd
-\boldsymbol{\varrho}_j^\top\vd
+\lambda_1\|\vd\|_2
\right\},
\;\text{where}
\end{eqnarray*}
\begin{eqnarray*}
&& \vOmega_j
=
\vH_j^{-1/2}
\left(
\frac{1}{n}\vGamma_j^\top W\vGamma_j
+\lambda_2\mathbf{I}_{j,M}
\right)
\vH_j^{-1/2},
\;\;
\boldsymbol{\varrho}_j
=
\frac{1}{n}
\vH_j^{-1/2}\vGamma_j^\top
W\widetilde{\vY}_n^{(j)}.
\end{eqnarray*}
As in Proposition~4 of \citet{guo2025variable},
$\vd_j=0$ if
$\|\boldsymbol{\varrho}_j\|_2\le\lambda_1$.
Otherwise, start from $\vd\ne0$ and solve
$
\vOmega_j\vd
+
\lambda_1\frac{\vd}{\|\vd\|_2}
=
\boldsymbol{\varrho}_j
$
by the iteration
$
\vd
\leftarrow
\left(
\vOmega_j
+\frac{\lambda_1}{\|\vd\|_2}
\mathbf{I}_{j,M}
\right)^{-1}
\boldsymbol{\varrho}_j.
$
At the intercept-only fit, $W\widetilde{\vY}_n^{(j)}=\vY_n-\overline{Y}\vone$.

\noindent\textit{(ii) Accelerated proximal gradient (APG).}
Given the extrapolated iterate $(\bar{\alpha},(\bar{\vd}_j)_{j=1}^p)$, define
\begin{eqnarray*}
&& \bar{\vtheta}=\bar{\alpha}\vone+
\sum_{j=1}^p\vGamma_j\vH_j^{-1/2}\bar{\vd}_j,
\;\;\bar{\vmu}=(\psi'(\bar{\theta}_i))_{i=1}^n.
\end{eqnarray*}
For a step size $\eta_k>0$, the unpenalized intercept update is
$\alpha^+=\bar{\alpha}+\eta_k n^{-1}\vone^\top(\vY_n-\bar{\vmu})$.
For the group update, set
\begin{eqnarray*}
&& \vz_j=\bar{\vd}_j+\frac{\eta_k}{n}\vH_j^{-1/2}\vGamma_j^\top
(\vY_n-\bar{\vmu})-\eta_k\lambda_2\vH_j^{-1}\bar{\vd}_j.
\end{eqnarray*}
Set $\vd_j^+=0$ if $\|\vz_j\|_2\le\eta_k\lambda_1$. Otherwise,
\begin{eqnarray*}
&& \vd_j^+=\left(1-\frac{\eta_k\lambda_1}{\|\vz_j\|_2}\right)\vz_j.
\end{eqnarray*}
The line search, extrapolation and restart are as in
Section~\ref{sec:supp-functional-updates}(ii), with $\vf$ replaced by $(\vd_j)_{j=1}^p$.
Since all groups share the same residual vector, we can update them
simultaneously by group soft-thresholding, avoiding the inner iterations
for nonzero groups in the blockwise IRLS algorithm.

For either algorithm, at the intercept-only fit we replace
$\lambda_{1,\max}$ in $\Lambda_n$ by
$
\max_{j\le p}\|\boldsymbol{\varrho}_j\|_2
=
\max_{j\le p}
\left\|
\frac{1}{n}
\vH_j^{-1/2}\vGamma_j^\top
(\vY_n-\overline{Y}\vone)
\right\|_2.
$
The distinct supports
$
\widehat{S}_M(\lambda_1,\lambda_2)
=
\{j:\widehat{\vd}_j(\lambda_1,\lambda_2)\ne0\}
$
on this grid form $\mathcal{S}_n$.

\subsection{Efficient Evaluation of FEBIC}
\label{sec:schur}

For each candidate support, use the ridge fit and the matrices defined
in Section~\ref{sec:emp-design}.

For Gaussian responses with unit variance, this has the closed-form solution
$
\breve{\vc}^{0}
=
\left\{
\frac{\bar{\vGamma}_s^\top\bar{\vGamma}_s}{n}
+
\lambda_s\bar{\mathbf{I}}_{s,M}^{\,0}
\right\}^{-1}
\frac{\bar{\vGamma}_s^\top\vY_n}{n}.
$
To evaluate the log-determinant efficiently, let
$
\vu=W^{1/2}\vone,
\;\;
Z=W^{1/2}\vGamma_s,
\;\;
P_{\vu}=\frac{\vu\vu^\top}{\vu^\top\vu},
$
and
$
\mathbf{I}_{s,M}
=
\operatorname{diag}
(\mathbf{I}_{j,M}:j\in s).
$
The intercept Schur complement gives
\begin{eqnarray*}
&&
\log\det\left\{
\bar{\mathbf{I}}_{s,M}^{\,0}
+
\lambda_0^{-1}
\bar{\vGamma}_s^\top W\bar{\vGamma}_s
\right\}=
\log\frac{\vone^\top W\vone}{\lambda_0}
+
\log\det\left\{
\mathbf{I}_{s,M}
+
\lambda_0^{-1}
Z^\top(\mathbf{I}_n-P_{\vu})Z
\right\}.
\end{eqnarray*}
The weights are evaluated at the ridge fit on $s$. The second
term can be computed by Cholesky factorization in the smaller
of the slope and observation spaces.

\section{Implementation Details of All Competing Methods}
\label{sec:sim-implementation}

All methods are formulated in terms of the average negative log-likelihood $L_n$ defined in Section~\ref{HGFLMbasic}, with $\psi(u)=u^2/2$, $\log(1+e^u)$ and $e^u$ for Gaussian,
logistic and Poisson responses, respectively. An unpenalized intercept is included in all fits.

Following \citet[Section~4.2]{guo2025variable}, we use the cosine kernel
in Scenarios~I and~III and the sine kernel in Scenario~II:
\begin{eqnarray*}
&& K_j(s,t)=-\frac{B_4(|s-t|/2)\pm B_4((s+t)/2)}{3},
 \;B_4(u)=u^4-2u^3+u^2-\frac{1}{30}.
\end{eqnarray*}
The signs $+$ and $-$ correspond to the cosine and sine kernels, respectively.
Within each scenario, fEnet and fEnet ($L_2$) use the same kernel to generate candidate paths.
This kernel is also used for the ridge fits underlying FEBIC and the prediction refits.
The EEG analysis uses the cosine kernel.

(1) For fEnet, write $\beta_j=L_{K_j}^{1/2}f_j$ and
$\Psi_j=(T_n^{(j,j)}+c\mathbf{I}_j)^{1/2}$,
where $c>0$ (see the remark following Assumption~\ref{ass:t1-2}). On the normalized training predictors,
fEnet minimizes
\begin{eqnarray*}
&& L_n(\alpha,\vf)
 +\lambda_1\sum_{j=1}^{p}\|\Psi_jf_j\|_2
 +\frac{\lambda_2}{2}\|\vf\|_2^2.
\end{eqnarray*}
In the simulation studies, we use the APG algorithm in
Section~\ref{sec:supp-finite-updates}(ii) as the primary solver
for computing the fEnet regularization paths.
For Gaussian responses, this objective reduces to the
penalized least-squares formulation of fEnet ($L_2$),
with loss
$L_n(\alpha,\vf)=(2n)^{-1}\sum_{i=1}^n
(Y_i-\alpha-\sum_{j=1}^p
\langle\widetilde{X}_{ij},f_j\rangle_2)^2$.
In implementing fEnet ($L_2$), we follow
\citet{guo2025variable} and use $10\lambda_1$ in the
group-thresholding step.

(2) The B-spline method minimizes
\begin{eqnarray*}
&& L_n+\lambda_{\mathrm{sp}}\sum_{j=1}^{p}
 \bigl(\|\beta_j\|_2^2+
 \phi_{\mathrm{sp}}\|\beta_j''\|_2^2\bigr)^{1/2},
\end{eqnarray*}
where $\phi_{\mathrm{sp}}\geq0$ controls smoothness,
$\lambda_{\mathrm{sp}}>0$ controls sparsity, and
$\beta_j''$ denotes the second derivative of $\beta_j$.
The fixed group-size normalization is absorbed into
$\lambda_{\mathrm{sp}}$ under the average-loss formulation.

(3) FSFC minimizes
\begin{eqnarray*}
&& L_n+\sum_{j=1}^{p}w_j
 \left(\lambda_1\|\mathbf{b}_j\|_2
 +\frac{\lambda_2}{2}\|\mathbf{b}_j\|_2^2\right),
\end{eqnarray*}
where $\mathbf{b}_j$ is the coefficient vector in the empirical
FPCA basis and $w_j>0$ is a group-specific weight.
The initial FSFC path is constructed with $w_j=1$.

Following the tuning strategies of \citet[Section~2.4]{gertheiss2013variable}, \citet[Section~4.2]{guo2025variable} and \citet{boschi2024fsfc}, we use the grids specified below.

To construct comparable regularization paths, we use a
method-specific reference threshold
$\lambda_{\max}=\max_{j\leq p}
\|n^{-1}\vZ_j^\top(\vY_n-\overline{Y}\vone)\|_2$,
where $\vZ_j$ is the group design matrix expressed in
coordinates associated with a Euclidean group penalty and
$\overline{Y}=n^{-1}\sum_{i=1}^nY_i$.
Writing $\lambda=\lambda_{\mathrm{sp}}$ for the B-spline
method and $\lambda=\lambda_1$ otherwise, we consider
30 log-spaced values of $\lambda/\lambda_{\max}$
over $[10^{-2},1]$, the range used by \citet{boschi2024fsfc},
for each combination of the remaining tuning parameters.

For both fEnet and FSFC, the elastic-net mixing proportion
$\lambda_1/(\lambda_1+\lambda_2)$ varies over
$\{0.2,0.5,0.9\}$, with $\Psi_j=(T_n^{(j,j)}+c\mathbf I_j)^{1/2}$, $c=0.01$, for fEnet.
For the B-spline method, we consider
$\phi_{\mathrm{sp}}\in\{10^{-6},10^{-4},10^{-2}\}$.
Each of these methods thus yields 90 candidate fits.
For fEnet ($L_2$), we consider mixing proportions
$\{1,0.99999\}$ and $c\in\{0,10^{-5},10^{-4}\}$,
yielding 180 candidate fits. All preprocessing, basis construction and reference thresholds are recomputed within each training fold.

For FEBIC, candidate supports on each method's path are evaluated using the RKHS ridge fit and complexity adjustment described in Section~\ref{sec:thmfebic}, with scoring penalty $\lambda_s=\lambda_0/n$ and $\lambda_0=0.0003$. For comparison, EBIC evaluates a candidate support $s$ by
\begin{eqnarray*}
&& 2n\,\operatorname{EBIC}_{\gamma}(s)
 =-2\sup_{\vc}\ell_s(\vc)
 +\operatorname{rank}(\bar{\vGamma}_s)\log n
 +2\gamma\log\binom{p}{|s|},
\end{eqnarray*}
where $\ell_s(\vc)$ is the unpenalized log-likelihood for the joint intercept and slope coefficients $\vc$, with support-independent constants omitted, and $\bar{\vGamma}_s$ is the corresponding design matrix defined in Section~\ref{sec:logdet_empirical}.
The rank term accounts for the number of linearly independent design columns, including the intercept. Both information criteria use $\gamma=0.5$, following \citet{chen2012extended}, and are minimized over candidate supports satisfying $|s|<n/4$. All CV procedures use five folds, with tuning parameters selected by minimizing the aggregate validation loss: squared error for Gaussian responses and negative log-likelihood for logistic and Poisson responses.
We distinguish between native CV, which evaluates the penalized fits directly, and CV-refit, which evaluates candidate supports after ridge refitting. For native CV with FSFC, we follow \citet{boschi2024fsfc}
and apply adaptive group weights when the CV-selected model contains more than one predictor, retaining the selected penalty parameters.

For fEnet CV-refit, candidate supports are compared using the validation losses of their ridge refits. For each candidate support $s$ identified on a training fold of size $n_{\mathrm{tr}}$, let $\widehat{\mu}_\ell(s)$ denote the eigenvalues of the empirical score covariance matrix $\vGamma_s^\top\vGamma_s/n_{\mathrm{tr}}$. When this matrix has positive rank, the empirical critical radius $\widehat{\delta}_s$ is defined as the unique positive solution of
\begin{eqnarray*}
&& n_{\mathrm{tr}}\widehat{\delta}_s^{\,4}
=\sum_\ell\min\{\widehat{\delta}_s^{\,2},
\widehat{\mu}_\ell(s)\}.
\end{eqnarray*}
The ridge scale in~\eqref{eq:febic_lambda_scale} is $(|s|/n_{\mathrm{tr}})^{2r/(2r+1)}$, with corresponding critical-radius scale $(|s|/n_{\mathrm{tr}})^{r/(2r+1)}$.
Using $\widehat{\delta}_s^{\,2}$ as the empirical ridge scale, we minimize
$L_{n_{\mathrm{tr}}}(\alpha,\vf_s)+\frac{\widetilde\lambda_s}{2}\|\vf_s\|_2^2$
with $\widetilde\lambda_s=3\times10^{-4}\widehat{\delta}_s^{\,2}$ on the training fold; its validation loss is used for support selection. For an empty support, we use an intercept-only fit.
The final prediction refit uses the separately tuned multiplier described in Section~\ref{sec:simulation}.

\clearpage
\spacingset{1}
\bibliographystyle{agsm}
\bibliography{Funcreferences}

@article{james2002generalized,
  author =        {James, Gareth M},
  journal =       {J. R. Statist. Soc. B},
  number =        {3},
  pages =         {411--432},
  publisher =     {Oxford University Press},
  title =         {Generalized linear models with functional predictors},
  volume =        {64},
  year =          {2002},
}

@article{Muller2005Generalized,
  author =        {Hans-Georg M{\"u}ller and Ulrich Stadtm{\"u}ller},
  journal =       {Ann. Statist.},
  number =        {2},
  pages =         {774--805},
  publisher =     {Institute of Mathematical Statistics},
  title =         {{Generalized functional linear models}},
  volume =        {33},
  year =          {2005},
}

@article{Cardot2005estimation,
  author =        {Hervé Cardot and Pacal Sarda},
  journal =       {J. Multivar. Anal.},
  number =        {1},
  pages =         {24--41},
  title =         {Estimation in generalized linear models for
                   functional data via penalized likelihood},
  volume =        {92},
  year =          {2005},
}

@article{du2014penalized,
  author =        {Du, Pang and Wang, Xiao},
  journal =       {Statist. Sinica},
  number =        {2},
  pages =         {1017--1041},
  publisher =     {JSTOR},
  title =         {Penalized likelihood functional regression},
  volume =        {24},
  year =          {2014},
}

@article{Dou2012estimation,
  author =        {Winston Wei Dou and David Pollard and
                   Harrison H. Zhou},
  journal =       {Ann. Statist.},
  number =        {5},
  pages =         {2421--2451},
  publisher =     {Institute of Mathematical Statistics},
  title =         {{Estimation in functional regression for general
                   exponential families}},
  volume =        {40},
  year =          {2012},
}

@article{cai2012minimax,
  author =        {Cai, T Tony and Yuan, Ming},
  journal =       {J. Am. Statist. Assoc.},
  number =        {499},
  pages =         {1201--1216},
  publisher =     {Taylor \& Francis},
  title =         {Minimax and adaptive prediction for functional linear
                   regression},
  volume =        {107},
  year =          {2012},
}

@article{gertheiss2013variable,
  author =        {Gertheiss, Jan and Maity, Arnab and
                   Staicu, Ana-Maria},
  journal =       {Stat},
  number =        {1},
  pages =         {86--101},
  title =         {Variable selection in generalized functional linear
                   models},
  volume =        {2},
  year =          {2013},
}

@article{guo2025variable,
  author =        {Guo, Xingche and Li, Yehua and Hsing, Tailen},
  journal =       {Statist. Sinica},
  note =          {in press},
  number =        {1},
  title =         {Variable Selection and Minimax Prediction in
                   High-dimensional Functional Linear Models},
  volume =        {38},
  year =          {2028},
}

@article{xue2021hypothesis,
  author =        {Kaijie Xue and Fang Yao},
  journal =       {Statist. Sinica},
  number =        {2},
  pages =         {1101--1123},
  publisher =     {Institute of Statistical Science, Academia Sinica},
  title =         {HYPOTHESIS TESTING IN LARGE-SCALE FUNCTIONAL LINEAR
                   REGRESSION},
  volume =        {31},
  year =          {2021},
}

@article{fan2015functional,
  author =        {Yingying Fan and Gareth M. James and Peter Radchenko},
  journal =       {Ann. Statist.},
  number =        {5},
  pages =         {2296--2325},
  publisher =     {Institute of Mathematical Statistics},
  title =         {FUNCTIONAL ADDITIVE REGRESSION},
  volume =        {43},
  year =          {2015},
}

@article{luan2026generalized,
  author =        {Luan, Yuanyuan and Zoh, Roger S and Jadhav, Sneha and
                   Xue, Lan and Tekwe, Carmen D},
  journal =       {Statist. Med.},
  number =        {8-9},
  pages =         {e70507},
  publisher =     {Wiley Online Library},
  title =         {Generalized Functional Linear Regression Models With
                   Functional and Scalar Covariates Prone to Measurement
                   Error},
  volume =        {45},
  year =          {2026},
}

@article{chen2008extended,
  author =        {Chen, Jiahua and Chen, Zehua},
  journal =       {Biometrika},
  number =        {3},
  pages =         {759--771},
  publisher =     {Oxford University Press},
  title =         {Extended {Bayesian} information criteria for model
                   selection with large model spaces},
  volume =        {95},
  year =          {2008},
}

@article{chen2012extended,
  author =        {Chen, Jiahua and Chen, Zehua},
  journal =       {Statist. Sinica},
  number =        {2},
  pages =         {555--574},
  publisher =     {JSTOR},
  title =         {Extended {BIC} for small-n-large-{P} sparse {GLM}},
  volume =        {22},
  year =          {2012},
}

@article{yuan2010rkhs,
  author =        {Yuan, Ming and Cai, T. Tony},
  journal =       {Ann. Statist.},
  number =        {6},
  pages =         {3412--3444},
  title =         {A Reproducing Kernel {Hilbert} Space Approach to
                   Functional Linear Regression},
  volume =        {38},
  year =          {2010},
}

@incollection{lin2024hypothesis,
  author =        {Lin, Haotian and Reimherr, Matthew},
  booktitle =     {Proceedings of the 41st International Conference on
                   Machine Learning},
  editor =        {Salakhutdinov, Ruslan and Kolter, Zico and
                   Heller, Katherine and Weller, Adrian and
                   Oliver, Nuria and Scarlett, Jonathan and
                   Berkenkamp, Felix},
  pages =         {30252--30285},
  publisher =     {PMLR},
  series =        {Proceedings of Machine Learning Research},
  title =         {On Hypothesis Transfer Learning of Functional Linear
                   Models},
  volume =        {235},
  year =          {2024},
}

@article{schwarz1978estimating,
  author =        {Schwarz, G.},
  journal =       {Ann. Statist.},
  number =        {2},
  pages =         {461--464},
  title =         {Estimating the dimension of a model},
  volume =        {6},
  year =          {1978},
}

@article{konishi2004bayesian,
  author =        {Konishi, S. and Ando, T. and Imoto, S.},
  journal =       {Biometrika},
  number =        {1},
  pages =         {27--43},
  title =         {{Bayesian} information criteria and smoothing
                   parameter selection in radial basis function
                   networks},
  volume =        {91},
  year =          {2004},
}

@incollection{boschi2024fsfc,
  author =        {Boschi, Tobia and Bonin, Francesca and
                   Ordonez-Hurtado, Rodrigo and Pascale, Alessandra and
                   Epperlein, Jonathan P.},
  booktitle =     {Proceedings of the 41st International Conference on
                   Machine Learning},
  editor =        {Salakhutdinov, Ruslan and Kolter, Zico and
                   Heller, Katherine and Weller, Adrian and
                   Oliver, Nuria and Scarlett, Jonathan and
                   Berkenkamp, Felix},
  pages =         {4383--4402},
  publisher =     {PMLR},
  series =        {Proceedings of Machine Learning Research},
  title =         {A New Computationally Efficient Algorithm to solve
                   Feature Selection for Functional Data Classification
                   in High-dimensional Spaces},
  volume =        {235},
  year =          {2024},
}

@article{luo2014sequential,
  author =        {Luo, Shan and Chen, Zehua},
  journal =       {J. Am. Statist. Assoc.},
  number =        {507},
  pages =         {1229--1240},
  publisher =     {Taylor \& Francis},
  title =         {Sequential Lasso cum {EBIC} for feature selection
                   with ultra-high dimensional feature space},
  volume =        {109},
  year =          {2014},
}

@article{lian2013shrinkage,
  author =        {Lian, Heng},
  journal =       {Statist. Sinica},
  number =        {1},
  pages =         {51--74},
  title =         {Shrinkage Estimation and Selection for Multiple
                   Functional Regression},
  volume =        {23},
  year =          {2013},
}

@article{luo2013extended,
  author =        {Luo, Shan and Chen, Zehua},
  journal =       {J. Statist. Plann. Inference},
  number =        {3},
  pages =         {494--504},
  publisher =     {Elsevier},
  title =         {Extended {BIC} for linear regression models with
                   diverging number of relevant features and high or
                   ultra-high feature spaces},
  volume =        {143},
  year =          {2013},
}

@misc{begleiter1995eeg,
  author =        {Begleiter, Henri},
  howpublished =  {UCI Machine Learning Repository},
  note =          {\url{https://doi.org/10.24432/C5TS3D}},
  type =          {dataset},
  title =         {{EEG} database},
  year =          {1995},
  doi =           {10.24432/C5TS3D},
}

@article{sangle2025explaining,
  author =        {Sangle, Sandeep B. and Kachare, Pramod H. and
                   Puri, Digambar V. and Al-Shoubarji, Ibrahim and
                   Jabbari, Abdoh and Kirner, Raimund},
  journal =       {Comput. Biol. Med.},
  pages =         {109826},
  title =         {Explaining electroencephalogram channel and subband
                   sensitivity for alcoholism detection},
  volume =        {188},
  year =          {2025},
}

@article{tcheslavski2019alcohol,
  author =        {Tcheslavski, Gleb V.},
  journal =       {Int. J. Bioautomation},
  number =        {4},
  pages =         {391--402},
  title =         {Towards an automated detection of alcohol dependence
                   using {EEG} spectral power estimates},
  volume =        {23},
  year =          {2019},
}

@article{kawala2026p300,
  author =        {Kawala-Sterniuk, Aleksandra and
                   Gorzelanczyk, Edward Jacek and Pelc, Mariusz},
  journal =       {Algorithms},
  number =        {9},
  pages =         {758},
  title =         {A {Bayesian} Classification Approach for Exploring
                   {EEG} Band Power Reduction and {P300} Attenuation as
                   Candidate Group-Associated Markers in Alcohol Use
                   Disorder: A Preliminary Study},
  volume =        {19},
  year =          {2026},
}

@article{kamarajan2015theta,
  author =        {Kamarajan, Chella and Pandey, Ashwini K. and
                   Chorlian, David B. and Manz, Niklas and
                   Stimus, Arthur T. and Anokhin, Andrey P. and
                   Bauer, Lance O. and Kuperman, Samuel and Kramer, John and
                   Bucholz, Kathleen K. and Schuckit, Marc A. and
                   Hesselbrock, Victor M. and Porjesz, Bernice},
  journal =       {PLoS ONE},
  number =        {11},
  pages =         {e0142659},
  title =         {Deficient Event-Related Theta Oscillations in
                   Individuals at Risk for Alcoholism: A Study of Reward
                   Processing and Impulsivity Features},
  volume =        {10},
  year =          {2015},
}

@article{beck2009fast,
  author =        {Beck, Amir and Teboulle, Marc},
  journal =       {SIAM J. Imaging Sci.},
  number =        {1},
  pages =         {183--202},
  title =         {A fast iterative shrinkage-thresholding algorithm for
                   linear inverse problems},
  volume =        {2},
  year =          {2009},
  doi =           {10.1137/080716542},
}
\end{document}